\pdfoutput=1
\documentclass[acmsmall,screen,nonacm,appendix]{acmart}

\newcommand{\thetoolfullname}{Solver for \Bluebell{} Bunches}
\newcommand{\thetool}{\textbf{\ttfamily SBB}}

\usepackage[capitalize]{cleveref}

\crefname{line}{Line}{Lines}
\crefname{rule}{rule}{rules}
\Crefname{rule}{Rule}{Rules}
\crefrangelabelformat{line}{#3#1#4--#5#2#6}

\usepackage{thmtools}
\usepackage{thm-restate}

\usepackage{booktabs}
\usepackage{microtype}
\usepackage{wrapfig}
\usepackage{subcaption}
\usepackage{natbib}
\usepackage[inline]{enumitem}
\usepackage{mathpartir}
\usepackage{tikz}
\usepackage{pgfplots}
\usetikzlibrary{decorations.pathmorphing,arrows.meta}
\pgfplotsset{compat=1.18}
\pgfplotsset{
    otp base/.style={
        width=0.98\linewidth, height=0.7\linewidth,
        xlabel={Number of copies $w$}, ylabel={Time (s)},
        grid=major, grid style={gray!25},
        legend style={font=\scriptsize, draw=none, fill=none, at={(0.03,0.97)}, anchor=north west},
        legend cell align=left,
        tick label style={font=\footnotesize}, label style={font=\footnotesize},
        every axis plot/.append style={line width=0.9pt, mark size=1.3pt},
    },
    precise/.style={color=blue!70!black, mark=*},
    symbolic/.style={color=orange!85!black, mark=triangle*},
    stormnd/.style={color=red!70!black, mark=square*, mark options={solid}, dashed},
    stormp/.style={color=green!50!black, mark=diamond*, mark options={solid}, dashed},
}
\newcommand{\otpdata}{./figures/otp-scale-out}
 \let\ifdraft\iffalse
\usepackage{./style/comments}
\usepackage{./style/notation}
\usepackage{./style/appendix}

\AtEndPreamble{\theoremstyle{acmdefinition}\newtheorem{remark}[theorem]{Remark}\theoremstyle{acmplain}}

\setcopyright{none}
\AtBeginDocument{
	\settopmatter{printccs=true,printacmref=true}
}

\ifdraft

\else
\fi

\begin{document}

\title{Automating Entailment in Probabilistic Separation Logic}

\ifappendix
\subtitle{(Extended Version)}
\fi

\author{Flavio Ascari}
\orcid{0000-0003-4624-9752}
\email{flavio.ascari@uni-konstanz.de}
\affiliation{\institution{University of Konstanz}
    \city{Konstanz}
    \country{Germany}
}
\author{Emanuele D'Osualdo}
\orcid{0000-0002-9179-5827}
\email{emanuele.dosualdo@uni-konstanz.de}
\affiliation{\institution{University of Konstanz}
    \city{Konstanz}
    \country{Germany}
}

\begin{abstract}
Probabilistic separation logics (PSLs) bring the compositional reasoning of separation logic to the verification of probabilistic programs,
but proofs in these logics are still constructed by hand.
We take a first step towards automating PSLs with \thetool{}, a new tool that proves entailments in the unary fragment of the \Bluebell{} PSL.
Two approaches to this problem suggest themselves, and neither works on its own.
The semantic approach encodes the meaning of an entailment as a first-order formula for an SMT solver, but the encoding contains quantifier alternations that solvers cannot handle.
The deductive approach applies \Bluebell{}'s inference rules, but these are not syntax-directed, so naive proof search fails.
Our key insight is that a single property, \emph{\precision}, makes both approaches workable. A \precise{} assertion has a least model, which serves as the witness that eliminates existential quantifiers in the SMT encoding, and justifies the steps that make proof search syntax-directed.
\thetool{} combines the two: proof search splits goals along independence and delegates small ones to the SMT solver.
We evaluate \thetool{} on a representative set of benchmarks, demonstrating its viability.
\end{abstract}

\maketitle

\section{Introduction}\label{sec:intro}

Randomization is everywhere in modern software:
cryptographic protocols, privacy mechanisms, randomized algorithms, and machine learning all rely on it.
The correctness of probabilistic programs often hinges on very subtle arguments
which cannot be easily tested given the statistical nature of executions.
This prompted a stream of research on formal verification of probabilistic programs.
A number of probabilistic program logics have been developed over the years,
which can be roughly divided into two groups:
the ``quantitative'' and the ``distributional'' logics.
The ``quantitative'' group devises deductive systems that can constrain
quantities derived from the statistical behaviour of the program, for example
expected values~\citep{Kozen85,MorganMS96,McIverM05}, expected runtime~\citep{KaminskiKMO18,NgoCH18,Tachis}, probability of errors~\citep{Eris}.
The ``distributional'' group
\citep{Ellora,BartheHL20,BaoDH021,Li0H23,DBLP:journals/pacmpl/BaoDF25,DBLP:journals/pacmpl/ZilbersteinST26,DBLP:journals/corr/abs-2605-13765}
 uses judgments that directly constrains the whole
distribution induced by the program, for example requiring a variable to be uniformly distributed or (conditionally) independent from another.
The most expressive distributional logics are based on the idea,
pioneered by~\citet{BartheHL20} and then developed by many others~\citep{Li0H23,DBLP:journals/pacmpl/BaoDF25,BaoDH021,DBLP:journals/pacmpl/ZilbersteinST26},
of internalizing probabilistic independence using a separating conjunction,
making these probabilistic versions of separation logic~(PSLs).

\Bluebell{}~\citep{DBLP:journals/pacmpl/BaoDF25} is a PSL for verifying programs sampling from discrete distributions.
It supports both unary or relational reasoning via separation as independence
and a conditioning modality.
The connectives of \Bluebell{} enjoy a rich set of inference rules
for entailments, which have since been taken as the template for reasoning in other PSLs~\citep{DBLP:journals/corr/abs-2605-13765,DBLP:journals/pacmpl/ZilbersteinST26}.
These rules make for a highly compositional and expressive deductive system
that can be used to prove many entailments that before could only be proven
at the semantic level.
A common pattern of reasoning is the use of \emph{program rules} to
extract the strongest postcondition of a (fragment of a) program,
followed by an entailment to bring the assertion to a desired form.
The derivations of these entailments
require human insight to be constructed
since the rules are not syntax-directed.
Automating entailment would thus offer significant support for verification
in \Bluebell-like PSLs.

While there has been some work on automating quantitative logics~\citep{caesar},
to the best of our knowledge, automation for PSLs has not been considered so far.
In this paper, we make a first step in that direction by constructing a \thetoolfullname{}
(\thetool{} for short), a new tool that automates proofs of entailments
between distributional assertions in the unary fragment of the \Bluebell{} logic.

\paragraph{The challenge}
\Bluebell{} entailments are judgments of the shape $P \proves Q$
where~$P$ and~$Q$ are assertions over \emph{probability spaces}
that constrain the distributions of random variables and the (conditional) independence among them.
There are two diametrically opposite ways to approach such a proof.
The \emph{semantic} approach takes the definition of what it means for P and Q to hold on a probability space, and proves $P \proves Q$ as an implication between these meta-level formulas.
The \emph{deductive} approach instead uses \Bluebell's rich set of inference rules and builds the proof compositionally, following the structure of the assertions.

The deductive approach reasons at a higher level of abstraction. Because it is compositional, it promises to scale: independent parts of an assertion can be handled separately, without ever looking at the probability space as a whole. Its weakness is that \Bluebell's rules are not syntax-directed. Several rules apply to almost any goal, so naive proof search is doomed to fail. The semantic approach has the opposite profile. It reduces the problem to a first-order formula, which in principle could be handed to an off-the-shelf SMT solver for full automation. In practice, however, that formula quantifies over probability spaces, and \Bluebell's connectives introduce alternations of quantifiers that no SMT solver can handle.
Each approach thus has strengths the other lacks.

\paragraph{\thetool's Approach}
Our key insight is that a single property of assertions makes both approaches workable: \emph{\precision}.
An assertion is \precise if it has a least model, that is, a smallest probability space satisfying it.
\thetool{} builds on three ideas that follow from this insight.

\emph{Minimal models.}
On the semantic side, the minimal model of a \precise assertion can be computed from its syntax, and it is exactly the witness that the quantifiers in the semantics ask for.
When the assertions are also \emph{finitary} (their distributions have finite, known support), the entailment reduces to comparing the probabilities of finitely many events, which an SMT solver can check.
This yields a decision procedure, but one that applies to few assertions arising in practice and that grows exponentially with their size.

\emph{Match, then condition.}
On the deductive side, the assertion $\distAs{\aexpr}{\prob}$, which states that $\aexpr$ is distributed as $\prob$, plays the role that points-to assertions play in automation for heap separation logic: an occurrence in the conclusion must be matched by a fact in the premise, and this anchors the proof search.
Unlike in heap separation logic, however, cancelling a matched assertion from both sides is a dead end, because it forgets that the assertion was independent of the rest.
\thetool{} conditions on the matched assertion instead, a step that is available precisely when the conclusion is \precise;
and when the conclusion is not \precise because it existentially quantifies over a distribution, the same matching finds the witness by unification.

\emph{Division of labor.}
The two approaches complement each other.
\thetool{}'s proof search uses independence to break a large goal apart, and hands to the SMT encoding the small \precise and finitary goals that come down to the probabilities of individual events.
Our main contributions are:
\begin{itemize}[leftmargin=1.5em]
  \item We identify a decidable fragment of \Bluebell{} entailments,
        and give a sound and complete SMT encoding for it~(\cref{sec:smt-encoding}).
  \item We design a syntax-directed, low-backtracking proof search
        for \Bluebell{}'s deductive system~(\cref{sec:symbolic-solver}).
  \item We implement both approaches and their combination in \thetool{} (available at \citep{Ascari_Solver_for_Bluebell_2026}),
        which solves entailments that neither approach can solve alone~(\cref{sec:experiments}).
  \item We evaluate \thetool{} on 28 benchmarks
        from the literature~(\cref{sec:experiments}).
\end{itemize}

\paragraph{Limitations and Non-Goals}
We aim at proving properties of \emph{discrete} distributions.
We focus on entailments and not proofs of programs directly.
In particular we focus on conditional independence facts and
do not consider program properties like almost-sure termination.
 \section{Key Ideas}
\label{sec:key-ideas}

In this section, we illustrate the key ideas behind \thetool{} on variations of a single example, the one-time pad.
We start from the semantic approach: we show how minimum models turn an entailment into an SMT query, and why the resulting encoding is neither general nor scalable.
We then turn to the deductive approach, and present the three ideas that make proof search in \Bluebell{} syntax-directed:
matching distributed-as assertions,
conditioning on matched resources instead of cancelling them,
and unification to recover \precision.
Finally, we show that the two approaches are stronger together.

\subsection{SMT Encoding}
\label{sec:key-ideas:smt-encoding}

As a running example for this overview, we consider the one-time pad (OTP) cryptographic scheme:
\[
\code{m :~ Ber(p); k :~ Ber(0.5); c := m xor k} .
\]
Above, \p{m} is a secret message, drawn from a Bernoulli distribution with parameter $p$. To encrypt it, a key \p{k} is drawn from a uniform sample $\Ber(0.5)$ (a fair coin) and is combined with the message using \xor: the resulting bit \p{c} is then uniform random noise independent of \p{m}.
Throughout the section we consider only variations of this program to keep the presentation as streamlined as possible. Applicability to other examples is discussed with the extensive benchmarks in \cref{sec:experiments}.

For the OTP, a direct application of \Bluebell's program rules yields the postcondition~\citep[\S~5.2]{DBLP:journals/pacmpl/BaoDF25}:
\begin{equation}\label{eq:key-ideas:otp-postcondition}
P \is
\distAs{\p{m}}{\Ber(p)} * \distAs{\p{k}}{\Ber(0.5)} * \asequal{\p{c}}{\code{m xor k}}
\end{equation}
Here, the assertion $\distAs{\aexpr}{\mu}$ means that the evaluation of expression $\aexpr$ on the distribution of states produces the distribution $\mu$. For instance, $\distAs{\p{m}}{\Ber(p)}$ means that variable \p{m} is distributed as a $\Ber(p)$, as expected after the assignment \code{m :~ Ber(p)}.
The ``sure'' assertion $\sure{\aexpr}$ means that the boolean expression $\aexpr$ is almost surely true. For instance, $\asequal{\aexpr_1}{\aexpr_2}$ means that $\aexpr_1$ and $\aexpr_2$ evaluate to the same value in all states with non-null probability.
Lastly, ${} \sep {}$ is the \emph{separating conjunction} from separation logic, interpreted as probabilistic independence~\citep{BartheHL20,Li0H23}: a distribution of states $\prob$ satisfies $P * Q$ if it can be seen as the combination of two \emph{independent} distributions $\mu_1$ satisfying $P$ and $\mu_2$ satisfying $Q$. For instance, $\distAs{\p{m}}{\Ber(p)} * \distAs{\p{k}}{\Ber(0.5)}$ not only prescribes the distributions of \p{m} and \p{k} individually, but also insists that \p{m} and \p{k} are independently distributed.
In contrast, $\distAs{\p{m}}{\Ber(p)} \land \distAs{\p{k}}{\Ber(0.5)}$ only states the individual distributions, but allows them to be correlated.

Independence is precisely our target security notion: knowing anything about \p{c} does not leak any information about \p{m}.
Probabilistic separation logics
express the property with the assertion
\begin{equation}\label{eq:key-ideas:otp-security}
Q \is
\distAs{\p{m}}{\Ber(p)} * \distAs{\p{c}}{\Ber(0.5)}
\end{equation}
Therefore, we can prove security of the OTP by showing validity of the entailment $P \proves Q$:
\begin{equation}\label{eq:key-ideas:otp-entailment}
    \distAs{\p{m}}{\Ber(p)} * \distAs{\p{k}}{\Ber(0.5)} * \asequal{\p{c}}{\code{m xor k}} \proves \distAs{\p{m}}{\Ber(p)} * \distAs{\p{c}}{\Ber(0.5)}
    \tag{OTP}
\end{equation}

\subsubsection{Encoding the OTP}

How can we encode the entailment above as an SMT formula?
The direct approach is to encode the semantics of assertions, but unfortunately this is infeasible.
Starting from Lilac~\citep{Li0H23}, all PSLs (including \Bluebell{}) use \emph{probability spaces} as models of assertions to allow the same variable to appear on both sides of a $*$-conjunct. A probability space is a pair of a probability distribution and a \salgebra (\ie a set of sets of states), which is hard to encode in an SMT formula. Moreover, the semantics of key connectives of the logic (the separating conjunction and the conditioning modality, which we introduce in \cref{sec:key-ideas:automated-bluebell}) existentially quantifies over probability spaces or introduces alternated quantifiers. Therefore, direct encoding of the semantics of the entailments is a dead end.

\begin{figure}
  \adjustfigure \resizebox{\linewidth}{!}{\begin{tikzpicture}[
    x=0.7cm, y=0.7cm,
    font=\scriptsize,
    mass/.style={fill=gray!25},
    zero/.style={fill=white},
mA/.style={fill=otpA},  mB/.style={fill=otpB},  mC/.style={fill=otpC},  mD/.style={fill=otpD},  grid/.style={draw, thick},
    tri/.style={font=\tiny, inner sep=0.5pt},
    flow/.style={-{Stealth[length=1.6mm]}, draw=black!55, thin, shorten <=1pt, shorten >=1pt},
    op/.style={font=\LARGE},
    strut sized/.style={text height=1.5ex, text depth=.25ex},
    weight/.style={font=\tiny, inner sep=1.5pt, text=otpweight},
]

\colorlet{otpweight}{blindred!80!black}  \newif\ifotpblend \otpblendtrue \ifotpblend \def\otpmix{70}  \colorlet{otpM0}{blue!30}     \colorlet{otpM1}{orange!50}   \colorlet{otpK0}{green!16}      \colorlet{otpK1}{green!70!black}     \colorlet{otpA}{otpM0!\otpmix!otpK0}  \colorlet{otpB}{otpM0!\otpmix!otpK1}  \colorlet{otpC}{otpM1!\otpmix!otpK0}  \colorlet{otpD}{otpM1!\otpmix!otpK1}  \else \colorlet{otpM0}{gray!25}\colorlet{otpM1}{gray!25}\colorlet{otpK0}{gray!25}\colorlet{otpK1}{gray!25}\colorlet{otpA}{blue!22}\colorlet{otpB}{orange!35}\colorlet{otpC}{green!30!teal!35}\colorlet{otpD}{violet!25}\fi 

\newcommand{\mlabels}{\node[above] at (.5,2) {$\p{m}{=}0$};
    \node[above] at (1.5,2) {$\p{m}{=}1$};}
\newcommand{\mweights}{\node[below, weight, strut sized] at (.5,0) {$1-p$};
    \node[below, weight, strut sized] at (1.5,0) {$p$};}
\newcommand{\rowlabels}[1]{\node[left] at (0,1.5) {$\p{#1}{=}0$};
    \node[left] at (0,.5) {$\p{#1}{=}1$};}
\newcommand{\halfweights}{\node[right, text=otpweight] at (2,1.5) {$\frac12$};
    \node[right, text=otpweight] at (2,.5) {$\frac12$};}
\newcommand{\dcell}[6]{\fill[#3] (#1,#2) -- (#1,#2+1) -- (#1+1,#2+1) -- cycle;
    \fill[#4] (#1,#2) -- (#1+1,#2) -- (#1+1,#2+1) -- cycle;
    \draw (#1,#2) -- (#1+1,#2+1);
    \node[tri] (#6u) at (#1+.32,#2+.7) {$\p{#5}{=}0$};
    \node[tri] (#6l) at (#1+.68,#2+.3) {$\p{#5}{=}1$};}
\newcommand{\sqframe}{\draw[grid] (0,0) rectangle (2,2);}

\begin{scope}
    \fill[otpM0] (0,0) rectangle (1,2);
    \fill[otpM1] (1,0) rectangle (2,2);
    \draw (1,0) -- (1,2);
    \sqframe \mlabels \mweights
\end{scope}

\node[op] at (2.5,1) {\color{assert}$*$};

\begin{scope}[shift={(3.6,0)}]
    \fill[otpK0] (0,1) rectangle (2,2);
    \fill[otpK1] (0,0) rectangle (2,1);
    \draw (0,1) -- (2,1);
    \sqframe \rowlabels{k} \halfweights
\end{scope}

\node[op] at (6.4,1) {$=$};

\begin{scope}[shift={(7.5,0)}]
    \fill[mA] (0,1) rectangle (1,2);  \fill[mB] (0,0) rectangle (1,1);  \fill[mC] (1,1) rectangle (2,2);  \fill[mD] (1,0) rectangle (2,1);  \draw (1,0) -- (1,2);
    \draw (0,1) -- (2,1);
    \sqframe \mlabels \mweights \rowlabels{k} \halfweights
\end{scope}

\draw[assert, ->, decorate, decoration={snake, amplitude=.5mm, segment length=1.8mm, post length=1.5mm}, thick]
    (10.25,1) -- (11.65,1)
    node[midway, above=1mm, font=\tiny, text=assert] {$*\,\sure{\p{c} = \p{m} \mathbin{\xor} \p{k}}$};

\begin{scope}[shift={(12.8,0)}]
    \node[above left=0pt] at (0,2) {\color{assert}$P$};
    \dcell{0}{1}{mA}{zero}{c}{P00}   \dcell{1}{1}{zero}{mC}{c}{P10}   \dcell{0}{0}{zero}{mB}{c}{P01}   \dcell{1}{0}{mD}{zero}{c}{P11}   \draw (1,0) -- (1,2);
    \draw (0,1) -- (2,1);
    \sqframe \mlabels \mweights \rowlabels{k} \halfweights
\end{scope}

\node[op] at (15.6,1) {$=$};

\begin{scope}[shift={(16.8,0)}]
    \dcell{0}{1}{mA}{zero}{k}{R00}   \dcell{1}{1}{zero}{mD}{k}{R10}   \dcell{0}{0}{zero}{mB}{k}{R01}   \dcell{1}{0}{mC}{zero}{k}{R11}   \draw (1,0) -- (1,2);
    \draw (0,1) -- (2,1);
    \sqframe \mlabels \mweights \rowlabels{c} \halfweights
\end{scope}

\node[op] at (19.7,1) {$\proves$};

\begin{scope}[shift={(20.8,0)}]
    \node[above left=0pt] at (0,2) {\color{assert}$Q$};
    \fill[mA] (0,1) rectangle (1,2);  \fill[mB] (0,0) rectangle (1,1);  \fill[mD] (1,1) rectangle (2,2);  \fill[mC] (1,0) rectangle (2,1);  \draw (1,0) -- (1,2);
    \draw (0,1) -- (2,1);
    \sqframe \mlabels \mweights \rowlabels{c} \halfweights
\end{scope}

\end{tikzpicture} }
  \caption{An illustration of the argument for the OTP entailment.}
  \label{fig:otp-illustrated}
\end{figure}
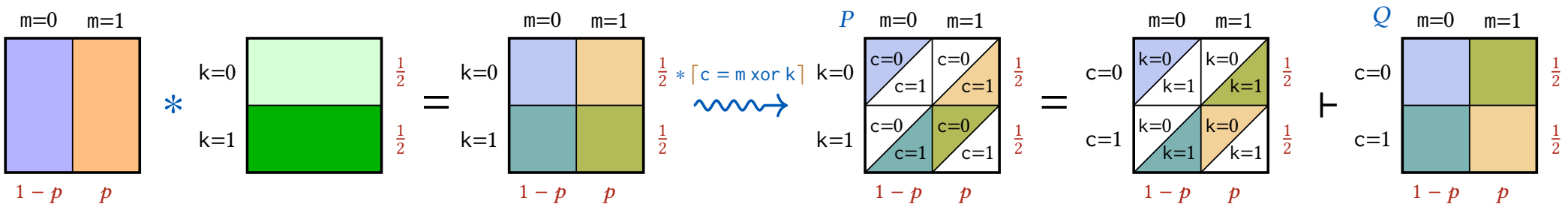

The key insight of our SMT encoding is that for a certain fragment of \Bluebell{} assertions the witnesses for those quantifiers can be extracted from the syntax of assertions itself.
We give the intuition of the construction by articulating it on the OTP example.
Consider the assertion
$
  \distAs{\p{m}}{\Ber(p)} * \distAs{\p{k}}{\Ber(0.5)}:
$
its semantics holds on a probability space $\psp$ if there \emph{exist}
two probability spaces $\psp_1$ and $\psp_2$ so that
$\psp$ can be seen as a refinement of their independent product,
$\psp_1$ distributes \p{m} as a coin with bias~$p$,
and
$\psp_2$  distributes \p{k} as an unbiased coin.
For this specific assertion,
$\psp_1$ and $\psp_2$ can be canonically chosen to be the minimal ones that
can measure the random variables~\p{m} and~\p{k}.
To give an intuition for what this means, we depict the probability spaces
in \cref{fig:otp-illustrated}:
each square represents the set of possible states (\ie valuations of all variables).
A probability space over states specifies two components:
\begin{enumerate*}
  \item a \emph{\pre\sigma-algebra}, which describes (roughly speaking)
        the relevant set of events (\ie sets of states) of which we can
        measure the likelihood, and
  \item a probability measure for each event in the \pre\sigma-algebra.
\end{enumerate*}

In the illustration, the cells represent the events and the coefficients
at the margin indicate their probability.
For example, the leftmost probability space in \cref{fig:otp-illustrated}
can only measure the value of \p{m} and thus lumps together all the states
that agree on \p{m}; therefore the space only contains two events,
one for $\p{m}=0$ and the other for $\p{m}=1$, and assigns them probability
$(1-p)$ and~$p$ respectively: it satisfies $\distAs{\p{m}}{\Ber(p)}$.
Note that each likelihood is assigned to the whole event, and we cannot determine which specific states within each event carry the likelihood.
We say the space \emph{measures}~\p{m} (but neither \p{k} nor \p{c}),
and the cells in \cref{fig:otp-illustrated} depict the \emph{atomic events},
\ie the (disjoint) events that cannot be expressed as unions of other events.

The next square in \cref{fig:otp-illustrated} depicts a space that
satisfies $\distAs{\p{k}}{\Ber(0.5)}$. To do so, it only needs events
that pin down the value of \p{k}; each event contains states that have
any value for \p{m}.
The independent product of the first two spaces is depicted in the third
square:
its events can pin down the value of both \p{m} and \p{k} (but not \p{c})
and the likelihood of a cell is the product of the likelihood of the events that
contained that cell in the original spaces
(\eg $\probof{\p{m}=1,\p{k}=1} = p / 2$).
To describe a space that satisfies the assumption~$P$ of the \eqref{eq:key-ideas:otp-entailment} entailment, we need to also satisfy $ \asequal{\p{c}}{\code{m xor k}} $; this assertion also has a canonical satisfying space which,
when combined with the one supporting $ \distAs{\p{m}}{\Ber(p)} * \distAs{\p{k}}{\Ber(0.5)} $, gives the space depicted in the fourth square of \cref{fig:otp-illustrated}.
The addition of information about the value of~\p{c} refines the cells of the space
so the events can pin down its value too.
Since the assertion says that $\p{c}=\code{m xor k}$ with probability~1,
all the cells where the predicate does not hold now have probability~0,
which is represented in the figure by making the impossible cells white.
Any further refinement of the cells (\ie by adding information about other variables) would not alter satisfiability of~$P$; it can be shown that
any space satisfying~$P$ would be a refinement of the space we just constructed.

Applying the same ideas to the conclusion~$Q$ of the \eqref{eq:key-ideas:otp-entailment} entailment,
one obtains the minimal satisfying model shown as the rightmost square in \cref{fig:otp-illustrated}. Note that~$Q$ talks about the independence of \p{m} and \p{c} and cannot measure \p{k}.
With these minimal models $\psp_P $ for~$P$ and $\psp_Q$ for~$Q$,
the entailment reduces to proving that $\psp_P$ \emph{refines} $\psp_Q$:
it can represent every event of~$\psp_Q$ as unions of its own events, and it assigns the
same likelihood to them.
The idea underlying our SMT encoding is that
the check for a refinement corresponds to finding a map~$f$ from the atomic events
of~$\psp_P$ to the atomic events of~$\psp_Q$ such that,
for every atomic event~$X$ of $\psp_Q$,
$
  \probOf_{\psp_Q}{X} = \Sum_{Y \in \inv{f}(X)}\probOf_{\psp_P}{Y}.
$
Such a function, called an \emph{inclusion map},
can be found by an SMT solver as soon as
one can represent the minimal models involved,
which is not something that can be done for general assertions.

\subsubsection{A Fragment for SMT Encoding}

The method we described for proving \eqref{eq:key-ideas:otp-entailment}
can be generalized: construct minimal models and then find an inclusion map.
For the method to be applicable to $P \proves Q$ we need two properties:
both $P$ and $Q$ must have a unique minimal model, and this model needs
to be finitely representable.
These are the two properties that define the fragment amenable to our SMT encoding.

The minimal model constraint, which we call \emph{\precision}, is a known concept in separation logic~\citep{DBLP:journals/toplas/OHearnYR09,DBLP:journals/pacmpl/ZilbersteinST26}:
an assertion~$P$ is \precise when it has a unique minimum model (or none at all).
For \Bluebell{} assertions, \precision{} can be verified by a simple syntactic check; in particular, \precision{} is closed under the main connectives of the logic (separation and conditioning) but, crucially, not under existential quantification, classical conjunction, and disjunction.
Even though \precision is a known concept in the literature, we are the first to exploit it to automate entailment of probabilistic assertions. In particular, we show in \cref{sec:smt-encoding} how to compute the minimum model inductively on the syntax of $P$, and how to use it in the encoding of entailment.

\Precision alone is not enough to guarantee that entailments can be written as SMT formulae.
To encode the OTP example, we need to write a sum over all atomic events, but there is no SMT formula for a sum over an unbounded symbolic range.\footnote{There are some workarounds, such as uninterpreted or recursive functions, but they do not work well in our setting because the function to sum is unstructured. The encoding also needs a formula for each state in the premise, preventing the encoding when the range is unbounded. The details are described in \cref{sec:smt-encoding}.} So the encoding is only possible when the number of atomic events is finite and known at encoding time.
Consider generalizing OTP so that the message and the key are sampled from $\Int_n$, the integers modulo~$n$, for arbitrary~$n$.
Then for any~$\prob$, the following holds:
\begin{equation}\label{eq:key-ideas:otp-symbolic}
    \distAs{\p{m}}{\prob} * \distAs{\p{k}}{\Unif(n)} * \asequal{\p{c}}{\code{(m + k) \% n}}
    \proves
    \distAs{\p{m}}{\prob} * \distAs{\p{c}}{\Unif(n)}
    \tag{OTP$_n$}
\end{equation}
This can be encoded as an SMT formula only for a fixed~$n$.
Therefore, only assertions that involve distributions whose support is known and finite can be encoded. We call these \emph{finitary} assertions.

These two constraints---finitarity and \precision{}---define the fragment of assertions for which we are able to encode entailments $P \proves Q$ in the SMT solver.
In particular, if the theory of expressions that appear in the assertions is decidable,
then entailment between assertions in this fragment is decidable (\cref{th:entailment-decidable}).
This is a non-trivial result since entailment in the logic of bunched implications (BI), the assertion logic underpinning separation logics, is in general undecidable~\citep{galatos_et_al:LIPIcs.LICS.2026.46}.

\subsubsection{The Boundaries of SMT Encoding}
\label{sec:key-ideas:smt-encoding-boundaries}

The result above delimits what the SMT encoding can do for \precise and finitary assertions. However, as we explain next,
the encoding suffers from two problems:
lack of \emph{expressivity} and poor \emph{scalability}.

The expressivity of the encoding is limited by the finitarity and \precision{}
requirements.
Finitarity disallows examples that have infinite (countable) support or are symbolic, like \cref{eq:key-ideas:otp-symbolic}.
\Precision\ is also often not fulfilled by assertions in applications.
A key connective that is very frequent in \Bluebell{} assertions is the (logic-level) existential quantifier $\exists x \st P(x)$, which is not \precise{} even when~$P$ is.
Existentials are often used to \emph{under-specify} the probability distribution of an expression when it is irrelevant. For instance, in security applications like \cref{eq:key-ideas:otp-security}, the target property is \emph{independence} of \p{m} and \p{c}, not their actual distribution.
Therefore, a security goal would have as conclusion:
\begin{equation}\label{eq:key-ideas:otp-own}
    \bigl( \exists \prob_m \st \distAs{\p{m}}{\prob_m} \bigr) * \bigl( \exists \prob_c \st \distAs{\p{c}}{\prob_c} \bigr)
\end{equation}
This assertion is not \precise, and therefore it falls outside of the fragment.

Furthermore, even within that fragment, the SMT encoding suffers from a combinatorial explosion problem.
To write down the constraints for an appropriate inclusion map,
the SMT solver has to compute the probability of every atomic event in the minimal models of~$P$ and~$Q$; but every separating conjunction $P_1*P_2$ in the assertions induces a minimal model that is the Cartesian product of the minimal models of~$P_1$ and $P_2$. This leads to a number of events that is exponential in the size of the formula and quickly becomes intractable. Our experiments confirm this exponential behavior in idiomatic examples (see \cref{fig:otp-scale-out}).
Therefore, for many applications the SMT encoding does not apply, and it does not scale with the size of assertions even when the encoding is possible.

\subsection{Syntax-Directed Proof Search in \Bluebell{}}\label{sec:key-ideas:automated-bluebell}
\Bluebell{} offers a proof system to prove entailment axiomatically, removing the need to examine probability spaces directly. Thanks to the compositionality of the proof system, \Bluebell's human-driven derivations can
be very succinct.
For example, a goal like
\begin{equation}\label{eq:use-sep}
  \isBer[p]{\p{x}} * \isUnif{\p{y}} * \isUnif{\p{z}} \proves
    ( \exists \prob_1 \st \distAs{\p{y}}{\prob_1} )
    *
    ( \exists \prob_2 \st \distAs{\p{x}}{\prob_2} )
\end{equation}
holds; it is neither \precise{} nor finitary, but it is easy to discharge using \Bluebell's rules:
unused assumptions (like the one on \p{z}) can always be discarded
(\Bluebell{} is \emph{affine});
by using the standard BI rule~\ref{rule:star-mono} in \cref{fig:key-ideas:inference-rules}
we can reduce the goal to proving
$ \isBer[p]{\p{x}} \proves \exists \prob \st \distAs{\p{x}}{\prob} $
and
$ \isUnif{\p{y}} \proves \exists \prob_1 \st \distAs{\p{y}}{\prob_1}  $
separately, which are discharged by the usual existential introduction rule.
Notice how \ref{rule:star-mono} avoids the combinatorial explosion
induced by the ``cross-product-like'' semantics of~$*$.

Relying on separation alone, however, is not sufficient in the probabilistic
setting, and \Bluebell{} provides some more advanced constructs to deal with this.
We quickly review these more general patterns of compositional reasoning
in \Bluebell{} on an example, the challenges they bring, and
the key ideas that enable the design of \thetool.

\subsubsection{Matching Distributed-As Assertions}
\label{sec:key-ideas:match-distas}

Looking back at~\eqref{eq:use-sep} and how it is solved using
\ref{rule:star-mono}, we can make two observations.
First, \ref{rule:star-mono} allows an arbitrary split of resources.
Without guidance, a backtracking guess would be prohibitively slow.
To understand which split of resources has a chance of success,
we anchor the choice on the distributed-as
resources $\distAs{\aexpr}{\prob}$.
In the example, the variables involved in the assertion suggest only one
possible split.
This simple idea has been exploited
by previous work on automation of heap separation logic, such as Smallfoot~\citep{DBLP:conf/aplas/BerdineCO05,DBLP:conf/fmco/BerdineCO06} and Lithium~\citep{DBLP:conf/pldi/SammlerLKMD021,DBLP:phd/dnb/Sammler23}. In those works, a fundamental insight is that a points-to predicate $\aexpr \pointsto v$ in the conclusion \emph{must} match the same predicate in the premise: if the premise does not ensure that the memory location at $\aexpr$ exists and contains value $v$, the conclusion cannot ensure it either.
In \Bluebell{} there is no $\pointsto$ predicate, but we realize that the distributed-as assertion $\distAs{\aexpr}{\prob}$ plays the same role: the only way this predicate can be true in the conclusion is if the premise describes the distribution of $\aexpr$.
For instance, in the symbolic OTP the premise ensures that $\distAs{\p{m}}{\prob}$, so this fact holds in the conclusion.

\begin{figure}[btp]
    \adjustfigure
    \mprset{andskip=15pt}
    \begin{proofrules}
        \infer*[lab=$*$-mono]{
    P_1 \proves Q_1 \\
    P_2 \proves Q_2
}{
    P_1 * P_2 \proves Q_1 * Q_2
}
         \label{rule:star-mono}

        \infer*[lab=c-\precise{}-unframe]{
    P : \Precise
}{
    \cond{\prob}{v}{(P * \asequal{\aexpr}{v} * K(v))}
    \proves
    P * \cond{\prob}{v}{(\asequal{\aexpr}{v} * K(v))}
}
         \label{rule:c-precise-unframe-simpl}

        \infer*[lab=c-unit-r]{}{
    \distAs{\aexpr}{\mu}
    \lequiv
    \cond{\prob}{v}\asequal{\aexpr}{v}
}
         \label{rule:c-unit-r}

        \infer*[lab=c-cons]{
    \forall v \in \psupp(\prob) \st
    K_1(v) \proves K_2(v)
}{
    \cond{\prob}{v}{K_1(v)}
    \proves
    \cond{\prob}{v}{K_2(v)}
}
         \label{rule:c-cons}

        \infer*[lab=c-frame]{}{
    P * \cond{\prob}{v}{K(v)}
    \proves
    \cond{\prob}{v}{(P * K(v))}
}
         \label{rule:c-frame}

        \infer*[lab=uniform-transfer]{
    f \text{ invertible}
}{
    \distAs{\aexpr}{\Unif(n)}
    \lequiv
    \distAs{f(\aexpr)}{\Unif(n)}
}
         \label{rule:uniform-transfer}
    \end{proofrules}
    \Description{See caption}
    \caption{Representative subset of \Bluebell{} rules.}
    \label{fig:key-ideas:inference-rules}
\end{figure}

The second observation is that the probabilistic setting introduces a new, unique challenge to this idea: an assertion $\distAs{\aexpr}{\prob}$ in the conclusion may be determined by a different expression $\aexpr'$ in the premise.
For instance, one such case is described by \cref{rule:uniform-transfer}: even if two expressions $\aexpr$ and $\aexpr'$ are different, they play the role of the same ``memory location'' if they are uniformly distributed and related by an invertible function.
For example,
$\distAs{\p{k}}{\Unif(n)} \proves \distAs{\p{k}+m \code{\%} n}{\Unif(n)}$ because the function $f(k) = \code{(k+m)\%n}$ is invertible for $k\in\Int_n$.
This and other probabilistic-specific rules are implemented in a self-contained matching function in \thetool{}'s SL solver (see \cref{sec:symbolic-solver:matching-dist-as}).

In short, the key idea is that distributed-as assertions $\distAs{\aexpr}{\prob}$ play the role of points-to predicates in heap separation logic: they anchor the proof search, so long as the matching accounts for the ways in which the probabilistic setting lets one expression determine the distribution of another.

\subsubsection{Dealing with Correlations}
\label{sec:key-ideas:conditioning}

In heap separation logic, a $\aexpr \pointsto v$ predicate found in both the premise and the conclusion is simplified on both sides of an entailment through \cref{rule:star-mono} and the tautology $P \proves P$, thus making progress in the derivation. Both Smallfoot~\citep[\S~4]{DBLP:conf/aplas/BerdineCO05} and Lithium~\citep[\S~3.5, rule~\textsc{li-exhale-atom-cancel}]{DBLP:phd/dnb/Sammler23} follow this approach.
However, the same principle leads to a dead end in probabilistic separation logics. In fact, that would lead to the derivation
\[
\infer*{
    \distAs{\p{k}}{\Unif(n)} * \asequal{\p{c}}{\code{(m + k) \% n}} \proves \distAs{\p{c}}{\Unif(n)}
}{
    \distAs{\p{m}}{\prob} * \distAs{\p{k}}{\Unif(n)} * \asequal{\p{c}}{\code{(m + k) \% n}} \proves \distAs{\p{m}}{\prob} * \distAs{\p{c}}{\Unif(n)}
}
\]
but the top entailment does not hold!
\Cref{rule:star-mono} is sound, so nothing wrong has been proved;
but, unlike the cancellation of points-to predicates,
this step is not invertible: it has reduced a goal that can be proven to one that cannot.
The reason is that, without any additional information, \p{m} could be correlated with \p{k}.
The issue here is that removing $\distAs{\p{m}}{\prob}$ forgets the fact that \p{m} is \emph{independent} of \p{k}.
Luckily, \Bluebell{} provides a tool to remember the independence information while still simplifying the goal: the \emph{conditioning modality}~$\CMod{\prob}$.
Roughly speaking, the assertion
$ \cond \prob v {\asequal{\aexpr}{v} * P(v)} $
holds on a probability space~$\psp$
if the random variable~$\aexpr$ is distributed as $\prob$ and,
for all~$v$,
$P(v)$ holds on the space~$\psp$ conditioned on~$\aexpr=v$.
This allows reasoning by case analysis on the value of~$\aexpr$.

\Bluebell{} has a rich set of rules to work with conditioning:
an excerpt is in \cref{fig:key-ideas:inference-rules}.
In the example above, we want to use conditioning to ``forget'' the distribution of \p{m} but remember its independence from \p{k}. To do so, we first introduce a conditioning on \p{m} using \cref{rule:c-unit-r} and push all the other information inside the conditioning with \cref{rule:c-frame}:
\[
\distAs{\p{m}}{\prob} * \distAs{\p{k}}{\Unif(n)} * \asequal{\p{c}}{\code{(m + k) \% n}}
\proves \cond{\prob}{v}{(\asequal{\p{m}}{v} * \distAs{\p{k}}{\Unif(n)} * \asequal{\p{c}}{\code{(m + k) \% n}})}
\]
This fixes, on each branch of the conditioning,
the value of \p{m} to be the deterministic value~$v$.
Now the correlations of \p{m} with the other variables
are recorded as dependencies of the other variables on~$v$.
In this case, only \p{c} is dependent on $v$ (via $\p{m}=v$).
Thanks to \cref{rule:c-cons},
having conditioned on \p{m} allows us to rewire these dependencies
by case analysis on~$v$.
For example, under the $\asequal{\p{c}}{\code{(m + k) \% n}}$ constraint,
by an application of \ref{rule:uniform-transfer} with $f(k) = (v+k)\code{\%}n$,
we can derive $
  \distAs{\p{k}}{\Unif(n)} \proves \distAs{\p{c}}{\Unif(n)}
$ under the conditioning.

The previous step showed how to \emph{introduce} a conditioning.
Our overall conclusion~$Q$ is, however, not expressed as a conditioning on \p{m},
and therefore we will need to also \emph{eliminate} the conditioning to complete the entailment.
The act of eliminating conditioning can be seen as an application of \cref{rule:c-frame} in reverse; the ``unframing'' right-to-left version of the rule, $\CC\eta v . (P(v) * F) \proves (\CC\eta v . P(v)) * F$, is however false in general!
Other probabilistic separation logics~\citep{DBLP:journals/pacmpl/ZilbersteinST26,DBLP:journals/corr/abs-2605-13765,DBLP:journals/pacmpl/MatsushitaHWD26} identified a general condition to make unframing from a conditioning sound:
\precision{} again!
By following the same idea, we obtain \cref{rule:c-precise-unframe-simpl}.\footnote{We show this rule is valid in the \Bluebell{} model, although the rule was not included in the original paper~\citep{DBLP:journals/pacmpl/BaoDF25}.}

Armed with this machinery, we observe that $\distAs{\p{c}}{\Unif(n)}$ is \precise (\cref{rule:precise-dist}) and therefore the entailment
\[
\cond{\prob}{v}{(\asequal{\p{m}}{v} * \distAs{\p{c}}{\Unif(n)})} \proves \distAs{\p{m}}{\prob} * \distAs{\p{c}}{\Unif(n)}
\]
is proved with \cref{rule:c-precise-unframe-simpl,rule:c-unit-r}. Now we are in the position to apply \cref{rule:c-cons} and reduce the original goal to:
\[
\infer*{
    \forall v \in \psupp(\prob) \st
    \bigl(  \asequal{\p{m}}{v} * \distAs{\p{k}}{\Unif(n)} * \asequal{\p{c}}{\code{(m + k) \% n}}
    \proves
    \distAs{\p{c}}{\Unif(n)}  \bigr)
}{
    \distAs{\p{m}}{\prob} * \distAs{\p{k}}{\Unif(n)} * \asequal{\p{c}}{\code{(m + k) \% n}} \proves \distAs{\p{m}}{\prob} * \distAs{\p{c}}{\Unif(n)}
}
\]
We make this pattern, proved above and summarized in \cref{rule:solver-simplify-precise}, the cornerstone of the \thetool\ solver:
the matching of resources across separating conjunctions described in
\cref{sec:key-ideas:match-distas} is used to drive the application
of \cref{rule:solver-simplify-precise} to retain as much information as possible
from the matched resources.

In short, the key idea is to \emph{condition} on a matched resource instead of cancelling it: cancelling forgets that the resource was independent of the rest, whereas conditioning remembers it, and \precision of the conclusion is exactly what allows us to eliminate the conditioning afterwards.
This motivates the next challenge: what to do when the assertion in the
conclusion is not \precise?

\subsubsection{The Quest for (Symbolic) \Precision}
\label{sec:key-ideas:quest-for-precision}

To see a concrete example where the \precision\ side condition of
\cref{rule:solver-simplify-precise} is a blocker,
consider the variant of the symbolic OTP with the conclusion replaced by \cref{eq:key-ideas:otp-own}, namely the entailment:
\begin{equation}\label{eq:key-ideas:otp-own-entailment}
    \distAs{\p{m}}{\prob} * \distAs{\p{k}}{\Unif(n)} * \asequal{\p{c}}{\code{(m + k) \% n}}
    \proves
    \bigl( \exists \prob_m \st \distAs{\p{m}}{\prob_m} \bigr) * \bigl( \exists \prob_c \st \distAs{\p{c}}{\prob_c} \bigr)
\end{equation}

The existential quantifiers in the entailment are not \precise; therefore, the derivation shown above using \cref{rule:solver-simplify-precise} is no longer valid.

To eliminate existential quantifiers and make assertions \precise, we have to provide a witness. Given an entailment $P \proves \exists {x} \st Q({x})$, a witness $v$ such that $P \proves Q(v)$ solves the goal. This can be thought of as a cut in the proof, where $Q(v)$ is the intermediate assertion: $Q(v) \proves \exists {x} \st Q({x})$ is trivial.
Again, we take inspiration from previous work on heap separation logic~\citep{DBLP:conf/popl/CalcagnoDOY09,DBLP:conf/pldi/SammlerLKMD021,DBLP:conf/pldi/MulderKG22}.
In those works, existential quantifiers are solved using $\pointsto$ predicates.
In \Bluebell{}, we use distributed-as assertions.

Suppose the conclusion $\exists \;\eprob \st Q(\eprob)$ contains a predicate $\distAs{\aexpr}{\eprob}$ for the existentially quantified variable (evar) $\eprob$. If an assertion $\distAs{\aexpr}{\probalt}$ appears in the premise, it forces the distribution of $\aexpr$ to be $\probalt$ in the conclusion, too. Thus, the only witness that can work for $\eprob$ is $\probalt$. For any other witness $\probalt' \neq \probalt$, the first half of the cut does not hold: $P \notproves Q(\probalt')$.
The SL solver can thus replace $\eprob$ with $\probalt$ in the conclusion and remove the evar.

More generally, the solver can unify the evar with the distribution of $\aexpr$ in the premise to obtain a symbolic witness for the existential quantifier. As in \cref{sec:key-ideas:match-distas}, this matching can be extended to any distributed-as assertion in the premise that pins down the distribution of $\aexpr$.
\thetool{}'s SL solver implements this idea in the same matching function, and uses it to find symbolic witnesses for existentially quantified distributions that appear on the right of $\distAs{\aexpr}{\prob}$ assertions. Our empirical evaluation in \cref{sec:experiments} shows that restricting to this class of existential quantifiers still allows expressing many interesting properties.

In the entailment in \cref{eq:key-ideas:otp-own-entailment}, the SL solver first unifies the evar $\prob_m$ with the distribution $\prob$ of \p{m} in the premise. Then, it uses \cref{rule:uniform-transfer} to match $\distAs{\p{c}}{\prob_c}$ with $\distAs{\p{k}}{\Unif(n)}$ thanks to the hypothesis $\asequal{\p{c}}{\code{(m + k) \% n}}$, thus removing both existential quantifiers and reducing to the entailment in \cref{eq:key-ideas:otp-symbolic}.

In short, the key idea is that the same matching that drives the proof search also recovers \precision: unifying an existentially quantified distribution with the distribution that the premise assigns to the same expression yields the only witness that can work.

\subsection{Comparing and Combining the Approaches}
\label{sec:key-ideas:sl+smt}

We implemented these ideas in the \thetool{} tool. The evaluation in \cref{sec:experiments} clearly indicates that the deductive approach provides an advantage (see in particular the scale test in \cref{sec:experiments:otp-scale-test}).
The two approaches are not necessarily in competition, however: the solver becomes more powerful when given the option to use the SMT encoding on smaller subgoals generated by the proof search.

\thetool{}'s SL solver reasons about high-level probabilistic independence, but some proofs require low-level fiddling with the probabilities of each individual event. As an example, consider the von Neumann trick~\citep{VonNeumann51} that extracts a fair coin flip from a stream of biased coin flips. The algorithm takes a pair of coin flips from the stream; if they are different then it returns the value of the first coin, if they are equal it discards them and tries again with the next pair of coin flips. As long as each pair is independent of the others, the result is a fair coin flip.

This example, already considered by other probabilistic separation logics~\citep{DBLP:journals/pacmpl/BaoDF25,DBLP:journals/pacmpl/ZilbersteinST26}, has at its core the entailment below, where $p \in [0, 1]$ is a universally quantified bias on the two coin flips \p{c1}, \p{c2}.
\begin{equation}\label{eq:key-ideas:von-neumann-trick}
    \sure{\p{c1} \neq \p{c2}} * (\distAs{\p{c1}}{\Ber(p)} \land \distAs{\p{c2}}{\Ber(p)})
    \proves
    \distAs{\p{c1}}{\Ber(0.5)}
\end{equation}
In \Bluebell{}, the proof is ``a reformulation of [the distribution] $\mu_0$''~\citep[\S~G.6]{DBLP:journals/corr/abs-2402-18708}, which corresponds to rearranging the probabilities of events to prove that $\distAs{\p{c1}}{\Ber(0.5)}$. This step is not dictated by the syntax of the assertion, but by the target distribution that we want to prove. This means that the syntax-directed approach of the SL solver is insufficient to prove it.
However, we have already discussed how to match the probabilities of each state to check an entailment: this is exactly what the SMT encoding does! Thus, instead of implementing a dedicated rewriting system for distributions in the SL solver, we discharge such goals in the SMT encoding.

Unity is strength here: the premise in \cref{eq:key-ideas:von-neumann-trick} is not \precise because it contains an $\land$, but the SL solver simplifies it to a finitary and \precise{} entailment, so it can be encoded as an SMT formula and proved by the SMT solver.

In short, the key idea is a division of labor: the SL solver exploits independence to break large goals apart, and the SMT encoding settles the small \precise and finitary goals that come down to the probabilities of individual events.

 \section{\Bluebell{} in a Nutshell}
\label{sec:bluebell}

\thetool{} checks entailments between unary \Bluebell{} assertions. In this section, we briefly describe the model and the syntax of \Bluebell{} assertions from the original paper that we use in our tool.
The few new results are proved in \appendixref{sec:app:probability-spaces,sec:app:logic}.

\subsection{A Model of Probabilistic Resources}

Our model is based on \Bluebell{}'s with two main simplifications.
First, \Bluebell{} model includes permissions to handle mutable state. Since \thetool{} is only interested in entailments between assertions without programs, state is immutable and therefore we don't consider permissions. This is equivalent to fixing permission $1$ on every variable for every assertion.
Second, \Bluebell{} consider relational goals, while in this work we focus only on the \emph{unary} fragment. Therefore, we can instantiate the model with a signleton index set, and present it simplified.

\Bluebell{} uses as model a ``ordered unital resource algebra'' (RA)~\citep{DBLP:journals/pacmpl/KrebbersJ0TKTCD18} made of probability spaces. In the following, $\Store \is \Var \to \Val$ is the set of program states, defined as total functions from variables to values.
Differently than the original \Bluebell{}, we follow \citet{DBLP:journals/corr/abs-2605-13765} in considering \emph{complete} probability spaces. The resources in our model are equivalence classes of probability spaces with the same completion. The minor technical differences do not impact the proofs or the rules.

\begin{definition}
    A probability space $\psp \of \ProbSp(\Store)$ is pair $(\salg, \prob)$ of a \salgebra and a probability measure.
    The \emph{extension partial order}~$\extTo$ is defined as
    $
    (\salg_1, \prob_1) \extTo (\salg_2, \prob_2) \is
    \salg_1 \subs \salg_2 \land \prob_1 = \restr{\prob_2}{\salg_1}.
    $

    For a probability space $\psp$, we denote by $\Completion(\psp)$ its completion.
    The \emph{completion extension (partial) pre-order} $\extToC$ is $\psp_1 \extToC \psp_2$ if and only if $\Completion(\psp_1) \extTo \Completion(\psp_2)$.
    This induces the equivalence relation $\psp_1 \simC \psp_2$ whenever $\Completion(\psp_1) = \Completion(\psp_2)$.
    Let $\eqclass{\psp}$ be the equivalence class of $\psp$ with respect to $\simC$.

    For a set $S \subs \powerset(\Store)$, let $\sigcl{S}$ be the smallest \salgebra containing $S$.
    Given $(\salg_1, \prob_1), (\salg_2, \prob_2) \in \ProbSp(\Store)$, their \emph{independent product}~\citep{Li0H23} is the probability space $(\sigcl{\salg_1 \union \salg_2}, \prob) \in \ProbSp(\Store)$ where for all~$ \event_1 \in \salg_1, \event_2 \in \salg_2 $, $\prob(\event_1 \inters \event_2) = \prob_1(\event_1) \cdot \prob_2(\event_2)$.
    Let $ \psp_1 \iprod \psp_2 $ be the unique independent product of $\psp_1$ and $\psp_2$ when it exists, and be undefined otherwise.
\end{definition}

\begin{definition}[Probability Spaces RA]\label{def:pspra}
    Let $\Model \is (\ProbSp(\Store) / \simC) \dunion \set{\invalid}$, the set of probability spaces of $\Store$ up to $\simC$, together with the invalid element $\invalid$.
    The \emph{probability spaces RA} $\PSpRA_\Store$ is the resource algebra
    $(\Model, \raLeq, \raValid, \raOp, \eqclass{\Triv{\Store}})$
    where $\raLeq$ is the completion extension order $\extToC$ with $\invalid$ added as the top element;
    $\raValid(a) \is a \neq \invalid$;
    composition is independent product:
    \[
    a \raOp b \is
    \begin{cases}
        \eqclass{\psp_1 \iprod \psp_2}
        \CASE a=\eqclass{\psp_1}, b=\eqclass{\psp_2}, \text{ and }
        \psp_1 \iprod \psp_2 \text{ is defined}
        \\
        \invalid \OTHERWISE
    \end{cases}
    \]
\end{definition}
Resource composition is well-defined~(\appendixref{lemma:iprod-equiv-classes}).

\begin{figure}[t]
    \adjustfigure
    \begin{align*}
        \pure{\varphi} &\is \fun \wtv. \varphi
        & (\varphi \of \Prop)
        \\
        \distAs{\aexpr}{\prob} & \is \fun a.
        \exists (\salg, \prob) \st
        (\salg,\prob) \raLeq a  *
        \pure{
            \measurable{\aexpr}{\Completion(\salg,\prob)}
            \land
            \prob = \prob \circ \inv{\aexpr}
        }
        \\
        \sure{\aexpr} &\is
        \distAs{\aexpr}{\dirac{\true}}
        & (E \from \Store \to \Bool)
        \\
        P \land Q &\is \fun a.
        P(a) \land Q(a)
        \\
        P * Q &\is \fun a.
        \exists b_1,b_2 \st
        (b_1 \raOp b_2) \raLeq a \land
        P(b_1) \land Q(b_2)
        \\
        \exists \prob \of \Dist(X) \st P(\prob) &\is \fun a.
        \exists \prob \of \Dist(X) \st P(\prob)(a)
        & (P \from \Dist(X) \to \Assrt)
        \\
        \cond{\eta}{v}{P(v)} &\is
        \fun a.
        \begin{array}[t]{@{}r@{\,}l@{}}
            & \exists \salg, \mu, \krnl \st
            (\salg, \mu) \raLeq a
            \land
            \mu = \bind(\eta, \krnl)
            \\ & \; \land \;
            \forall v \in \psupp(\eta) \st
            P(v)(\salg, \krnl(v))
        \end{array}
        & (\eta \of \Dist(A), P \from A \to \Assrt)
    \end{align*}
    \Description{See caption.}
    \caption{Syntax of the assertions in \thetool{}.}
    \label{fig:assertions-syntax}
\end{figure}

Assertions are upward-closed (w.r.t. $\raLeq$) functions $\Model \ucto \Prop$. In \cref{fig:assertions-syntax} we summarize the syntax of assertions in \thetool{}, a subset of \Bluebell{}'s~\citep[\S~4]{DBLP:journals/pacmpl/BaoDF25}.
Assertions $\pure{\varphi}$ (called \emph{pure} assertions) wrap a proposition that does not depend on the resource. The other connectives were already described in \cref{sec:key-ideas}.
Other than these assertions, the surface syntax also includes $\own{\aexpr} \is \exists \prob \of \Dist(X) \st \distAs{\aexpr}{\prob}$. Internally, the implementation desugars it and does not treat it separately.
Entailment is defined in the standard way for RAs:
$
\;P \proves Q
\;\is\;
\forall a \of \Model \st \raValid(a) \implies P(a) \implies Q(a)
$.

\begin{remark}\label{rm:fragment}
    \thetool{} supports only a fragment of the assertion language. In particular, it restricts existential quantifiers and excludes universal quantifiers and disjunctions.
    Existential quantifiers are restricted to distributions only, because the corresponding evars can be eliminated with the technique described in \cref{sec:key-ideas:quest-for-precision}.
    Universal quantifiers can still be expressed at the meta-level (see \cref{sec:symbolic-solver}): for instance, the tool can prove $P(n) \proves Q(n)$ for all integers $n$.
    Disjunctions are the main limitation, but they are notoriously hard to handle in separation logic and linear logic in general. For instance, \citet{DBLP:conf/fmco/BerdineCO06,DBLP:conf/pldi/SammlerLKMD021} also exclude them; Diaframe~\citep[\S~5.3]{DBLP:conf/pldi/MulderKG22} only supports a special class of disjunction that essentially boils down to if-then-else statements.
None of the benchmarks in \cref{sec:experiments} needs disjunction.
\end{remark}

\subsection{\Precise Assertions}\label{sec:bluebell:precise-assertions}
As described in \cref{sec:key-ideas}, \emph{\precise assertions} play a central role in \thetool{}. The next definition is a generalization to arbitrary RAs of supported heap separation logic assertions~\citep{DBLP:journals/toplas/OHearnYR09}.

\begin{definition}[\Precise assertions]\label{def:precise-assertion}
    An assertion $P$ is \emph{\precise} (written $P: \Precise$) if it has no valid model or a unique minimum model:
    \[
    (\forall a \st \raValid(a) \implies \lnot P(a)) \lor (\exists a \st \raValid(a) \land P(a) \land \forall b \st P(b) \implies a \raLeq b) .
    \]
    For $P : \Precise$, we denote by $\minmod(P)$ its minimum model, if it exists, and $\invalid$ otherwise.
\end{definition}

\Cref{fig:precision-rules} shows rules that can be used to syntactically prove \precision. Particularly, conditionings are \precise, but $\exists$ and $\land$ are in general not \precise even when their sub-assertions are.
\begin{figure}
    \adjustfigure \begin{proofrules}
    \infer*[lab=\precise{}-pure]{}{
    \pure{\varphi} : \Precise
}
     \label{rule:precise-pure}

    \infer*[lab=\precise{}-dist]{}{
    \distAs{\aexpr}{\prob} : \Precise
}
     \label{rule:precise-dist}

    \infer*[lab=\precise{}-sure]{}{
    \sure{\aexpr} : \Precise
}
     \label{rule:precise-sure}

    \infer*[lab=\precise{}-star]{
    P, Q : \Precise
}{
    P * Q : \Precise
}
     \label{rule:precise-star}

    \infer*[lab=\precise{}-cond]{
    \forall v \of A \st K(v) : \Precise
    \\\\
    \forall v \of A \st K(v) \proves \asequal{\aexpr}{v}
}{
    \cond{\prob}{v} K(v) : \Precise
}
     \label{rule:precise-cond}
\end{proofrules}
    \Description{Rules for \precision}
    \caption{Rules for \precision}
    \label{fig:precision-rules}
\end{figure}
 \section{SMT Encoding}\label{sec:smt-encoding}

In \cref{sec:key-ideas:smt-encoding} we gave an overview of the encoding of entailments $P \proves Q$ as an SMT formula when $P$ and $Q$ are \precise and finitary.
In this section, we detail how \thetool{} encodes them in the Z3 SMT solver~\citep{DBLP:conf/tacas/MouraB08}.

By definition of \precision, a resource $a$ satisfies $P$ if and only if $\minmod(P) \raLeq a$. This can be used to rewrite entailment checking:
\begin{lemma}\label{prop:entailment-precise-leq}
    If $P, Q : \Precise$, then $P \proves Q$ if and only if $\minmod(Q) \raLeq \minmod(P)$.
\end{lemma}

Therefore, we can reduce checking entailments to inequalities between minimum models. Our SMT encoding is based on \emph{atoms}, the partition representing the \salgebra described informally in \cref{sec:key-ideas:smt-encoding}. The next Lemma makes the connection formal.

\begin{proposition}[{{\citep[Lemma~C.1]{DBLP:journals/corr/abs-2402-18708}}}]
    \label{prop:countable-partition-generated}
    Let $\Outcomes$ be a countable set, and $\salg$ be a \salgebra{} on $\Outcomes$.
    Then there exists a unique countable partition $\Atoms(\salg)$ of~$\Outcomes$ such that $\salg = \closure{\Atoms(\salg)}$.
\end{proposition}

Atoms provide a description of a \salgebra, and the probability distribution assigns a probability to each atom.
Encoding atoms for basic assertion, such as $\sure{\aexpr}$ and $\distAs{\aexpr}{\prob}$, is straightforward. For instance, $\distAs{\aexpr}{\prob}$ has one atom for each possible result of $\aexpr$.

A constraint imposed by this representation is that all atoms with non-null probability must be non-empty, which must be encoded in the SMT alongside the atoms. We call this formula \HasModelConstraint{}, short for ``has model constraint''.
Below we describe the atoms and how \HasModelConstraint{} is encoded for each constructor of \precise assertions. \begin{itemize}
    \item $\pure{\varphi}$ (resp.\ $\sure{\aexpr}$) has a single atom of non-null probability, namely the whole space $\Outcomes$ (resp.\ the set of states in which $\aexpr$ holds), if $\varphi$ (resp.\ $\aexpr$) is satisfiable, and none otherwise. Therefore, $\HasModelConstraint$ requires $\varphi$ (resp.\ $\aexpr$) to be satisfiable.
    \item $\distAs{\aexpr}{\prob}$ has an atom $\atom_v$ for each value $v \in \dom(\prob)$. $\HasModelConstraint(\distAs{\aexpr}{\prob})$ specifies, for every $v$, that either $\prob(v) = 0$ or there is an assignment of variables such that $\aexpr = v$.
    \item $P_1 * P_2$ has an atom $\atom_{v1, v2}$ for each pair of atoms $\atom_{v1} \in \Atoms(P_1)$, $\atom_{v2} \in \Atoms(P_2)$.
    $\HasModelConstraint(P_1 * P_2)$ requires that $\HasModelConstraint(P_1)$, $\HasModelConstraint(P_2)$ and the minimal models of $P_1$ and $P_2$ are independent, that is, $\atom_{v1} \cap \atom_{v2} \neq \emptyset$ whenever both atoms have non-null probability.
    \item $\cond{\prob}{v}{\asequal{\aexpr}{v} * P(v)}$ has an atom $\atom_{v, w}$ for each $v \in \dom(\prob)$ and atom $\atom_w \in \Atoms(P(v))$. $\HasModelConstraint(\cond{\prob}{v}{\asequal{\aexpr}{v} * P(v)})$ requires $\HasModelConstraint(\asequal{\aexpr}{v} * P(v))$ for every value $v \in \dom(\prob)$.
\end{itemize}

Note that, in the above description, the set of atoms is finite if and only if all distributions have finite domain.
The name ``has model constraint'' comes from the following lemma.

\begin{lemma}\label{prop:hmc-characterization}
    \Aprecise assertion $P$ has a valid model if and only if $\HasModelConstraint(P)$ is satisfiable.
\end{lemma}

To use this encoding of the minimum model, we recall that $\raLeq$ is the extension order between probability spaces, that is inclusion between the \salgebra[s] and matching of probabilities. For the rest of this section, we let $(\salg_P, \prob_P) = \minmod(P)$, so $\salg_P$ is a \salgebra and $\prob_P$ is a probability measure on $\salg_P$, and $(\salg_Q, \prob_Q) = \minmod(Q)$.
We restate inclusion between \salgebra[s] in terms of atoms with the lemma below.

\begin{lemma}[{{\citep[Lemma~C.3]{DBLP:journals/corr/abs-2402-18708}}}]
    \label{prop:partition-order}
    Let $S_Q = \cpart[i]{A}$ and
    $S_P = \cpart[j]{B}$ be countable partitions of $\Store$.
    Then $\closure{S_Q} \subseteq \closure{S_P}$ if and only if
    for any $B_j \in S_P$,
    there is a unique $A_i \in S_Q$ such that $B_j \subseteq A_i$.
\end{lemma}

This means that inclusion $\salg_Q \subseteq \salg_P$ can be checked on atoms by finding, for each atom of $\Atoms(\salg_P)$, a containing atom in $\Atoms(\salg_Q)$. Since we can always assume \salgebra[s] to be complete, atoms with probability $0$ are singletons, so we can limit this search to atoms with non-null probability.
To encode this mapping as an SMT formula, we define auxiliary boolean variables $\indicator{\atom}{\atom'}$ for each pair $\atom \in \Atoms(\salg_P)$, $\atom' \in \Atoms(\salg_Q)$ with the intended meaning that $\indicator{\atom}{\atom'}$ is $\true$ if and only if $\atom$ is included in $\atom'$. The resulting \emph{inclusion map} is described by the SMT formula
\begin{align*}
   \indicator{\atom}{\atom'} &\is \text{if } (\prob_P(\atom) > 0 \land \prob_Q(\atom') > 0) \text{ then } (\forall \store \st \store \in \atom \implies \store \in \atom') \text{ else } \false \\
   \InclusionMap{} &\is \LAnd_{\atom \in \Atoms(\salg_P)} (\prob_P(\atom) = 0) \lor \text{exactly\_one\_true}(\indicator{\atom}{\atom'} \vert \atom' \in \Atoms(\salg_Q))
\end{align*}
Note that the inclusion map can only be described as a finite formula when the set of atoms is finite, hence the assumption that $P$ and $Q$ are finitary assertions.

Whenever $\salg_Q \subseteq \salg_P$, the inclusion map assigns each atom of $\salg_P$ to the atom of $\salg_Q$ containing it. Then, the equality $\prob_Q = \restr{\prob_P}{\salg_Q}$ of the probability measures is given by the check that the probability of each atom of $\salg_Q$ equals the sum of the probabilities of the atoms of $\salg_P$ assigned to it. This condition corresponds to the SMT formula
\[
\ProbMatch{} \is \LAnd_{\atom' \in \Atoms(\salg_Q)} \prob_Q(\atom') = \bigl( \Sum_{\atom \in \Atoms(\salg_P)} \text{if } \indicator{\atom}{\atom'} \text { then } \prob_P(\atom) \text{ else } 0 \bigr)
\]

Putting everything together, we observe that $P \proves Q$ if either $P$ has no valid model, or both $P$ and $Q$ have a valid model and both $\InclusionMap{}$ and $\ProbMatch{}$ hold, leading to the encoding below.
\begin{theorem}\label{th:entailment-iff-smt-formula}
    Let $P, Q$ be two \precise and finitary assertions.
    Then $P \proves Q$ if and only if the following formula is satisfiable:
    \[
    \lnot \HasModelConstraint(P) \lor \bigl( \HasModelConstraint(P) \land \HasModelConstraint(Q) \land \InclusionMap{} \land \ProbMatch{} \bigr)
    \]
\end{theorem}

The above formula involves the theory of linear real arithmetic (in $\ProbMatch{}$) together with any theory required by $\bigl( \forall \store \st \store \in \atom \implies \store \in \atom' \bigr)$ in the definition of $\indicator{\atom}{\atom'}$. Since linear real arithmetic is decidable, we get the following result.
\begin{corollary}\label{th:entailment-decidable}
    Let $P, Q$ be two \precise and finitary assertions. If the theories of all expressions $\aexpr$ in $P$ and $Q$ are decidable, then $P \proves Q$ is decidable.
\end{corollary}
 \section{SL Solver}\label{sec:symbolic-solver}

As anticipated in \cref{sec:key-ideas:automated-bluebell}, \thetool{}'s main procedure is an SL-based solver that operates symbolically by using logical rules to simplify entailments, and only attempts the SMT encoding as a last resort.
It exploits a combination of BI rules~\citep{DBLP:journals/pacmpl/KrebbersJ0TKTCD18} and rules specific of \Bluebell{}.

\begin{definition}\label{def:judgment}
    \thetool{} manipulates \emph{judgments} (also called \emph{goals}) of shape $\judgment$.
    $\Lambda$ is the (ordered) list of quantifications under which the judgment should be proved.
    $\Gamma$ is a list of pure $\pure{\hole}$ and sure $\sure{\hole}$ assertions that hold in the current context.
    $P$ and $Q$ are assertions in the syntax of \cref{fig:assertions-syntax}.
    The meaning of a judgment is that, under the quantifications specified by $\Lambda$, $\Gamma * P \proves Q$.
\end{definition}

For brevity, in the rest of this section we will write $\sure{\hole}$ to mean both $\sure{\hole}$ and $\pure{\hole}$, the kind of assertions in $\Gamma$.
Since BI is an affine logic, where \pre*-separated assertions in the premise $P$ are \emph{resources that can be used once}, \thetool{} has to keep track of which resources are available in $P$ at any time. Assertions in $\Gamma$ are persistent, \ie they can be duplicated: $\sure{\aexpr} \lequiv \sure{\aexpr} * \sure{\aexpr}$. Therefore, the tool needs not keep track of their usage, differently than other assertions in $P$.

Inspired by Diaframe~\citep{DBLP:conf/pldi/MulderKG22}, the SL solver follows the standard idea of focusing~\citep{DBLP:journals/logcom/Andreoli92}: it alternates neutral phases, where invertible rules are applied eagerly, to focused phases, where it applies non-invertible rules. The choice of which non-invertible rule to apply is syntax-directed, following several automation tools for (heap) separation logic~\citep{DBLP:conf/pldi/SammlerLKMD021,DBLP:conf/fmco/BerdineCO06,DBLP:conf/pldi/MulderKG22}, and heavily relies on the subroutine \implfun{find_matching_distr} to match distributed-as assertions $\distAs{\aexpr}{\prob}$. On top of that basic core, the SL solver finds witnesses for existential variables (evars) and tries to instantiate universal quantifiers.

\subsection{Invertible Rules}

\begin{figure}[t]
\begin{proofrules}
        \small
        \infer*[lab=merge-and-dist]{
}{
    \distAs{\aexpr_1}{\prob_1} \land \distAs{\aexpr_2}{\prob_2}
    \lequiv
    \exists \prob_{12} \st \pure{\marginal{\prob_{12}}{1} =\prob_1} * \pure{\marginal{\prob_{12}}{2} =\prob_2} * \distAs{(\aexpr_1, \aexpr_2)}{\prob_{12}}
}
         \label{rule:rewriting-merge-and-dist}

        \infer*[lab=sure-and-to-star]{
}{
    \sure{\aexpr} \land P
    \lequiv
    \sure{\aexpr} * P
}
         \label{rule:rewriting-sure-and-to-star}

        \infer*[lab=lift-exists]{
    y \text{ fresh}
}{
    (\exists x \of X \st P(x)) * Q
    \lequiv
    \exists y \of X \st (P(y) * Q)
}
         \label{rule:rewriting-lift-exists}

        \infer*[double, lab=invert-sure-rewrite]{
    \JD \Lambda > \Gamma\subst{x -> \aexpr}, \asequal{x}{\aexpr} ; P\subst{x -> \aexpr} |- Q\subst{x -> \aexpr}
}{
    \JD \Lambda > \Gamma, \asequal{x}{\aexpr} ; P |- Q
}
         \label{rule:invertible-as-rewrite}

        \infer*[double, lab=invert-exists-P]{
    \JD \Lambda, (\forall x \of X) > \Gamma ; P |- Q
}{
    \JD \Lambda > \Gamma ; (\exists x \of X \st P) |- Q
}
         \label{rule:invertible-exist-premise}

        \infer*[double, lab=invert-sure-P]{
    \JD \Lambda > \Gamma, \sure{\aexpr} ; P |- Q
}{
    \JD \Lambda > \Gamma ; \sure{\aexpr} * P |- Q
}
         \label{rule:invertible-frame-persistent}

        \infer*[double, lab=invert-sure-Q]{
    \JD \Lambda > \Gamma ; P |- \sure{\aexpr}
    \\
    \JD \Lambda > \Gamma, \sure{\aexpr} ; P |- Q
}{
    \JD \Lambda > \Gamma ; P |- \sure{\aexpr} * Q
}
         \label{rule:invertible-sure-q}

    \end{proofrules}
\Description{See caption.}
    \caption{Main rewritings and invertible rules applied by \thetool{}.}
    \label{fig:invertible-rules}
\end{figure}

The main invertible steps are presented as inference rules in \cref{fig:invertible-rules}. The single-line ones are rewriting steps that are applied left-to-right inside both $P$ and $Q$. The double-line ones are whole-goal equivalences that are applied bottom-to-top: if the goal matches the shape at the bottom, it can be proved by the goal(s) at the top. The full list is in \appendixref{sec:app:symbolic-solver:invertible-rules}.
The invertible rules are applied to a fixpoint between non-invertible steps to simplify the goal.

\subsection{Matching Distributed-as Assertions}
\label{sec:symbolic-solver:matching-dist-as}

A core operation of the SL solver is determining whether $P$ pins down the distribution of a given expression $\aexpr$. Whenever $Q$ contains $\distAs{\aexpr}{\prob}$, this is used both to simplify the goal (\cref{sec:key-ideas:match-distas}) and to eliminate existential quantifiers (\cref{sec:key-ideas:quest-for-precision}).
\thetool{} implements this matching in the function \implfun{find_matching_distr}. For space reasons, its pseudocode is given only in \ifappendix \cref{fig:app:find-matching-distr} (\additionalmaterialref)\else the \additionalmaterialref\fi{}.

A naive implementation of this function would rely only on syntactic equality, but this is too restrictive. We improve on it as follows.
We say that an assertion \emph{pins down} the distribution of $\aexpr$ to $\prob$ if it is either $\distAs{\aexpr}{\prob}$ or $\cond{\prob}{v}{(\asequal{\aexpr}{v} * K)}$ for some $K$. Both forms entail $\distAs{\aexpr}{\prob}$, the latter via \cref{rule:c-unit-r}.
The implementation looks through the \pre*-conjuncts (the resources) of $P$ for an assertion that pins down:
\begin{enumerate*}[label=(\emph{\alph*})]
    \item the distribution of $\aexpr$ to $\prob$;
    \item when $\prob$ is uniform, the distribution of $f(\aexpr)$ to $\prob$ for an invertible $f$ (justified by \cref{rule:uniform-transfer}); or
    \item the distribution of another $\aexpr'$ to $\prob'$, where $\aexpr = f(\aexpr')$ for some (not necessarily invertible) $f$, in which case $\prob = \bind(\prob', f)$.
\end{enumerate*}
Invertibility is checked using the SMT solver; we discuss its limits in \cref{sec:experiments:threats}.

Together with the distribution of $\aexpr$, the function returns the frame of $P$ that is not consumed to justify it and the unification needed between the distributions according to $P$ and $Q$. The latter is used to synthesize witnesses for evars as discussed in \cref{sec:symbolic-solver:precision}.

\subsection{Syntax-Directed Search}

\begin{figure}[t]
    \adjustfigure[\small]
    \mprset{andskip=14pt}
    \begin{proofrules}
\infer*[lab=solver-c-cons]{
    \JD \Lambda, \forall v \in \psupp(\mu) > \Gamma, \asequal{\aexpr}{v} ; P(v) |- Q(v)
}{
    \JD \Lambda > \Gamma ; \cond{\prob}{v}{(\asequal{\aexpr}{v} * P(v))} |- \cond{\prob}{v}{(\asequal{\aexpr}{v} * Q(v))}
}
         \label{rule:solver-c-cons}

        \infer*[lab=solver-exists-Q]{
    \JD \Lambda, \exists x \of X > \Gamma ; P |- Q(x)
}{
    \JD \Lambda > \Gamma ; P |- \exists x \of X \st Q(x)
}
         \label{rule:solver-exists-q}

        \infer*[lab=solver-and-q]{
    \JD \Lambda > \Gamma ; P |- Q_1
    \\
    \JD \Lambda > \Gamma ; P |- Q_2
    \\
    \Lambda \text{ contains no $\exists$}
}{
    \JD \Lambda > \Gamma ; P |- Q_1 \land Q_2
}
         \label{rule:solver-and-q}

        \infer*[lab=solver-simpl-\precise{}]{
    Q : \Precise \\
    \JD \Lambda, \forall v \in \psupp(\mu) > \Gamma, \asequal{\aexpr}{v} ; P |- Q
}{
    \JD \Lambda > \Gamma ; \distAs{\aexpr}{\mu} * P |- \distAs{\aexpr}{\mu} * Q
}
         \label{rule:solver-simplify-precise}
    \end{proofrules}
\Description{See caption.}
    \caption{Main syntax-directed rules of \thetool{}.}
    \label{fig:syntactic-rules}
\end{figure}

\begin{figure}[t]
    \footnotesize
    \begin{algorithmic}[1]
        \FUNCTION{\implfun{make_step_q}}{$\Lambda, \Gamma, P, Q$}
            \CASEOF{$Q$}
                \OFTHEN{$\sure{\aexpr}$}{\algorithmicif\ $\Gamma \proves \aexpr$ \algorithmicthen\ \algorithmicreturn{} $\emptyset$}\label{line:msq:sure}
                \OFTHEN{$\distAs{\aexpr}{\prob}$}{\algorithmicif\ $\implfun{find_matching_distr}(\Lambda, \Gamma, P, \aexpr, \prob) \neq \bot$ \algorithmicthen\ \algorithmicreturn{} $\emptyset$
}\label{line:msq:dist}
                \OF{$\cond{\prob}{v}{(\asequal{\aexpr}{v} * Q'(v))}$}\label{line:msq:cond}
                    \IF{$\implfun{find_matching_distr}(\Lambda, \Gamma, P, \aexpr, \prob) = (\prob', F)$}
                        \STATE rewrite $\distAs{\aexpr}{\prob'} * F$ into $\cond{\prob}{v}{(\asequal{\aexpr}{v} * K(v))}$ \COMMENT{\cref{rule:c-unit-r,rule:c-frame}}
                        \RETURN $\{ \JD \Lambda, \forall v \in \psupp(\prob) > \Gamma, \asequal{\aexpr}{v} ; K(v) |- Q'(v) \}$ \COMMENT{\cref{rule:solver-c-cons}}
                    \ENDIF
                \ENDOF
                \OFTHEN[\cref{rule:solver-exists-q}]{$\exists x \of X \st Q'(x)$}{\algorithmicreturn{} $\{ \JD \Lambda, \exists x \of X > \Gamma ; P |- Q'(x) \}$}\label{line:msq:exists}
                \OFTHEN[\cref{rule:solver-and-q}]{$Q_1 \land Q_2$}{\algorithmicif\ $\Lambda$ contains no $\exists$ \algorithmicthen\ \algorithmicreturn{} $\{ \JD \Lambda > \Gamma ; P |- Q_1, \ \JD \Lambda > \Gamma ; P |- Q_2 \}$
                }\label{line:msq:and}
                \OF{$Q_1 * Q_2$}\label{line:msq:star}
                    \STATE $G \gets \CALL{\implfun{make_step_q_inner}}{\Lambda, \Gamma, P, Q_1, Q_2} \ORELSE \CALL{\implfun{make_step_q_inner}}{\Lambda, \Gamma, P, Q_2, Q_1}$
                    \IFTHEN{$G \neq \continue$}{\algorithmicreturn{} $G$}
                \ENDOF
            \ENDCASEOF
            \RETURN $\bot$
        \ENDFUNCTION
        \item[]
        \FUNCTION{\implfun{make_step_q_inner}}{$\Lambda, \Gamma, P, Q_1, R$}
            \CASEOF{$Q_1$}
                \OFTHEN[impossible]{$\sure{\aexpr}$}{\algorithmicreturn{} \continue}\label{line:msq:star-sure}
                \OF{$\distAs{\aexpr}{\prob}$}\label{line:msq:star-dist}
                    \IF{$R : \Precise$ \AND $\implfun{find_matching_distr}(\Lambda, \Gamma, P, \aexpr, \prob) = (\prob', F)$}
                        \RETURN $\{ \JD \Lambda, \forall v \in \psupp(\prob) > \Gamma, \asequal{\aexpr}{v} ; F |- R \}$ \COMMENT{\cref{rule:solver-simplify-precise}}
                    \ENDIF
                \ENDOF
                \OF{$\cond{\prob}{v}{(\asequal{\aexpr}{v} * Q'(v))}$}\label{line:msq:star-cond}
                    \IF{$R : \Precise$ \AND $\implfun{find_matching_distr}(\Lambda, \Gamma, P, \aexpr, \prob) = (\prob', F)$}
                        \STATE rewrite $\distAs{\aexpr}{\prob'} * F$ into $\cond{\prob}{v}{(\asequal{\aexpr}{v} * K(v))}$ \COMMENT{\cref{rule:c-unit-r,rule:c-frame}}
                        \RETURN $\{ \JD \Lambda, \forall v \in \psupp(\prob) > \Gamma, \asequal{\aexpr}{v} ; K(v) |- Q'(v) * R \}$ \COMMENT{\cref{rule:solver-c-cons}}
                    \ENDIF
                \ENDOF
                \OFTHEN[impossible]{$\exists x \of X \st Q'(x)$}{\algorithmicreturn{} \continue}\label{line:msq:star-exists}
                \OFTHEN{$Q_1' \land Q_2'$}{\algorithmicreturn{} $\bot$}\label{line:msq:star-and}
                \OFTHEN{$Q_1' * Q_2'$}{\algorithmicreturn{} $\CALL{\implfun{make_step_q_inner}}{\Lambda, \Gamma, P, Q_1', Q_2' * R} \ORELSE \CALL{\implfun{make_step_q_inner}}{\Lambda, \Gamma, P, Q_2', Q_1' * R}$}\ENDCASEOF
            \RETURN \continue
        \ENDFUNCTION
    \end{algorithmic}
    \Description{Pseudocode of the function make\_step\_q.}
    \caption{Pseudocode of \implfun{make_step_q}, the syntax-directed step on the goal $\judgment$. It returns the new goals to prove ($\emptyset$ if the goal is solved) or $\bot$ if no rule applies. \implfun{make_step_q_inner} returns \continue when it cannot make progress on $Q_1$; $a \ORELSE b$ evaluates $b$ only if $a$ returns \continue.}
    \label{fig:make-step-q}
\end{figure}
 
After applying the invertible rules, the tool decides which non-invertible rule to apply by inspecting the syntax of $Q$. \Cref{fig:syntactic-rules} presents the rules, and \cref{fig:make-step-q} gives the pseudocode that makes the decision.
\implfun{make_step_q} tries to make progress on the goal. When the conclusion $Q$ is a \pre*-conjunction of assertions, it relies on \implfun{make_step_q_inner} to inspect individual \pre*-conjuncts one after the other, until it finds one on which it can make progress. The search may skip a \pre*-conjunct and return to it later because replacing an evar with a witness found afterwards can make it solvable.
Each case in the pseudocode is annotated with the rule(s) from \cref{fig:key-ideas:inference-rules,fig:syntactic-rules} justifying it. For simplicity, we omit the management of unifiers and the creation of evar witnesses; they are intertwined in the code but address a separate concern, described in \cref{sec:symbolic-solver:precision}.
Below we motivate some design choices of the algorithm.

\Cref{rule:solver-exists-q} moves the existential quantifier to the meta-level, which forces a single witness across models of $P$. To mitigate this, we allow the witness to depend on any variable bound before it in $\Lambda$, which includes the existentially quantified variables of $P$ thanks to \cref{rule:invertible-exist-premise}.
\Cref{rule:solver-and-q} only applies when $\Lambda$ does not contain existential quantifiers, because otherwise the split would allow the (meta-level) quantifier to get different witnesses in the two sub-goals.
The two steps marked ``impossible'' in \implfun{make_step_q_inner} cannot happen because the invertible \cref{rule:invertible-sure-q,rule:rewriting-lift-exists} prevent them.
When $Q$ is a top-level \pre*-conjunction, the resources in $P$ have to be split between $Q_1$ and $Q_2$. Our approach is standard frame inference: the solver tries to prove $P \proves Q_1$ while keeping track of unused resources, that are then used to prove $Q_2$. This is done by consuming as few resources of $P$ as possible in \implfun{make_step_q_inner} and emitting goals whose premise is the frame $F$.

\subsection{Recovering \Precision}\label{sec:symbolic-solver:precision}

\Cref{sec:key-ideas:conditioning,sec:key-ideas:quest-for-precision} motivate the need for a precise conclusion $Q$; in this section we describe the techniques used by the SL solver to eliminate $\land$ and $\exists$.

The SL solver can deal with two uses of $\land$.
The first corresponds to two unrelated goals with the same premise $P$. In this case, the conclusion $Q = Q_1 \land Q_2$ is a top-level conjunction and is split by \cref{rule:solver-and-q}.
The second corresponds to a description of the distribution of two not necessarily independent expressions $\aexpr_1$ and $\aexpr_2$. In this case, the two are written as $\distAs{\aexpr_1}{\prob_1} \land \distAs{\aexpr_2}{\prob_2}$. Intuitively, this conjunction hides an implicit correlation between $\aexpr_1$ and $\aexpr_2$. The solver makes this correlation explicit via \cref{rule:rewriting-merge-and-dist}, replacing the conjunction with an existentially quantified joint distribution, which we handle next.

Existential quantifiers are moved to the meta-level by \cref{rule:invertible-exist-premise,rule:solver-exists-q}.
This produces a judgment where $P$ and $Q$ are \precise, but whose SMT encoding must deal with the alternation of quantifiers in $\Lambda$.
To avoid the alternation, the solver eliminates the evars. Since the syntax of \cref{fig:assertions-syntax} only allows existential quantification over distributions, the solver can use the unifiers produced by \implfun{find_matching_distr} to construct witnesses and substitute them for the evars, as described in \cref{sec:key-ideas:quest-for-precision}.
To preserve soundness, the SL solver checks that a witness does not depend on variables quantified after the evar in $\Lambda$.

\subsection{Instantiation of Universal Quantifiers}\label{sec:symbolic-solver:instantiation}

The last technique used by the SL solver is instantiation of universal quantifiers, which mimics reasoning by cases.
The distribution of a complex expression is often hard to compute from the distributions of its components, unless one distinguishes cases. Consider for instance the entailment below, where $(\ITE{b}{\aexpr_1}{\aexpr_2})$ is the inline \code{if} operator:
\[
\distAs{\p{d}}{\flip} * \distAs{\p{r1}}{\Unif(4)} * \distAs{\p{r0}}{\Unif(4)}
\proves
\distAs{\p{d}}{\flip} * \distAs{(\ITE{\p{d}}{\p{r1}}{\p{r0}})}{\Unif(4)} * \distAs{(\ITE{\p{d}}{\p{r0}}{\p{r1}})}{\Unif(4)}
\]
Both expressions in the conclusion are uniformly distributed irrespective of the distribution of \p{d}. Moreover, for every fixed value of \p{d}, each expression depends only on one of \p{r1} and \p{r0}. A human would deal with this entailment by conditioning on \p{d} and then \emph{reasoning by cases} on its value. The SL solver implements a similar strategy. On this entailment, it first matches $\distAs{\p{d}}{\flip}$ and applies \cref{rule:solver-simplify-precise}, thus reducing the goal to
\[
\JD \forall v \of \Bool > \asequal{\p{d}}{v} ; \distAs{\p{r1}}{\Unif(4)} * \distAs{\p{r0}}{\Unif(4)} |- \distAs{(\ITE{\p{d}}{\p{r1}}{\p{r0}})}{\Unif(4)} * \distAs{(\ITE{\p{d}}{\p{r0}}{\p{r1}})}{\Unif(4)}
\]
Then it instantiates $v$ with all possible values in $\Bool$ and tries to solve all the resulting goals. In this example, both values yield goals whose conclusion matches the premise, so they are solved easily.

More generally, if \implfun{make_step_q} is stuck, the SL solver picks a universally quantified variable in $\Lambda$ and tries to solve all the goals obtained by instantiating it with every value in its domain. To preserve soundness, for evars defined before the instantiated variable in $\Lambda$, the solver uses the same witness across all instantiations.
To avoid an exponential blow-up in the number of goals, instantiation of universal quantifiers is restricted in two ways.
First, it only applies when the domain of the universal variable is below a (configurable) threshold.
Second, it only applies to universal variables introduced by eliminating a conditioning with rules such as \ref{rule:solver-simplify-precise} and \ref{rule:solver-c-cons}. This is because conditioning is often used to reason ``by cases'' in proofs, while other universals are usually treated uniformly across cases.
 \section{Implementation and Evaluation}\label{sec:experiments}

\thetool{} is implemented in ca. 12.000 lines of OCaml code, with additional ca. 5.800 lines of tests.\footnote{Counted with tokei \url{https://github.com/XAMPPRocky/tokei} and including comments and blank lines.}
The two available executables run either the SL solver or the SMT encoding on an input file describing the entailment.
The running times are averaged over 5 runs on a Fedora Linux laptop with an AMD Ryzen AI 7 PRO 350 processor; memory consumption was never an issue.

To evaluate \thetool{}, we consider an artificial scale test (\cref{sec:experiments:otp-scale-test}) and a set of entailments taken from the literature (described in \appendixref{sec:app:experiments:benchmarks-description}). We ask the following evaluation questions (EQ):
\begin{enumerate}[label=\textbf{EQ\arabic*}]
    \item \label{evalq:smt-applicability} How many of our benchmarks can be encoded as an SMT formula?
    \item \label{evalq:sl-size} Does the SL solver scale with the \emph{size} of the assertions?
    \item \label{evalq:sl-complexity} Does the SL solver scale with the \emph{complexity} of the probabilistic reasoning?
    \item \label{evalq:existentials} How effective is the strategy for finding witnesses for existential quantifiers?
    \item \label{evalq:sl-uses-smt} How often does the SL solver need the SMT encoding to solve a goal?
\end{enumerate}

\subsection{The OTP Scale Test}
\label{sec:experiments:otp-scale-test}

\begin{figure}[t]
\begin{subfigure}[t]{0.5\linewidth}
        \centering
        \begin{tikzpicture}
\begin{axis}[otp base, ymode=log, xmode=normal, xtick distance=5, xmin=1, xmax=30, legend style={at={(0.97,0.97)}, anchor=north east}]
\addplot[symbolic] table[col sep=comma, x expr=\coordindex+1, y=wall_mean_s] {\otpdata/probi_symbolic_sweep.csv};
\addplot[precise] table[col sep=comma, x expr=\coordindex+1, y=wall_mean_s] {\otpdata/probi_precise_sweep.csv};
\addplot[stormp]  table[col sep=comma, x=n, y=t_storm_wall] {\otpdata/storm_param_exact.csv};
\addplot[stormnd] table[col sep=comma, x=n, y=t_storm_wall] {\otpdata/storm_nondet_exact.csv};
\legend{SL solver, SMT, Storm (param), Storm (nondet)}
\end{axis}
\end{tikzpicture}
 \end{subfigure}\begin{subfigure}[t]{0.5\linewidth}
        \centering
        \begin{tikzpicture}
\begin{axis}[otp base, xmin=1, xmax=30, xtick distance=5, ymin=0, ymax=0.5]
\addplot[symbolic] table[col sep=comma, x expr=\coordindex+1, y=wall_mean_s] {\otpdata/probi_symbolic_sweep.csv};
\legend{SL solver}
\end{axis}
\end{tikzpicture}
 \end{subfigure}
    \Description{Described in the text and the caption.}
    \caption{Running time of the entailment in \cref{eq:experiments:otp-scale-out} for $w$ independent copies of the OTP. Left: all tools, log scale. Right: SL solver only, linear scale.}
    \label{fig:otp-scale-out}
\end{figure}
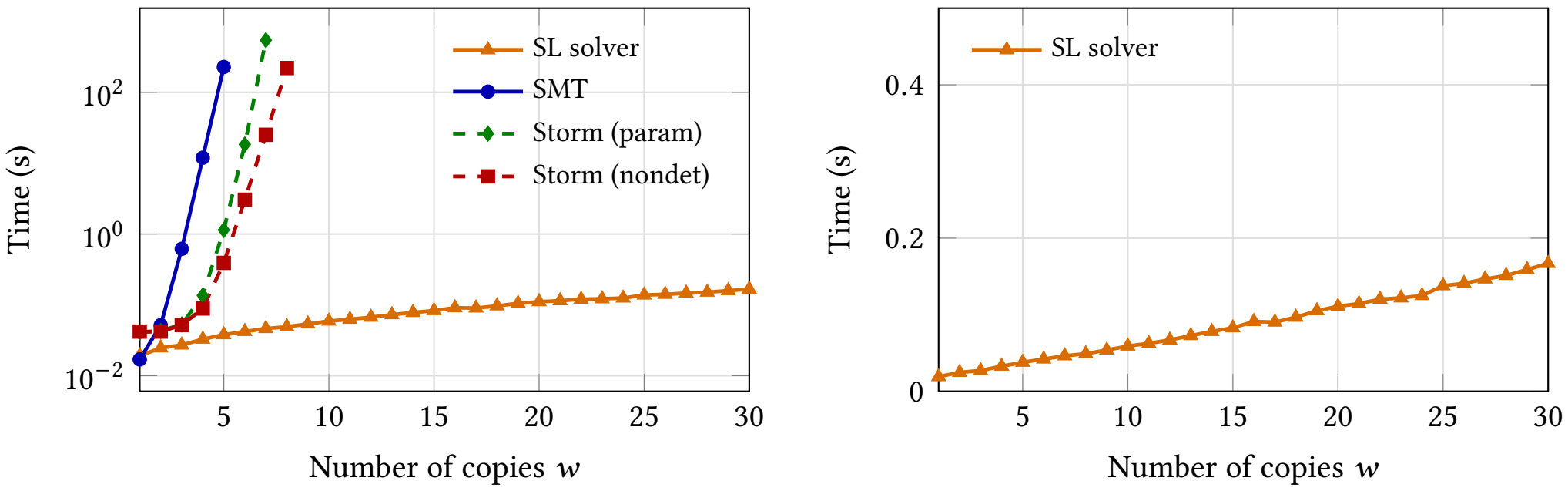

The baseline test for \thetool{} is a composition of $w$ independent copies of the OTP on different sets of variables $\p{m}_i$, $\p{k}_i$, $\p{c}_i$.
This corresponds to an entailment between the $*$-conjunction of $w$ copies of \cref{eq:key-ideas:otp-postcondition} and the $*$-conjunction of $w$ copies of \cref{eq:key-ideas:otp-security}:
\begin{equation}\label{eq:experiments:otp-scale-out}
    \Sep_{1 \leq i \leq w} \bigl( \distAs{\p{m}_i}{\Ber(p)} * \distAs{\p{k}_i}{\Ber(0.5)} * \asequal{\p{c}_i}{\p{m}_i\,\code{xor}\, \p{k}_i} \bigr)
    \proves
    \Sep_{1 \leq i \leq w} \bigl( \distAs{\p{m}_i}{\Ber(p)} * \distAs{\p{c}_i}{\Ber(0.5)} \bigr)
\end{equation}
We use multiple independent copies of the same benchmark to scale the size of assertions without increasing their complexity (\ref*{evalq:sl-size}).
\Cref{fig:otp-scale-out} shows the runtime of the two components of \thetool{}, ``SL solver'' and ``SMT'', and of two encodings of the OTP in the Storm model checker~\citep{HJKQV22}. ``Storm (param)'' uses a parameter $p$ for the distribution $\Ber(p)$ of \p{m}, while ``Storm (nondet)'' selects \p{m} nondeterministically; detailed descriptions are in \appendixref{sec:app:experiments}.

The SL solver shows a linear behavior in $w$ because it simplifies each $*$-conjunct individually (\ref*{evalq:sl-size}).
Instead, the SMT encoding takes time exponential in $w$: Z3 computes the probabilities of all the (exponentially many) events because it cannot exploit independence.
Both Storm encodings are much faster than our SMT encoding, but still exponential in $w$. The cause is the same: Storm has no built-in independence operator, as probabilistic independence is out of scope for a model checker, so the only way to check independence is to compute the probabilities of all the events.

\subsection{Benchmarks}

We take benchmarks from three sources.
First, we include examples from previous probabilistic separation logics \citep{BartheHL20,Li0H23,DBLP:journals/pacmpl/BaoDF25}.
Second, we take the examples from \citet{DBLP:conf/csfw/KuraT26}, who manually prove in Lilac~\citep{Li0H23} security of some masking schemes. Masking~\citep{DBLP:conf/crypto/IshaiSW03} is a technique to make hardware circuits resistant to side-channels attacks. We also add Trichina's masked AND gate~\citep{DBLP:journals/iacr/Trichina03}, that they do not consider.
Third, we consider a polynomial hash function with random coefficients~\citep{DBLP:journals/jcss/CarterW79,DBLP:journals/jcss/WegmanC81}, a benchmark from probabilistic algorithms.
We detail the choice in \appendixref{sec:app:experiments}.

The results are in \cref{tab:benchmarks}.
\thetool{} correctly answers 22 of the 28 benchmarks, three of which are variants of failing benchmarks with the goal rewritten to guide the solver (suffix \benchmark{-g}). All incorrect answers are failures to prove a valid entailment, never proofs of an invalid one: all four invalid entailments are rejected. All runtimes but 2 are below a second; in those two, most of the time is spent by the SMT solver.

\begin{table}[t]
    \caption{Results of \thetool{} on the benchmarks. \emph{Valid}: the entailment is valid. \emph{Proved}: \thetool{} proved the entailment. \emph{Time}: solver time in seconds. \emph{\Precise}: the entailment is \precise (\tableprecise), almost \precise (A) or not \precise (N). \emph{Fin.}: the entailment is finitary (F) or not (N). A \tablemismatchlegend{gray} background highlights a wrong answer of \thetool{}.}
    \label{tab:benchmarks}
\footnotesize \setlength{\tabcolsep}{1.5pt}
    \hfill \begin{tabular}[t]{lccrcc}
    \toprule
    Benchmark & Valid & Proved & Time (s) & \Precise & Fin. \\
    \midrule
    \benchmark{otp} & \tableyes & \tableyes & 0.005 & \tableprecise & F \\
    \benchmark{otp-scale-up} & \tableyes & \tableyes & 0.008 & \tableprecise & F \\
    \benchmark{otp-symbolic} & \tableyes & \tableyes & 0.083 & \tableprecise & N \\
    \midrule
    \benchmark{cond-indep} & \tableyes & \tableyes & 0.025 & N & F \\
    \benchmark{cond-indep-wrong} & \tableno{} & \tableno{} & 0.035 & N & F \\
    \benchmark{von-neumann} & \tableyes & \tableyes & 0.008 & N & F \\
    \benchmark{von-neumann-obiwan} & \tableyes & \tableyes & 0.017 & N & F \\
    \benchmark{pir-indep} & \tableyes & \tableyes & 0.016 & N & F \\
    \benchmark{mps-psl} & \tableyes & \tableyes & 0.230 & N & N \\
    \benchmark{mps-bluebell} & \tablemismatch*{\tableyes}{\tableno} & 0.002 & N & N \\
    \benchmark{mps-bluebell-g} & \tableyes & \tableyes & 0.153 & N & N \\
    \benchmark{mps-bluebell-wrong} & \tableno{} & \tableno{} & 0.002 & N & N \\
    \benchmark{ot-indep} & \tablemismatch[2]{\tableyes}{\tableno} & 0.020 & N & F \\
    \benchmark{ot-indep-inspired} & \tableyes & \tableyes & 0.209 & N & F \\
    \benchmark{ot-indep-wrong} & \tableno{} & \tableno{} & 0.124 & N & F \\
    \bottomrule
    \end{tabular}\hfill
    \begin{tabular}[t]{lccrcc}
    \toprule
    Benchmark & Valid & Proved & Time (s) & \Precise & Fin. \\
    \midrule
    \benchmark{pir-unif} & \tableyes & \tableyes & 0.092 & A & F \\
    \benchmark{ot-unif} & \tableyes & \tableyes & 0.153 & A & F \\
    \benchmark{ot-unif-symbolic} & \tableyes & \tableyes & 0.822 & A & N \\
    \benchmark{polyhash-unif-s} & \tableyes & \tableyes & 0.112 & \tableprecise & F \\
    \benchmark{polyhash-unif} & \tablemismatch[1]{\tableyes}{\tableno} & 23.509 & \tableprecise & F \\
    \benchmark{polyhash-indep-s}  & \tableno & \tableno & 0.150 & \tableprecise & F \\
    \midrule
    \benchmark{isw-gate-bool} & \tableyes & \tableyes & 1.835 & N & F \\
    \benchmark{isw-gate} & \tablemismatch[2]{\tableyes}{\tableno} & 0.448 & N & N \\
    \benchmark{marn-gate} & \tablemismatch*{\tableyes}{\tableno} & 0.003 & N & N \\
    \benchmark{marn-gate-g} & \tableyes & \tableyes & 0.001 & N & N \\
    \benchmark{refresh-gate} & \tablemismatch*{\tableyes}{\tableno} & 0.058 & N & N \\
    \benchmark{refresh-gate-g} & \tableyes & \tableyes & 0.001 & N & N \\
    \benchmark{trichina-gate} & \tableyes & \tableyes & 0.169 & N & F \\
    \bottomrule
    \end{tabular}
    \hfill\null 

    \smallskip
    \par\noindent\begin{minipage}{\linewidth}
    \footnotesize
    \tablereasonmark{1}~The SMT solver cannot prove a function invertible.
    \tablereasonmark{2}~The SL solver is not able to find a symbolic witness for an evar.
    \tablefixmark~The SL solver does not introduce a nested conditioning. Solved by manually introducing it in the goal.
    \end{minipage}
\end{table}

\subsubsection*{OTP}

The OTP is a standard first example for probabilistic separation logics. Besides the scale test, we include \benchmark{otp} from \cref{eq:key-ideas:otp-entailment}, \benchmark{otp-symbolic} from \cref{eq:key-ideas:otp-symbolic} and \benchmark{otp-scale-up}, the same entailment with $n = 32$.
The symbolic variant is not finitary, so it cannot be encoded as an SMT formula. Instead, the SL solver solves it in under 0.1s.

\subsubsection*{Explicit uniformity}

The second set of benchmarks (second column, top group) involves no existential quantifiers: it tests the ability of the SL solver to reason about independence when all distributions are known (\ref*{evalq:sl-complexity}).
All benchmarks but \benchmark{ot-unif-symbolic} are finitary and (almost) \precise{}, so they can be encoded as an SMT formula (\ref*{evalq:smt-applicability}).
The \benchmark{pir} and \benchmark{ot} examples are marked as almost \precise (A) because they are of the form $P \proves Q_1 \land Q_2$ for $P, Q_1, Q_2 : \Precise$. Therefore, albeit not \precise{}, they can be split into two equivalent entailments that are \precise{}. The SL solver performs this split automatically (\ref*{evalq:sl-size}).

The first three benchmarks show that the SL solver can deal with independence, even symbolically and in complex probabilistic assertions, provided that the almost sure assertions $\sure{\aexpr}$ use linear arithmetic (\ref*{evalq:sl-complexity}). After manual splitting, \thetool{} can encode the first two benchmarks as an SMT formula, but Z3 cannot solve them within 20 seconds.
As with \benchmark{otp-scale-up} and \benchmark{otp-symbolic}, \benchmark{ot-unif-symbolic} is solved, but 5$\times$ slower than its concrete counterpart \benchmark{ot-unif}.
In both \benchmark{polyhash-unif} benchmarks (\benchmark{-s} uses $p = 3$ instead of $p = 19$), Z3 fails to find an inverse for the non-linear $f(x) = (a_0 + a_1 \cdot x + a_2 \cdot x^2) \% p$. Thus, the SL solver cannot apply \cref{rule:uniform-transfer} and falls back to the SMT encoding. Z3 solves the small example but times out on the larger one (marked \tablereasonmark{1}).
\benchmark{polyhash-indep-s} states that the hashes of two independent samples \p{x} and \p{y} are independent, but this is only true up to a small error, so the SMT encoding correctly finds that the entailment is not valid.

\subsubsection*{Existential witnesses}

The third set (first column, bottom group) exercises the SL solver's ability to find witnesses for evars (\ref*{evalq:existentials}) on complex assertions (\ref*{evalq:sl-complexity}).
The solver matches both distributed-as assertions in the style of \cref{eq:key-ideas:otp-own} and conditionings like $\exists \prob \st \cond{\prob}{v}{K(v)}$, also when the matching happens only under an instantiated universal quantifier or through \cref{rule:uniform-transfer}.
It correctly answers 10 of the 12 benchmarks, including the three invalid \benchmark{-wrong} variants.

\benchmark{mps-bluebell} encodes the security of multiparty sum as in \Bluebell{}~\citep[\S~5.4]{DBLP:journals/pacmpl/BaoDF25}. Here the SL solver finds the right witness for the evar, but then weakens the premise too much by introducing a single conditioning instead of two nested ones (marked \tablefixmark). Concretely, for the entailment
\[
\distAs{(\p{x1}, \p{x2}, \p{x3})}{\prob_{123}} \proves \exists \prob \st \cond{\prob}{v}{ \asequal{v}{(\p{x1}, \p{x2} + \p{x3})} * Q(v)} ,
\]
the solver uses the witness $\prob = \bind(\prob_{123}, \fun (v_1, v_2, v_3) . \return (v_1, v_2 + v_3))$, then conditions on $(\p{x1}, \p{x2} + \p{x3})$ that forgets the individual ownership of \p{x2} and \p{x3}. The resulting goal
\[
\cond{\prob}{v}{ \asequal{v}{(\p{x1}, \p{x2} + \p{x3})} } \proves \cond{\prob}{v}{ \asequal{v}{(\p{x1}, \p{x2} + \p{x3})} * Q(v)}
\]
is not provable if $Q(v)$ requires ownership of \p{x2} and \p{x3}. \benchmark{mps-bluebell-g} manually introduces the nested conditioning in the input, and is solved. Automating this step is future work.

\benchmark{ot-indep} fails because the SL solver is unable to find an existential witness (marked \tablereasonmark{2}). The only candidate is found after instantiating a universal quantifier, but it does not work for all values and is thus rejected (\cref{sec:symbolic-solver:instantiation}).
\benchmark{ot-indep-inspired} is a simplified variant that avoids the witness.

\subsubsection*{Masking}

The last group (second column, bottom group) consists of the masking benchmarks. It exercises the same reasoning principles as the previous group (\ref*{evalq:sl-complexity}, \ref*{evalq:existentials}). Moreover, security of masking schemes should hold for any choice of probes, the internal wires an attacker can observe. We encode all (\benchmark{trichina-gate}) or a representative subset (the others) of probes in a single entailment, so these benchmarks also exercise \thetool{} on large assertions (\ref*{evalq:sl-size}).

\thetool{} correctly answers 4 of the 7 benchmarks, two of which are guided variants. \benchmark{marn-gate} and \benchmark{refresh-gate} fail for the same reason as \benchmark{mps-bluebell} (marked \tablefixmark), and their \benchmark{-g} variants are proved.
\benchmark{isw-gate} fails for the same reason as \benchmark{ot-indep}: the SL solver is unable to find a witness for an evar (marked \tablereasonmark{2}). The solver does find the witness for the boolean version \benchmark{isw-gate-bool}, suggesting that the difficulty is in the integer domain $\Int_n$.

\subsection{SMT Fallback}\label{sec:experiments:smt-fallback}

To study how the SL solver uses the SMT encoding (\ref*{evalq:sl-uses-smt}), we count and categorize the uses of the SMT encoding that solve a goal on which the SL solver was stuck. Below we report the number of calls for benchmarks with at least one call; the remaining 22 benchmarks never use the SMT encoding (they may still use the SMT solver to check if a given function is invertible).
\begin{center}
    \footnotesize
    \setlength{\tabcolsep}{3pt}
    \begin{tabular}{l|llllll}
        \hline
        Benchmark & \benchmark{trichina-gate} & \benchmark{isw-gate-bool} & \benchmark{von-neumann-obiwan} & \benchmark{von-neumann} & \benchmark{pir-unif} & \benchmark{polyhash-unif-s}  \\ \hline
        SMT uses & 8             & 4             & 2        & 1                    & 1                     & 1                            \\ \hline
    \end{tabular}
\end{center}

The first two benchmarks above use the SMT encoding to check that the same distribution for a complex expression works across all instantiations of a universal quantifier. The two \benchmark{von-neumann} benchmarks use it prove the entailment in \cref{eq:key-ideas:von-neumann-trick} and (the \benchmark{obiwan} variant) to solve the entailment $\sure{\p{l} \leq \p{i}} \proves \sure{\p{l} + 1 \leq \p{i} + 1}$. The last two use it again to check the distribution of a complex expression.

\subsection{Discussion and Limitations}
\label{sec:experiments:answers}

\thetool{} deals with many benchmarks but not all. Below we answer the evaluation questions and discuss the limitations highlighted by the evaluation. Implementing the proposed solutions is future work.

\noindent
\ref*{evalq:smt-applicability}: 5 out of 28 benchmarks are precise and finitary, and 2 more are after manual splitting.

\noindent
\ref*{evalq:sl-size}: the SL solver can effectively address separate parts of the entailments independently. This is shown by the OTP scale test and the ability to split independent, $\land$-conjoined conclusions in benchmarks throughout the ``explicit uniformity'' and ``masking'' groups.

\noindent
\ref*{evalq:sl-complexity}: the benchmarks show that the tool can perform non-trivial probabilistic reasoning on several instances, but it does not scale to the most complex entailments. In particular, three benchmarks\tablefixmark{} fail because the SL solver weakens the entailment too much. The guided variants show that \Bluebell{} already offers the theoretical tools to solve the problem; the missing step is to identify the application pattern, likewise the compound \cref{rule:solver-simplify-precise} step.

\noindent
\ref*{evalq:existentials}: the SL solver finds all the existential witnesses in 17 out of the 19 benchmarks that need one, across the ``existential witnesses'' and ``masking'' groups. This number includes the three failing benchmarks\tablefixmark{} because they fail for a different reason. This shows that the strategy is effective in many cases but misses the two most complex ones\tablereasonmark{2}. A possible solution is to ask the user to provide the witness for any evar that causes a failure.

\noindent
\ref*{evalq:sl-uses-smt}: In 6 out of 28 benchmarks the SMT encoding solves a goal on which the SL solver got stuck. 4 of those benchmarks only use the SMT solver to check for equality of two given distributions; such calls could be replaced by a dedicated solver to improve performances. The remaining 2 confirm that the SMT encoding is a useful helper for the SL solver.

\paragraph*{Threats to Validity}
\label{sec:experiments:threats}

The benchmarks were selected by taking all examples encodable in the syntax of the tool from \citep{BartheHL20,Li0H23,DBLP:journals/pacmpl/BaoDF25,DBLP:conf/csfw/KuraT26} except one (more details in \appendixref{sec:app:experiments:benchmarks-origin}). Most of the examples from \citep{BartheHL20,Li0H23,DBLP:journals/pacmpl/BaoDF25} were used during implementation as test inputs. The examples from \citep{DBLP:conf/csfw/KuraT26} were tested after most of the development, and caused only minor changes to the implementation.

The choice of benchmarks is skewed towards security. For instance, we provide templates to Z3 for the inverse of functions in modular arithmetic, and a linear template was enough for all the security benchmarks. The template is what makes \benchmark{polyhash-unif}\tablereasonmark{1}, that requires a non-linear inverse function, fail.
A natural solution to extend to other domains would be to allow the user to specify the template, in an extensible way, to guide the SMT solver for the specific application.
 \section{Related Work}\label{sec:relwork}

We compare \thetool{} with other automated approaches to probabilistic verification, and then discuss PSLs and their applications to security.

\paragraph{Automated probabilistic verification}

While to the best of our knowledge we are the first to automate the proof system of a PSL, there are several past approaches to probabilistic verification. However, \Bluebell{} focuses on properties that are out of scope for those tools.

As discussed in \cref{sec:experiments:otp-scale-test}, the Storm model checker~\citep{HJKQV22} is much faster than our SMT encoding, but it is fundamentally limited by the absence of a dedicated independence operator. Without it, the number of probabilities to compute is intrinsically exponential in the size of the formula.

Tools for probabilistic programming languages (PPLs) such as Dice~\citep{DBLP:journals/pacmpl/HoltzenBM20} support a bayesian ``observe'' primitive, but have a different focus and do not offer an operator to check independence. Therefore, we expect them to be limited in expressing independence in the same way as Storm.
On the contrary, tools for PPLs can compute exact distributions of complex expressions, and therefore check equality. Particularly, \citet{DBLP:conf/esop/PiedeleuTSZ25} proposes an equational theory for discrete probabilistic programming. \thetool{} checks these equalities with the SMT encoding (\cref{sec:experiments:smt-fallback}), but a dedicated solver inspired by PPLs may offer better performance. We leave this as future work.

\paragraph{Probabilistic separation logics and application to security}
Already the seminal work of \citet{BartheHL20} introduced Probabilistic Separation Logic to verify security of randomized protocols.
Subsequent works~\citep{BaoDH021,Li0H23,DBLP:journals/pacmpl/BaoDF25,DBLP:journals/pacmpl/ZilbersteinST26,DBLP:journals/corr/abs-2605-13765} also hold security as an important application.
PSLs are also starting to be used as formal tools to verify security protocols: \citet{DBLP:conf/csfw/KuraT26} use Lilac to prove security of masking schemes, and \citet{DBLP:conf/fm/YanMOPS24} apply PSL to oblivious algorithms.

While our primary focus is automating \Bluebell{}, we note that other logics~\citep{DBLP:journals/pacmpl/ZilbersteinST26,DBLP:journals/corr/abs-2605-13765} enjoy remarkably similar rules to \Bluebell{}, so \thetool{} could be adapted to them.
In particular, the use of \precision for unframing in \citet{DBLP:journals/pacmpl/ZilbersteinST26} lead us to look into the concept in the first place.

A limitation of applying PSL-like logics to security is that $*$ is interpreted as exact independence, but often security is only \emph{computational}.
A promising starting point is \citet{DBLP:conf/csfw/LagoDK24}, that interprets $*$ as computational independence, thus opening up to non-exact applications. If the theory of computational PSL-like logics is developed further to include Lilac-style conditioning, we expect that the ideas in \thetool{} could be applied to that setting as well.

\section*{AI Use}
The conception of this paper and the proposed theoretical results were all prepared and proved \emph{without} AI assistance.
Claude Code (Anthropic) was used extensively in the development of \thetool{} in a pull-request fashion: the authors described a specific feature to add, interacted with the LLM until a plan was approved, then reviewed the code produced before merging it. This includes the scripts used to extract the data presented in \cref{sec:experiments}.

\section*{Data Availability Statement}
The implementation of \thetool{} described in \cref{sec:experiments} is available as supplementary material for this paper, and will be submitted for artifact evaluation.
Only the source code is available because of the size limit for HotCRP supplementary material.
The code to reproduce the Storm runs in \cref{fig:otp-scale-out} will also be submitted for evaluation and can be provided on request.

\appendix
\allowdisplaybreaks
\section{Probability Spaces}
\label{sec:app:probability-spaces}

\begin{definition}[Probability spaces]
    \label{def:prob-sp}
    Given a set of possible \emph{outcomes} $\Outcomes$, a \salgebra\ $ \salg \in \SigAlg(\Outcomes) $ is a set of subsets of $\Outcomes$ that is closed under countable unions and complements, and such that $\Outcomes \in \salg$.
    The \emph{full} \salgebra\ over~$\Outcomes$ is $ \Full{\Outcomes} = \powerset(\Outcomes) $, the powerset of $\Outcomes$.
    For $F \subs \powerset(\Outcomes)$, we write $\sigcl{F} \in \SigAlg(\Outcomes)$ for the smallest \salgebra\ containing $F$.

    Given~$\salg \in \SigAlg(\Outcomes)$, a \emph{probability distribution}~$\prob \in \Dist(\salg)$, is a countably additive function~$ \prob \from \salg \to [0,1] $ with $\prob(\Outcomes)=1$. The support of a distribution $\prob \in \Dist(\Full{\Outcomes})$ is the set of outcomes with non-zero probability $\psupp(\prob) \is \set{ a \in \Outcomes | \prob(a) > 0 } $, where $\prob(a)$ abbreviates $\prob(\set{a})$.
    We let $\psmallestone(\prob) \is \bigcap \left\{ X \in \salg \vert \prob(X) = 1\right\}$ be the smallest set such that $\prob(\psmallestone(\prob)) = 1$.

    A \emph{probability space} $ \psp \in \ProbSp(\Outcomes) $ is a pair $ \psp = (\salg, \prob) $ of a \salgebra\ $\salg \in \SigAlg(\Outcomes)$ and a probability distribution~$\prob \in \Dist(\salg)$.
    The \emph{trivial} probability space $\Triv{\Outcomes} \in \ProbSp(\Outcomes)$ is the trivial \salgebra\ $ \set{\Outcomes,\emptyset} $ equipped with the trivial probability distribution.
    Given $\salg_1 \subs \salg_2$ and $\prob \in \Dist(\salg_2)$, the distribution $ \restr{\prob}{\salg_1} \in \Dist(\salg_1) $ is the restriction of $\prob$ to $\salg_1$.
    The \emph{extension partial order}~$(\extTo)$ over probability spaces is defined as
    $
    (\salg_1, \prob_1) \extTo (\salg_2, \prob_2) \is
    \salg_1 \subs \salg_2 \land \prob_1 = \restr{\prob_2}{\salg_1}.
    $

    A function $f \from \Outcomes_1 \to \Outcomes_2$ is
    \em{measurable} on
    $ \salg_1\in\SigAlg(\Outcomes_1)$ and $\salg_2\in\SigAlg(\Outcomes_2) $
    if\/
    $ \forall \event \in \salg_2 \st {\inv{f}(\event) \in \salg_1} $.
    When $\salg_2 = \Full{\Outcomes_2}$
    we simply say~$f$ is measurable~in~$\salg_1$.
\end{definition}

\begin{definition}[Product and union spaces]
    \label{def:prod-union-sp}
    Given $ \salg_1 \in \SigAlg(\Outcomes_1),\salg_2 \in \SigAlg(\Outcomes_2) $,
    their product is the \salgebra{}
    $ \salg_1 \pprod \salg_2 \in \SigAlg(\Outcomes_1 \times \Outcomes_2) $
    defined as
    $ \salg_1 \pprod \salg_2 \is \sigcl{\set{\event_1 \times \event_2 | \event_1 \in \salg_1, \event_2 \in \salg_2}} $,
    and their union is the \salgebra{}
    $ \salg_1 \punion \salg_2 \is \sigcl{\salg_1 \union \salg_2} $.
    The product of two probability distributions
    $ \prob_1 \in \Dist(\salg_1) $ and
    $ \prob_2 \in \Dist(\salg_2) $ is
    the distribution
    $ (\prob_1 \pprod \prob_2) \in \Dist(\salg_1 \pprod \salg_2) $
    defined by
    $ (\prob_1 \pprod \prob_2)(\event_1 \times \event_2) = \prob_1(\event_1)\prob_2(\event_2) $
    for all $\event_1 \in \salg_1$, $\event_2 \in \salg_2$.
\end{definition}

\begin{definition}[Completion of a probability space]
    A probability space $(\salg, \prob)$ is \emph{complete} if every subset of a null-probability set is measurable: if $S \subseteq X \in \salg$ and $\prob(X) = 0$ then $S \in \salg$. Given a probability space $\psp \in \ProbSp(\Outcomes)$, its \emph{completion} (written $\Completion(\psp)$) is the minimal (with respect to the extension order $\extTo$) complete extension of $\psp$. The completion of a probability space always exists and is unique.

    Given two probability spaces $\psp_1, \psp_2 \in \ProbSp(\Outcomes)$, the \emph{completion extension (partial) pre-order} $(\extToC)$ is defined from the extension order by $\psp_1 \extToC \psp_2$ if and only if $\Completion(\psp_1) \extTo \Completion(\psp_2)$. Since the completion operation is an upper closure operator (monotone, idempotent and increasing) with respect to the extension order, $\psp_1 \extToC \psp_2$ if and only if $\psp_1 \extTo \Completion(\psp_2)$.
\end{definition}

\begin{definition}[Independent product~\citep{Li0H23}]
    \label{def:indep-comb}
    Given $ (\salg_1, \prob_1),(\salg_2, \prob_2) \in \ProbSp(\Outcomes) $,
    their \emph{independent product} is
    the probability space
    $(\salg_1 \punion \salg_2, \prob) \in \ProbSp(\Outcomes)$
    where for all~$ \event_1 \in \salg_1, \event_2 \in \salg_2 $,
    $
    \prob(\event_1 \inters \event_2) = \prob_1(\event_1) \cdot \prob_2(\event_2)
    $. It is unique, if it exists~\citep[Lemma 2.3]{Li0H23}. Let $ \psp_1 \iprod \psp_2 $ be the unique independent product
    of $\psp_1$ and $\psp_2$ when it exists, and be undefined otherwise.
\end{definition}

\subsection{Measure Theory Lemmas}

A countable partition of~$\Outcomes$ is a partition of $\Outcomes$, $S \subs \powerset(\Outcomes)$, with countably many sets.
For uniformity, we represent countable partitions as $S = \cpart{A}$ with the convention that when the partition has finitely many sets, say~$n$, all the $A_i$ with $i \geq n$ are empty.

We report here for simplicity several lemmas from \citet[\S~C]{DBLP:journals/corr/abs-2402-18708}.

\begin{proof}[Proof of \cref{prop:countable-partition-generated}]
    This is \citet[Lemma~C.1]{DBLP:journals/corr/abs-2402-18708}. The construction in their proof identifies exactly $\Atoms(\salg)$ and makes no choices, therefore it is unique.
\end{proof}

\begin{proof}[Proof of \cref{prop:partition-order}]
    This is \citet[Lemma~C.3]{DBLP:journals/corr/abs-2402-18708}.
\end{proof}

\begin{lemma}
    \label{lemma:sigma-alg-representation}
    If $S = \cpart{A}$ is a partition of $\Outcomes$,
    and $\salg = \closure{S}$,
    then every event~$E\in\salg$ can be written as
    $E = \Dunion_{i \in I} A_i$ for some $I \subs \Nat$.
    In other words,
    $
    \closure{S} = \set[\big]{ \Dunion_{i \in I} A_i | I \subseteq \Nat }.
    $
\end{lemma}
\begin{proof}
    This is \citet[Lemma~C.2]{DBLP:journals/corr/abs-2402-18708}.
\end{proof}

\begin{lemma}
    \label{lemma:bind-extend}
    Assume we are given a \salgebra{} $\sigmaF_1$
    over a countable set $\Outcomes$,
    measure $\mu_1 \in \Dist(\sigmaF_1)$,
    a countable set $A$,
    a distribution $\mu \in \Full{A}$,
    and a function $\krnl_1 \colon A \to \Dist(\sigmaF_1)$
    such that $\mu_1 = \bind(\mu, \krnl_1)$.
    Then, for any probability space $(\sigmaF_2, \mu_2)$ such that
    $(\sigmaF_1, \mu_1) \extTo (\sigmaF_2, \mu_2)$,
    there exists $\krnl_2$ such that $\mu_2 = \bind(\mu, \krnl_2)$,
    and that for any $a \in \psupp(\mu)$,
    $(\sigmaF_1, \krnl_1(a)) \extTo (\sigmaF_2, \krnl_2(a))$.
\end{lemma}
\begin{proof}
    This is \citet[Lemma~C.4]{DBLP:journals/corr/abs-2402-18708}.
\end{proof}

\begin{lemma}
    \label{lemma:product-algebra}
    Given two \salgebra[s] $\sigmaF_1$ and $\sigmaF_2$
    over two countable underlying sets $\Outcomes_1, \Outcomes_2$,
    then a general element in the product \salgebra{}
    $\sigmaF_1 \otimes \sigmaF_2$ can
    be expressed as $\Dunion_{(i, j) \in I} (A_{i} \times B_{j})$
    for some $I \subseteq \Nat^2$ and
    $A_{i} \in \sigmaF_{1}, B_{j} \in \sigmaF_{2}$ for $(i,j) \in I$.
\end{lemma}
\begin{proof}
    This is \citet[Lemma~C.5]{DBLP:journals/corr/abs-2402-18708}.
\end{proof}

\begin{lemma}
    \label{lemma:indep-prod-exists}
    Given two probability spaces
    $(\sigmaF_a, \mu_a), (\sigmaF_b, \mu_b) \in \ProbSp(\Outcomes)$,
    their independent product
    $(\sigmaF_a, \mu_a) \iprod (\sigmaF_b, \mu_b)$ exists
    if $\mu_a(E_a) \cdot \mu_b(E_b) = 0 $
    for any $E_a \in \sigmaF_a, E_b \in \sigmaF_b$ such that
    $E_a \cap E_b = \emptyset$.
\end{lemma}
\begin{proof}
    This is \citet[Lemma~C.6]{DBLP:journals/corr/abs-2402-18708}.
\end{proof}

\begin{lemma}
    \label{lemma:fibre-prod-exists}
    Consider two probability spaces
    $(\sigmaF_1, \mu_1), (\sigmaF_2, \prob_2) \in \ProbSp(\Outcomes)$,
    and some other probability space $(\Full{A}, \prob)$ and kernel $\krnl$
    such that $\prob_1 = \bind(\prob, \krnl)$.

    Then, the independent product
    $(\sigmaF_1, \mu_1) \iprod (\sigmaF_2, \mu_2)$
    exists if and only if
    for any $a \in \psupp(\prob)$,
    the independent product
    $(\sigmaF_1, \krnl(a)) \iprod (\sigmaF_2, \prob_2)$ exists.
    When they both exist,
    \[
    (\sigmaF_1, \prob_1) \iprod (\sigmaF_2, \prob_2)
    = (\sigmaF_1 \punion \sigmaF_2,
    \bind(\prob, \fun a. \krnl(a) \iprod \prob_2))
    \]
\end{lemma}
\begin{proof}
    This is \citet[Lemma~C.7]{DBLP:journals/corr/abs-2402-18708}.
\end{proof}

\begin{lemma}
    \label{lemma:atoms-prob-support}
    Let $(\salg, \prob) \in \ProbSp(\Outcomes)$.
    Then $\psmallestone(\prob)$ is the union of all the elements of $\Atoms(\salg)$ with not-zero probability:
    \[
    \psmallestone(\prob) = \Dunion_{\atom \in \Atoms(\salg)} \atom | \prob(\atom) > 0 .
    \]
\end{lemma}

\begin{lemma}
    \label{lemma:atoms-completion}
    Let $(\salg, \prob) \in \ProbSp(\Outcomes)$ be a probability space, and let $(\salg_C, \prob_C) = \Completion(\salg, \prob)$ be its completion.
    For any atom $\atom_c \in \Atoms(\salg_C)$, $\prob_C(\atom_c) > 0$ if and only if $\atom_c \in \Atoms(\salg))$.
\end{lemma}

\begin{lemma}
    \label{lemma:atoms-minimal-completion}
    Let $(\salg, \prob) \in \ProbSp(\Outcomes)$ be a probability space. Define first the following partition of $\Outcomes$
    \[
    \mathbb{A}_m \is \set[\big]{ \atom \in \Atoms(\salg) | \prob(\atom) > 0 } \cup \set[\big]{ \Dunion\limits_{\atom \in \Atoms(\salg)} \atom | \prob(\atom) = 0 }
    \]
    that contains all the atoms of $\Atoms(\salg)$ of non-null-probability, and squash together all the atoms of null-probability.
    Let $\salg_m \is \closure{\mathbb{A}_m}$, and define $\prob_m = \restr{\prob}{\salg_m}$.

    Then $(\salg_m, \prob_m)$ is a probability space, $\Completion(\salg_m, \prob_m) = \Completion(\salg, \prob)$ and it is the minimal probability space with this property: for every $\psp \in \ProbSp(\Outcomes)$ such that $\Completion(\psp) = \Completion(\salg, \prob)$, $(\salg_m, \prob_m) \sqsubseteq \psp$.
\end{lemma}

\begin{lemma}\label{lemma:atoms-union}
    For any $v \in A$, let $\salg_v \in \SigAlg(\Outcomes)$ be a \salgebra, and let $\salg \is \pUnion \salg_v$ be their union.
    \begin{enumerate}
        \item For all atoms $\atom \in \Atoms(\salg)$ of the union, there exists atoms $\atom_v \in \Atoms(\salg_v)$ for all $v$ such that $\atom = \bigcap_v \atom_v$.
        \item For any choice of atoms $\atom_v \in \Atoms(\salg_v)$ for all $v$, $\bigcap_v \atom_v \in \Atoms(\salg) \cup \set{\emptyset}$.
    \end{enumerate}
\end{lemma}

\begin{lemma}\label{lemma:iprod-equiv-classes}
    For any $\psp_1, \psp_1', \psp_2, \psp_2' \in \ProbSp(\Outcomes)$ such that $\psp_1 \simC \psp_1'$ and $\psp_2 \simC \psp_2'$, we have $\psp_1 \iprod \psp_2 \simC \psp_1' \iprod \psp_2'$ if they are both defined, or neither is defined.
\end{lemma}

\begin{lemma}\label{lemma:bind-monotone-completion}
    Let $\Outcomes$ and $A$ be countable sets, $\prob \in \Dist(\Full{A})$, $\salg_1, \salg_2 \in \SigAlg(\Outcomes)$, and $\krnl_1 \from A \to \Dist(\salg_1)$, $\krnl_2 \from A \to \Dist(\salg_2)$ two kernels such that $(\salg_1, \krnl_1(v)) \extToC (\salg_2, \krnl_2(v))$ for all $v \in \psupp(\prob)$.
    Then
    \[(\salg_1, \bind(\prob, \krnl_1)) \extToC (\salg_2, \bind(\prob, \krnl_2)) .\]
\end{lemma}
\begin{proof}
    Let $\prob_1 \is \bind(\prob, \krnl_1)$ and $\prob_2 \is \bind(\prob, \krnl_2)$.
    For every $v \in \psupp(\prob)$, let $(\salg_2^v, \krnl_2^c(v)) \is \Completion(\salg_2, \krnl_2(v))$, and let $(\salg_2^c, \prob_2^c) \is \Completion(\salg_2, \prob_2)$.
    Since $\psp \extToC \psp'$ if and only if $\psp \extTo \Completion(\psp')$, the hypothesis means that for all $v \in \psupp(\prob)$ we have $\salg_1 \subseteq \salg_2^v$ and $\krnl_1(v) = \restr{\krnl_2^c(v)}{\salg_1}$, and the thesis is that $\salg_1 \subseteq \salg_2^c$ and $\prob_1 = \restr{\prob_2^c}{\salg_1}$.

    Since $\Outcomes$ is countable, $\salg_2$ is generated by the countable partition $\Atoms(\salg_2)$ (\cref{prop:countable-partition-generated}).
    Let $\Atoms^+ \is \set{ \atom \in \Atoms(\salg_2) | \prob_2(\atom) > 0 }$, and let $N \is \Dunion \set{ \atom \in \Atoms(\salg_2) | \prob_2(\atom) = 0 }$.
    By \cref{lemma:sigma-alg-representation}, $N \in \salg_2$, and by countable additivity $\prob_2(N) = 0$. Since $\prob_2(N) = \sum_{v \in \psupp(\prob)} \prob(v) \cdot \krnl_2(v)(N)$, we also get $\krnl_2(v)(N) = 0$ for all $v \in \psupp(\prob)$.

    Fix $X \in \salg_1$. We claim that for every $\atom \in \Atoms^+$, either $\atom \subseteq X$ or $\atom \cap X = \emptyset$.
    Since $0 < \prob_2(\atom) = \sum_{v \in \psupp(\prob)} \prob(v) \cdot \krnl_2(v)(\atom)$, there exists $v \in \psupp(\prob)$ such that $\krnl_2(v)(\atom) > 0$.
    By hypothesis $X \in \salg_2^v$, so there exist $Y, M \in \salg_2$ such that $\krnl_2(v)(M) = 0$ and $X \mathbin{\triangle} Y \subseteq M$.
    Since $\atom$ is an atom of $\salg_2$, it is either contained in or disjoint from both $Y$ and $M$. It cannot be contained in $M$, because $\krnl_2(v)(\atom) > 0 = \krnl_2(v)(M)$. Therefore $\atom \cap M = \emptyset$, so $\atom \cap X = \atom \cap Y$, which is either $\atom$ or $\emptyset$.

    Let $\Atoms^+_X \is \set{ \atom \in \Atoms^+ | \atom \subseteq X }$. By the claim,
    \[
    X = \Big( \Dunion_{\atom \in \Atoms^+_X} \atom \Big) \dunion (X \cap N) .
    \]
    The first set is in $\salg_2$ and the second is a subset of $N$, which is a null set for $\prob_2$ and for every $\krnl_2(v)$ with $v \in \psupp(\prob)$. Therefore $X \in \salg_2^c$, $\prob_2^c(X) = \sum_{\atom \in \Atoms^+_X} \prob_2(\atom)$, and $\krnl_2^c(v)(X) = \sum_{\atom \in \Atoms^+_X} \krnl_2(v)(\atom)$ for all $v \in \psupp(\prob)$. Thus $\salg_1 \subseteq \salg_2^c$.
    Finally, since all terms are non-negative we can swap the sums:
    \begin{align*}
        \prob_1(X)
        &= \sum_{v \in \psupp(\prob)} \prob(v) \cdot \krnl_1(v)(X) \\
        &= \sum_{v \in \psupp(\prob)} \prob(v) \cdot \krnl_2^c(v)(X) \\
        &= \sum_{v \in \psupp(\prob)} \prob(v) \cdot \sum_{\atom \in \Atoms^+_X} \krnl_2(v)(\atom) \\
        &= \sum_{\atom \in \Atoms^+_X} \sum_{v \in \psupp(\prob)} \prob(v) \cdot \krnl_2(v)(\atom) \\
        &= \sum_{\atom \in \Atoms^+_X} \prob_2(\atom) \\
        &= \prob_2^c(X) .
    \end{align*}
    Therefore $\prob_1 = \restr{\prob_2^c}{\salg_1}$.
\end{proof}
 \section{Logic}
\label{sec:app:logic}

\subsection{A Model of (Probabilistic) Resources}

\begin{definition}[Ordered Unital Resource Algebra~\citep{DBLP:journals/pacmpl/KrebbersJ0TKTCD18}]
    \label{def:ra}
    An \emph{ordered unital resource algebra}~(RA) is a tuple
    $
    (M, \raLeq, \raValid, \raOp, \raUnit)
    $
    where
    $ \raLeq \from M \times M \to \Prop $ is the reflexive and transitive
    \emph{resource order},
    $ \raValid \from M \to \Prop $ is the \emph{validity predicate},
    $ (\raOp) \from M \to M \to M $ is the \emph{resource composition},
    a commutative and associative binary operation on $M$,
    and
    $ \raUnit \in M $ is the \emph{unit} of $M$,
    satisfying, for all $a,b,c\in M$:
    \begin{mathpar}
        \raValid(\raUnit)

        \raUnit \raOp a = a

        \infer{
            \raValid(a \raOp b)
        }{
            \raValid(a)
        }

        \infer{
            a \raLeq b
            \\
            \raValid(b)
        }{
            \raValid(a)
        }

        \infer{
            a \raLeq b
        }{
            a \raOp c \raLeq b \raOp c
        }
    \end{mathpar}
\end{definition}

\begin{proposition}[Upward-closure]\label{prop:assertions-completion-closure}
    All the assertions in \cref{fig:assertions-syntax} are upward-closed with respect to the resource order $\raLeq$.
\end{proposition}
\begin{proof}
    All cases are trivial by definition.
\end{proof}

\subsection{Partitioning assertions}
Conditioning is often used to describe disjoint cases and put them together in a probabilistic fashion. However, this is not enforced by its definition. Consider for instance $\CMod{\prob} \True$: in this case all the ``branches'' are the same. Particularly, they all talk about the whole probability space instead of ``separate'' parts that are then put together by the conditioning. Intuitively, this is an ``improper'' use of conditioning. To formalize ``proper'' uses, we introduce the following definition.

\begin{definition}[Partitioning assertions]\label{def:partitioning-assertions}
    Let $K \from A \to \Assrt$ be a family of assertions.
    We say that $K$ \emph{partitions} (equivalently, it is \emph{partitioning}) if
    \[
    \forall v, w \in A . v \neq w \implies \psmallestone(K(v)) \cap \psmallestone(K(w)) = \emptyset
    \]
\end{definition}

Roughly speaking, the disjointness of the $\psmallestone$ means that the two assertions $K(v)$ and $K(w)$ describe disjoint parts of the probability space: if $K(v)$ states something non-trivial about some states, then every other $K(w)$ can only talk about them with probability 0. In other words, it can't say anything about them that is (probabilistically) meaningful.

The following proposition gives a syntactic way to check if $K$ partitions.
\begin{proposition}
    Let $K \from A \to \Assrt$ be a family of assertions. If there exists an expression $\aexpr$ such that, for all $v \in A$, $K(v) \proves \sure{\aexpr = v}$ then $K$ partitions.
\end{proposition}

The following proposition describes how to use partitioning in proofs.
\begin{lemma}
	Let $K \from A \to \Assrt$ be a family of partitioning assertions. Then for every two distinct $v, w \in A$ and for every atom $\atom_v \in \Atoms(K(v))$, $\atom_v \subseteq \Outcomes \setminus \psmallestone(K(w))$.
\end{lemma}

\subsection{\Precise assertions}

\begin{lemma}
    \Cref{rule:precise-cond} is sound.
\end{lemma}
\begin{proof}
    If for some $v \in A$ the only model of $K(v)$ is $\invalid$, then also $\cond{\eta}{v}{K(v)}$ has as only model $\invalid$, which makes it \precise.
    Therefore, wlog we can assume that all $K(v)$ have a valid model.
    Since for every $v \in A$ we have that $K(v) : \Precise$, we let $(\salg_v, \prob_v) = \minmod(K(v))$.

    Fix $v \in A$. By \cref{prop:assertions-completion-closure} we have that any probability space $\psp$ with the same closure as $(\salg_v, \prob_v)$ is also a model of $K(v)$. Particularly, the minimal probability space with the same closure as defined in \cref{lemma:atoms-minimal-completion} is a model of $K(v)$. Since there can only be one minimal element, $(\salg_v, \prob_v)$ is the model as defined in \cref{lemma:atoms-minimal-completion}. Particularly, it has a single atom of null-probability, that we call $\nullatom_v$. Note that $\nullatom_v = \Outcomes \setminus \psmallestone(\prob_v)$, which also means for any other atom $\atom_v \neq \nullatom_v$ we have $\prob_v(\atom_v) > 0$ and $\atom_v \subseteq \psmallestone(\prob_v)$.

    Let $\salg \is \pUnion_v \salg_v$. Let us fix any atom $\atom \in \Atoms(\salg)$. By \cref{lemma:atoms-union}, we know that there exists $\atom_v \in \Atoms(\salg_v)$ for every $v$ such that $\atom = \bigcap_v \atom_v$. If for all $v$ we have $\atom_v = \nullatom_v$, then we denote $\atom$ with $\nullatom$. Otherwise, there exists at least a $w$ such that $\atom_{w} \neq \nullatom_{w}$, which means $\atom_w \subseteq \psmallestone(\prob_w)$.
    Since $K$ partitions, for every $v' \neq w$ we have $\psmallestone(\prob_{w}) \cap \psmallestone(\prob_{v'}) = \emptyset$ or, equivalently, $\psmallestone(\prob_{w}) \subseteq \Outcomes \setminus \psmallestone(\prob_{v'}) = \nullatom_{v'}$. So $\atom_w \subseteq \nullatom_{v'}$ for all $v' \neq w$.
    Since $\atom = \bigcap_v \atom_v$ is an element of the partition $\Atoms(\salg)$ it is non-empty. This is only possible if, for all $v' \neq w$, the selected $\atom_{v'}$ is precisely $\nullatom_{v'}$. However, since $\atom_w \subseteq \nullatom_{v'}$ for all $v' \neq w$, we have that $\atom = \bigcap_v \atom_v = \atom_w \cap \bigcap_{v\ \neq w} \nullatom_{v'} = \atom_w$.
    Therefore any atom $\atom \in \Atoms(\salg)$ is either $\nullatom = \bigcap_v \nullatom_v$ or $\atom_{w} \in \Atoms(\salg_w) \setminus \set[\big ]{ \nullatom_w }$ for some $w$. In formula
    \[
    \Atoms(\salg) = \set[\big ]{ \nullatom } \dunion \biguplus_{v \in A} \big( \Atoms(\salg_v) \setminus \set[\big ]{ \nullatom_v } \big) .
    \]

    Let us define, for every $v$, the function $\prob^c_{v} \from \salg \to [0,1]$ defined on atoms as $\prob^c_{v}(\atom) = \prob_{v}(\atom)$ if $\atom \in \Atoms(\salg_v) \setminus \set[\big ]{ \nullatom_w }$ and $0$ otherwise, and then extended to the full $\salg$ by additivity. This is a probability measure because $\prob_{v}$ is, and $(\salg_v, \prob_v) \sqsubseteq (\salg, \prob^c_v)$. Since assertions are upwards-closed, $(\salg, \prob^c_v) \models K(v)$. We can then define the combined probability measure as $\prob^c \is \bind(\eta, \fun v . \prob^c_v)$. With this, we get $(\salg, \prob^c) \models \CMod{\eta} K$.

    We claim $(\salg, \prob^c)$ is the minimal model of $\CMod{\eta} K$. Take a model $a \models \CMod{\eta} K$. Wlog $a \neq \invalid$ ($\invalid$ is greater than any other resource), so $a = (\salg', \prob')$. Wlog we can assume that there exists $\krnl$ such that $\prob' = \bind(\eta, \krnl)$ and $\forall v \in A \st (\salg', \krnl(v)) \models K(v)$; if this is not the case then $a$ is greater than one such resource, so by transitivity we get that $a$ is greater than $(\salg, \prob^c)$. Since $(\salg_v, \prob_v)$ is the minimal model of $K(v)$, we have $(\salg_v, \prob_v) \sqsubseteq (\salg', \krnl(v))$.

    By \cref{prop:partition-order}, every atom of $\salg'$ is contained in an atom of $\salg_v$. This holds for every $v \in A$, therefore it also holds for $\Atoms(\salg)$: take an atom $\atom \in \salg'$, then for every $v$ it must be contained in some $\atom_v$. Every $\atom_v$ is either in $\Atoms(\salg)$ or is $\nullatom_v$. However, $\atom_v \neq \nullatom_v$ and $\atom_w \neq \nullatom_w$ are disjoint for $v \neq w$, so for them both to contain $\atom$ either $\atom_v = \nullatom_v$ or $\atom_w = \nullatom_w$. We extend this reasoning to show that at most one of the $\atom_v$ is not $\nullatom_v$. Therefore $\atom$ is contained in either one $\atom_v \in \Atoms(\salg)$ for some $v$, or in all the $\nullatom_v$, so it belongs to their intersection $\bigcap_v \nullatom_v = \nullatom \in \Atoms(\salg)$. Thus, $\salg \subseteq \salg'$.

    Again because of $(\salg_v, \prob_v) \sqsubseteq (\salg', \krnl(v))$, we have $\krnl(v)$ is defined on every atom $\atom_v \in \Atoms(\salg_v)$ and $\krnl(v)(\atom_v) = \prob_v(\atom_v)$. Particularly, this means $\krnl(v)(\nullatom_v) = 0$, so for every $w \neq v$ and every atom $\atom_w \in \Atoms(\salg_v) \setminus \set[\big ]{ \nullatom_w }$, $\krnl(v)(\atom_w) = 0$ because $\atom_w \subseteq \nullatom_v$. Therefore, for every atom $\atom \in \Atoms(\salg)$ we have $\krnl(v)(\atom) = \prob^c_{v}(\atom)$, which implies $\prob^c_v = \restr{\krnl(v)}{\salg} $.
    Together with the fact that $\salg \subseteq \salg'$ this means $(\salg, \prob^c_v) \sqsubseteq (\salg', \krnl(v))$, for every $v$.

    Since $\bind(\eta, \cdot)$ is monotone we get $(\salg, \bind(\eta, \fun v . \prob^c_v)) \sqsubseteq (\salg', \bind(\eta, \krnl))$, that proves minimality of $(\salg, \bind(\eta, \fun v . \prob^c_v))$.
\end{proof}

A corollary of the proof of this lemma is a (constructive) description of the atoms of the \salgebra of the minimal model of $\cond{\prob}{v}{K(v)}$:
\[
\Atoms(\salg) = \set[\big ]{ \nullatom } \dunion \biguplus_{v \in A} \big( \Atoms(\salg_v) \setminus \set[\big ]{ \nullatom_v } \big) .
\]

\subsection{\Bluebell{} rules}

\begin{lemma}\label{proof:c-precise-unframe}
    \Cref{rule:c-precise-unframe} is sound.

    \begin{proofrule}
        \infer*[lab=c-\precise{}-unframe]{
    P : \Precise \\
    \forall v \in \psupp(\prob) \st
    K(v) \proves \sure{\aexpr = v}
}{
    \cond{\prob}{v}{(P * K(v))}
    \proves
    P * \cond{\prob}{v}{K(v)}
}
         \label{rule:c-precise-unframe}
    \end{proofrule}
\end{lemma}
\begin{proof}
    Fix a valid model $a \models \cond{\prob}{v}{(P * K(v))}$.
    By definition of conditioning, there exist $\salg$ and $\krnl$ such that $(\salg, \bind(\prob, \krnl)) \raLeq a$ and, for all $v \in \psupp(\prob)$, $(\salg, \krnl(v)) \models P * K(v)$.
    Therefore, for all $v \in \psupp(\prob)$ there exist $b^P_v \models P$ and $b^K_v \models K(v)$ such that $b^P_v \raOp b^K_v \raLeq (\salg, \krnl(v))$.
    In particular, $b^P_v$ and $b^K_v$ are valid.

    In the rest of the proof, all the families indexed by $v$ are only defined for $v \in \psupp(\prob)$. Since $\bind(\prob, \cdot)$ only depends on the values of a kernel on $\psupp(\prob)$, they can be extended arbitrarily outside of it.

    Since $\psupp(\prob) \neq \emptyset$, $P$ has a valid model. Because $P$ is \precise, it has a valid minimum model $(\salg_P, \nu_P) \is \minmod(P)$, and $(\salg_P, \nu_P) \raLeq b^P_v$ for all $v \in \psupp(\prob)$.
    Fix $v \in \psupp(\prob)$. By monotonicity of $\raOp$ (\cref{def:ra}),
    \[
    (\salg_P, \nu_P) \raOp b^K_v \raLeq b^P_v \raOp b^K_v \raLeq (\salg, \krnl(v)) .
    \]
    Since resources are equivalence classes of probability spaces with the same completion, we can choose as representative of $b^K_v$ the minimal probability space $(\salg_v, \nu_v)$ given by \cref{lemma:atoms-minimal-completion}. Its atoms are the atoms of non-null probability, whose union is $\psmallestone(\nu_v)$ (\cref{lemma:atoms-prob-support}), together with a single null atom $\nullatom_v = \Outcomes \setminus \psmallestone(\nu_v)$.
    Writing $(\salg^c_v, \krnl^c(v)) \is \Completion(\salg, \krnl(v))$, the inequality above means that $(\salg_P, \nu_P) \iprod (\salg_v, \nu_v)$ is defined and
    \begin{equation}\label{eq:c-precise-unframe:frame-v}
        (\salg_P, \nu_P) \iprod (\salg_v, \nu_v) \extTo (\salg^c_v, \krnl^c(v)) .
    \end{equation}
    In particular, $\salg_P \subseteq \salg^c_v$, $\salg_v \subseteq \salg^c_v$, $\krnl^c(v)$ extends both $\nu_P$ and $\nu_v$, and $\krnl^c(v)(Y \cap X) = \nu_P(Y) \cdot \nu_v(X)$ for all $Y \in \salg_P$ and $X \in \salg_v$.

    We now put together the models $(\salg_v, \nu_v)$ of $K(v)$.
    Since $K(v) \proves \sure{\aexpr = v}$ for all $v \in \psupp(\prob)$, $K$ partitions (restricted to $\psupp(\prob)$), so $\psmallestone(\nu_v) \cap \psmallestone(\nu_w) = \emptyset$ for all $v \neq w$.
    Let $\salg_K \is \pUnion_{v \in \psupp(\prob)} \salg_v$.
    The proof of \cref{rule:precise-cond} computes the atoms of $\salg_K$ using only these two facts: $K$ partitions, and each $\salg_v$ has a single null atom $\nullatom_v$. Therefore
    \[
    \Atoms(\salg_K) = \set[\big ]{ \nullatom } \dunion \biguplus_{v \in \psupp(\prob)} \big( \Atoms(\salg_v) \setminus \set[\big ]{ \nullatom_v } \big) ,
    \]
    where $\nullatom = \bigcap_v \nullatom_v$.
    As in that proof, for every $v \in \psupp(\prob)$ we define $\krnl_K(v) \in \Dist(\salg_K)$ on atoms as $\krnl_K(v)(\atom) \is \nu_v(\atom)$ if $\atom \in \Atoms(\salg_v) \setminus \set{\nullatom_v}$ and $0$ otherwise, and extend it to $\salg_K$ by additivity.
    The atoms of $\salg_K$ contained in $\nullatom_v$ are exactly the ones that are not in $\Atoms(\salg_v) \setminus \set{\nullatom_v}$. Therefore $\krnl_K(v)(\nullatom_v) = 0 = \nu_v(\nullatom_v)$, so $(\salg_v, \nu_v) \extTo (\salg_K, \krnl_K(v))$.
    By \cref{prop:assertions-completion-closure}, $(\salg_K, \krnl_K(v)) \models K(v)$ for all $v \in \psupp(\prob)$, and hence
    \[
    (\salg_K, \bind(\prob, \krnl_K)) \models \cond{\prob}{v}{K(v)} .
    \]

    We claim that, for every $v \in \psupp(\prob)$, the independent product $(\salg_P, \nu_P) \iprod (\salg_K, \krnl_K(v))$ exists and
    \begin{equation}\label{eq:c-precise-unframe:prod-v}
        (\salg_P, \nu_P) \iprod (\salg_K, \krnl_K(v)) \extToC (\salg, \krnl(v)) .
    \end{equation}
    Fix $v \in \psupp(\prob)$.
    First, we show that $\salg_K \subseteq \salg^c_v$ and $\krnl_K(v) = \restr{\krnl^c(v)}{\salg_K}$. It is enough to check this on the atoms of $\salg_K$, because all the other events are countable disjoint unions of atoms (\cref{lemma:sigma-alg-representation}).
    The atoms $\atom \in \Atoms(\salg_v) \setminus \set{\nullatom_v}$ are in $\salg_v \subseteq \salg^c_v$, and $\krnl^c(v)(\atom) = \nu_v(\atom) = \krnl_K(v)(\atom)$.
    Every other atom of $\salg_K$ is a subset of $\nullatom_v \in \salg_v$, and $\krnl^c(v)(\nullatom_v) = \nu_v(\nullatom_v) = 0$. Since $(\salg^c_v, \krnl^c(v))$ is complete, such an atom is in $\salg^c_v$ and has probability $0 = \krnl_K(v)(\atom)$.
    Together with $\salg_P \subseteq \salg^c_v$, this gives $\salg_P \punion \salg_K \subseteq \salg^c_v$.
    Now fix $Y \in \salg_P$ and $X \in \salg_K$. By the decomposition of the atoms of $\salg_K$, we can write $X = X_v \dunion X_0$, where $X_v \in \salg_v$ is the union of the atoms in $\Atoms(\salg_v) \setminus \set{\nullatom_v}$ contained in $X$, and $X_0 \subseteq \nullatom_v$. In particular, $\krnl^c(v)(X_0) = 0$ and $\krnl_K(v)(X) = \nu_v(X_v)$. Therefore
    \[
    \krnl^c(v)(Y \cap X)
    = \krnl^c(v)(Y \cap X_v) + \krnl^c(v)(Y \cap X_0)
    = \nu_P(Y) \cdot \nu_v(X_v) + 0
    = \nu_P(Y) \cdot \krnl_K(v)(X) .
    \]
    This means that $\restr{\krnl^c(v)}{\salg_P \punion \salg_K}$ satisfies the defining property of the independent product of $(\salg_P, \nu_P)$ and $(\salg_K, \krnl_K(v))$. By uniqueness of the independent product (\cref{def:indep-comb}), the product exists and
    \[
    (\salg_P, \nu_P) \iprod (\salg_K, \krnl_K(v)) = (\salg_P \punion \salg_K, \restr{\krnl^c(v)}{\salg_P \punion \salg_K}) \extTo (\salg^c_v, \krnl^c(v)) ,
    \]
    which proves \eqref{eq:c-precise-unframe:prod-v}.

    By \cref{lemma:fibre-prod-exists}, $(\salg_P, \nu_P) \iprod (\salg_K, \bind(\prob, \krnl_K))$ exists and
    \[
    (\salg_P, \nu_P) \iprod (\salg_K, \bind(\prob, \krnl_K))
    = (\salg_P \punion \salg_K, \bind(\prob, \fun v . \nu_P \iprod \krnl_K(v))) .
    \]
    By \eqref{eq:c-precise-unframe:prod-v} and \cref{lemma:bind-monotone-completion},
    \[
    (\salg_P, \nu_P) \raOp (\salg_K, \bind(\prob, \krnl_K))
    = (\salg_P \punion \salg_K, \bind(\prob, \fun v . \nu_P \iprod \krnl_K(v)))
    \raLeq (\salg, \bind(\prob, \krnl))
    \raLeq a .
    \]
    Since $(\salg_P, \nu_P) \models P$ and $(\salg_K, \bind(\prob, \krnl_K)) \models \cond{\prob}{v}{K(v)}$, we conclude that $a \models P * \cond{\prob}{v}{K(v)}$.
\end{proof}
 \section{SMT encoding}\label{sec:app:smt-encoding}

\begin{proof}[Proof of \cref{prop:entailment-precise-leq}]
    We prove the two implications separately.
    \begin{casesplit}
        \case[$\Rightarrow$] Since $P \proves Q$, every model of $P$ is also a model of $Q$. Particularly, $P(\minmod(P))$ that implies $Q(\minmod(P))$, which in turn means $\minmod(Q) \raLeq \minmod(P)$.
        \case[$\Leftarrow$] Assume $\minmod(Q) \raLeq \minmod(P)$ and take any resource $a$ such that $\raValid(a)$ and $P(a)$. Then $\minmod(Q) \raLeq \minmod(P) \raLeq a$, so $Q(a)$.
    \end{casesplit}
\end{proof}

\cref{prop:countable-partition-generated} is proved in \cref{sec:app:probability-spaces}.

\begin{proof}[Proof of \cref{prop:hmc-characterization}]
    The proof is by induction on the syntax of $P$.
    \begin{casesplit}
        \case*[$P = \pure{\varphi}$] If $\varphi$ is satisfiable, then $P = \fun a . \True$, so every valid probability space is a model of $P$. Otherwise, $P = \fun a . \False$, so there is no model of $P$.
        \case*[$P = \sure{\aexpr}$] If $\aexpr$ is satisfiable, let $S = \set{ \store \in \Store | \aexpr(\store) = \true }$. The probability space $(\set{ \emptyset, S, \Store \setminus S, \Store }, \prob)$, where $\prob(S) = 1$, is a valid model of $P$. Otherwise, the assertion is equivalent to $\sure{\false}$, which has no valid model because it must assign probability $0$ to $\Store$.
        \case*[$P = \distAs{\aexpr}{\prob}$] This follows from the definition of $\distAs{\aexpr}{\prob}$.         \case*[$P = P_1 * P_2$] This case is \cref{lemma:indep-prod-exists}, proved in \citet[Lemma~C.6]{DBLP:journals/corr/abs-2402-18708}.
        \case*[$P = \cond{\prob}{v}{\asequal{\aexpr}{v} * P(v)}$] By inductive hypothesis, $\asequal{\aexpr}{v} * P(v)$ has a valid model for every $v$. Following the proof of \cref{proof:c-precise-unframe}, we can put together the valid model for each fiber $v$ to obtain a valid model for the whole assertion: it is precisely $(\salg_K, \bind(\prob, \krnl_K)) \models \cond{\prob}{v}{K(v)}$ in that proof.
    \end{casesplit}
\end{proof}

\cref{prop:partition-order} is proved in \cref{sec:app:probability-spaces}.

\begin{proof}[Proof of \cref{th:entailment-iff-smt-formula}]
    By \cref{prop:entailment-precise-leq} we can use $\minmod(Q) \raLeq \minmod(P)$ instead of $P \proves Q$.
    We prove the two implications separately.
    \begin{casesplit}
        \case[$\Rightarrow$]
        Assume $\minmod(Q) \raLeq \minmod(P)$.
        If $\minmod(P) = \invalid$ then, by \cref{prop:hmc-characterization}, $\lnot \HasModelConstraint(P)$ is true and the formula is satisfiable.
        Otherwise $P$ must have a valid model. Let $(\salg_P, \prob_P) = \minmod(P)$. Since $\minmod(Q) \raLeq \minmod(P) \neq \invalid$, we have that $\minmod(Q) \neq \invalid$, so $Q$ has a valid model too. Let $(\salg_Q, \prob_Q) = \minmod(Q)$.
        Since $P$ (resp. $Q$) has a valid model, $\HasModelConstraint(P)$ (resp. $\HasModelConstraint(Q)$) is true.
        Since $\salg_Q \subs \salg_P$, by \cref{prop:partition-order} we have that every atom $\atom$ of $\salg_P$ is contained in a unique $\atom'$ of $\salg_Q$, therefore $\InclusionMap{}$ is true.
        Lastly, $\prob_Q = \restr{\prob_P}{\salg_Q}$ correspond exactly to $\ProbMatch{}$.
        Therefore, either $\lnot \HasModelConstraint(P)$ or $\HasModelConstraint(P) \land \HasModelConstraint(Q) \land \InclusionMap{} \land \ProbMatch{}$.

        \case[$\Leftarrow$]
        Assume the formula in the theorem is satisfiable.
        If $\lnot \HasModelConstraint(P)$ is true, by \cref{prop:hmc-characterization} $\minmod(P) = \invalid$, the top element of $\raLeq$, so $\minmod(Q) \raLeq \invalid$ holds.
        If $\HasModelConstraint(P)$ is true then also $\HasModelConstraint(Q)$, $\InclusionMap{}$ and $\ProbMatch{}$ are true.
        Let $(\salg_P, \prob_P) = \minmod(P)$ and $(\salg_Q, \prob_Q) = \minmod(Q)$.
        $\InclusionMap{}$ means that every atom $\atom$ of $\salg_P$ either has probability $0$ or is contained on the unique atom $\atom'$ of $\salg_Q$ such that $\indicator_{\atom, \atom'}$ is true. Atoms of $\salg_P$ with probability $0$ are split into singletons by the completion of the probability space, so they are also contained in a unique atom of $\salg_Q$. By \cref{prop:partition-order}, $\salg_Q \subs \salg_P$.
        Lastly, $\ProbMatch{}$ ensures exactly that $\prob_Q = \restr{\prob_P}{\salg_Q}$. This means $\minmod(Q) \raLeq \minmod(P)$.
    \end{casesplit}
\end{proof}

 \section{Symbolic Separation Logic Solver}\label{sec:app:symbolic-solver}

As an additional invariant, the SL solver never introduces an evar in $\Gamma$ or $P$, but only in $Q$.

\subsection{Rewritings and Invertible rules}\label{sec:app:symbolic-solver:invertible-rules}

The rules are in \cref{fig:app:normalizing-rewritings,fig:app:normalizing-invertible-rules}.
We prove all those rules using \Bluebell{} rules. Those rules can be found in \citet[Fig.~9 and 11]{DBLP:journals/corr/abs-2402-18708}, and we refer to them by name, eg.\ \bbrule{sure-merge}.
Besides them, we use \cref{rule:c-precise-unframe} and the standard laws of affine separation logic with pure assertions, including the Leibniz law $\pure{x = t} * P \lequiv \pure{x = t} * P\subst{x -> t}$.

Following the simplifications in \cref{sec:bluebell}, we ignore permissions and the side conditions about them, and we use all the rules with $i = 1$ and write $\aexpr$ for $\aexpr\at{1}$.
Rules stated for $\sure{\cdot}$ apply equally to $\pure{\cdot}$ (when the expression only mentions logical variables), and the proofs cover both cases.

We start with three basic facts that we use throughout.

\begin{lemma}\label{lemma:app:basic-facts}
    The following hold for all assertions $P, Q$ and expressions $\aexpr, \aexpr_1, \aexpr_2$:
    \begin{enumerate}
        \item\label{item:app:weaken} $P * Q \proves P$;
        \item\label{item:app:sure-dup} $\sure{\aexpr} \lequiv \sure{\aexpr} * \sure{\aexpr}$;
        \item\label{item:app:sure-mono} $\sure{\aexpr_1} \proves \sure{\aexpr_2}$ if $\aexpr_1$ implies $\aexpr_2$, ie.\ $\aexpr_1(s) \implies \aexpr_2(s)$ for all stores $s$.
    \end{enumerate}
\end{lemma}
\begin{proof}
    \Cref{item:app:weaken} is by affinity of \Bluebell model.
    \Cref{item:app:sure-dup} holds by \bbrule{sure-merge}, since $\aexpr \land \aexpr$ and $\aexpr$ are the same expression.
    For \cref{item:app:sure-mono}, $\aexpr_1(s)$ is true if and only if  $(\aexpr_1 \land \aexpr_2)(s)$, so
    \begin{eqexplain}
        \sure{\aexpr_1}
        \whichisequiv*
        \sure{\aexpr_1 \land \aexpr_2}
        \whichisequiv
        \sure{\aexpr_1} * \sure{\aexpr_2}
        \bybb{sure-merge}
        \whichproves
        \sure{\aexpr_2}
        \by{\cref{item:app:weaken}}
    \end{eqexplain}
\end{proof}

\begin{figure}[tp]
    \rulesection*{Rewritings}
    \begin{proofrules}
        \small
\infer*[lab=sure-and-to-star]{
        }{
            \sure{\aexpr} \land P
            \lequiv
            \sure{\aexpr} * P
        }

\infer*[lab=sure-split-and]{
        }{
            \sure{\aexpr_1 \land \aexpr_2}
            \lequiv
            \sure{\aexpr_1} * \sure{\aexpr_2}
        }
        \label{rule:rewriting-sure-split-and}

\infer*[lab=true-unit]{
            {\odot} \in \set{*, \land}
        }{
            P \odot \pure{\True}
            \lequiv
            P
        }
        \label{rule:rewriting-true-unit}

\infer*[lab=eq-sym]{
        }{
            \asequal{\aexpr_1}{\aexpr_2}
            \lequiv
            \asequal{\aexpr_2}{\aexpr_1}
        }
        \label{rule:rewriting-eq-sym}

\infer*[lab=lift-exists]{
            y \text{ fresh}
        }{
            (\exists x \of X \st P(x)) * Q
            \lequiv
            \exists y \of X \st (P(y) * Q)
        }

\infer*[lab=lift-exists-and]{
            y \text{ fresh}
        }{
            (\exists x \of X \st P(x)) \land Q
            \lequiv
            \exists y \of X \st (P(y) \land Q)
        }
        \label{rule:rewriting-lift-exists-and}

\infer*[lab=split-indep-prod]{
        }{
            \distAs{\aexpr}{(\prob_1 \prodtimes \prob_2)}
            \lequiv
            \distAs{\proj_1(\aexpr)}{\prob_1} * \distAs{\proj_2(\aexpr)}{\prob_2}
        }
        \label{rule:rewriting-split-indep-prod}
    \end{proofrules}
    \rulesectionend
    \Description{See caption.}
    \caption{Rewritings applied by the normalizing steps of \thetool{}. Rules stated for $\sure{\cdot}$ apply equally to $\pure{\cdot}$. \Cref{rule:rewriting-lift-exists-and} is only applied to $P$, and \cref{rule:rewriting-split-indep-prod} only to $Q$.}
    \label{fig:app:normalizing-rewritings}
\end{figure}

\begin{figure}[tp]
    \rulesection*{Invertible rules}
    \begin{proofrules}
        \small
\infer*[double, lab=invert-sure-P]{
            \JD \Lambda > \Gamma, \sure{\aexpr} ; P |- Q
        }{
            \JD \Lambda > \Gamma ; \sure{\aexpr} * P |- Q
        }

\infer*[double, lab=elim-sure-Q]{
            \JD \Lambda > \Gamma, \sure{\aexpr} ; P |- Q
        }{
            \JD \Lambda > \Gamma, \sure{\aexpr} ; P |- \sure{\aexpr} * Q
        }
        \label{rule:invertible-elim-sure-q}

\infer*[double, lab=invert-c-cons]{
            \JD \Lambda, \forall v \in \psupp(\prob) > \Gamma ; K_1(v) |- K_2(v)
            \\
            \sure{\aexpr = \rho(v)} \text{ in both } K_1(v) \text{ and } K_2(v)
        }{
            \JD \Lambda > \Gamma ; \cond{\prob}{v}{K_1(v)} |- \cond{\prob}{v}{K_2(v)}
        }
        \label{rule:invertible-c-cons}

\infer*[double, lab=invert-and-Q]{
            \JD \Lambda > \Gamma ; P |- Q_1
            \\
            \JD \Lambda > \Gamma ; P |- Q_2
            \\
            \Lambda \text{ contains no $\exists$}
        }{
            \JD \Lambda > \Gamma ; P |- Q_1 \land Q_2
        }
        \label{rule:invertible-and-q}

\infer*[double, lab=invert-exists-P]{
            \JD \Lambda, \forall y \of X > \Gamma ; P(y) |- Q
            \\
            y \text{ fresh}
        }{
            \JD \Lambda > \Gamma ; (\exists x \of X \st P(x)) |- Q
        }

\infer*[double, lab=invert-sure-rewrite]{
            \JD \Lambda > \Gamma\subst{x -> \aexpr} ; P\subst{x -> \aexpr} |- Q\subst{x -> \aexpr}
            \\
            x \text{ not a conditioning or size variable}
        }{
            \JD \Lambda > \Gamma, \asequal{x}{\aexpr} ; P |- Q
        }
\label{rule:app:invertible-sure-rewrite}

\infer*[double, lab=invert-sure-Q]{
            \JD \Lambda > \Gamma ; P |- \sure{\aexpr}
            \\
            \JD \Lambda > \Gamma, \sure{\aexpr} ; P |- Q
            \\
            \aexpr \text{ contains no evars}
        }{
            \JD \Lambda > \Gamma ; P |- \sure{\aexpr} * Q
        }

\infer*[double, lab=invert-sure-Q-def]{
            \JD \Lambda > \Gamma ; P |- \asequal{x}{\aexpr}
            \\
            \JD \Lambda > \Gamma\subst{x -> \aexpr} ; P\subst{x -> \aexpr} |- Q\subst{x -> \aexpr}
            \\\\
            \Lambda \text{ does not contain } \exists
            \\
            x \notin \FV(P) \lor \aexpr \text{ contains no evars}
        }{
            \JD \Lambda > \Gamma ; P |- \asequal{x}{\aexpr} * Q
        }
        \label{rule:invertible-sure-q-def-eq}

\infer*[double, lab=evar-witness]{
            \JD \Lambda > \Gamma\subst{x -> \aexpr} ; P\subst{x -> \aexpr} |- Q\subst{x -> \aexpr}
            \\\\
            \Lambda \text{ contains } \exists x \of X
            \\
            \FV(\aexpr) \text{ quantified before $x$ in } \Lambda
            \\\\
            x \notin \FV(P) \lor \aexpr \text{ contains no evars}
        }{
            \JD \Lambda > \Gamma ; P |- \asequal{x}{\aexpr} * Q
        }
        \label{rule:invertible-instantiate-evar}

\infer*[double, lab=prune-context]{
            \JD \Lambda > \Gamma ; P |- Q
            \\
            \FV(\Lambda', \Gamma') \inters \FV(\Lambda, \Gamma, P, Q) = \emptyset
        }{
            \JD \Lambda \uplus \Lambda' > \Gamma, \Gamma' ; P |- Q
        }
\label{rule:app:invertible-prune-context}

\infer*[double, lab=remove-true]{
            \JD \Lambda > \Gamma ; P |- Q
        }{
            \JD \Lambda > \Gamma, \sure{\true} ; P |- Q
        }
        \label{rule:invertible-remove-true}

\infer*[double, lab=solve-true]{
        }{
            \JD \Lambda > \Gamma ; P |- \pure{\True}
        }
        \label{rule:invertible-solve-true}
    \end{proofrules}
    \rulesectionend
    \Description{See caption.}
    \caption{Invertible rules applied by the normalizing steps of \thetool{}, in the order in which they are tried. Rules stated for $\sure{\cdot}$ apply equally to $\pure{\cdot}$. In \cref{rule:invertible-c-cons}, $\rho$ is a (possibly empty) sequence of projections. In \ruleshort{prune-context}, $\Lambda \uplus \Lambda'$ is an order-preserving interleaving of $\Lambda$ and $\Lambda'$.}
    \label{fig:app:normalizing-invertible-rules}
\end{figure}

\subsubsection{Rewritings}

\begin{lemma}\label{lemma:rewriting-sure-and-to-star}
    \Cref{rule:rewriting-sure-and-to-star} is sound.
\end{lemma}
\begin{proof}
    The $(\proves)$ direction is \bbrule{sure-and-star}, whose side condition only concerns permissions.
    The $(\provedby)$ direction is \bbrule{star-to-and}.
    For $\pure{\phi} \land P \lequiv \pure{\phi} * P$, the $(\proves)$ direction is a standard law and the $(\provedby)$ direction is \bbrule{star-to-and}.
\end{proof}

\begin{lemma}\label{lemma:rewriting-sure-split-and}
    \Cref{rule:rewriting-sure-split-and} is sound.
\end{lemma}
\begin{proof}
    Both directions are \bbrule{sure-merge}. For $\pure{\cdot}$, it is a standard law.
\end{proof}

\begin{lemma}\label{lemma:rewriting-true-unit}
    \Cref{rule:rewriting-true-unit} is sound.
\end{lemma}
\begin{proof}
    For ${\odot} = {*}$, the $(\provedby)$ direction is a standard law, and the $(\proves)$ direction is $P * \pure{\True} \proves P$ by \cref{lemma:app:basic-facts}~(\ref{item:app:weaken}).
    For ${\odot} = {\land}$, the $(\proves)$ direction is $\land$-elimination, and the $(\provedby)$ direction is $\land$-introduction with $P \proves \pure{\True}$.
\end{proof}

\begin{lemma}\label{lemma:rewriting-eq-sym}
    \Cref{rule:rewriting-eq-sym} is sound.
\end{lemma}
\begin{proof}
    The expressions $\aexpr_1 = \aexpr_2$ and $\aexpr_2 = \aexpr_1$ have the same denotation, so the two sides are the same assertion.
    For $\pure{\cdot}$, the two sides are the same proposition.
\end{proof}

\begin{lemma}\label{lemma:rewriting-lift-exists}
    \Cref{rule:rewriting-lift-exists} is sound.
\end{lemma}
\begin{proof}
    Since $y$ is fresh, $\exists x \of X \st P(x)$ and $\exists y \of X \st P(y)$ are the same assertion up to renaming of the bound variable, and $y \notin \FV(Q)$.
    The rule is then the standard law that $\exists$ commutes with $*$.
\end{proof}

\begin{lemma}\label{lemma:rewriting-lift-exists-and}
    \Cref{rule:rewriting-lift-exists-and} is sound.
\end{lemma}
\begin{proof}
    As in \cref{lemma:rewriting-lift-exists}, using the standard law that $\exists$ commutes with $\land$.
\end{proof}

\begin{lemma}\label{lemma:rewriting-split-indep-prod}
    \Cref{rule:rewriting-split-indep-prod} is sound.
\end{lemma}
\begin{proof}
    The expressions $\aexpr$ and $(\proj_1(\aexpr), \proj_2(\aexpr))$ have the same denotation. Therefore
    \begin{eqexplain}
        \distAs{\aexpr}{(\prob_1 \prodtimes \prob_2)}
        \whichisequiv*
        \distAs{(\proj_1(\aexpr), \proj_2(\aexpr))}{(\prob_1 \prodtimes \prob_2)}
        \whichproves
        \distAs{\proj_1(\aexpr)}{\prob_1} * \distAs{\proj_2(\aexpr)}{\prob_2}
        \bybb{prod-split}
    \end{eqexplain}
    The $(\provedby)$ direction is the same chain read backwards, using \bbrule{prod-unsplit}.
\end{proof}

\subsubsection{Invertible rules}\label{sec:app:symbolic-solver:invertible-judgments}

Following \cref{def:judgment}, we read the judgment $\judgment$ as the meta-level statement $\sem{\Lambda}(\Gamma * P \proves Q)$.
Here $\Gamma$ is the separating conjunction of its elements ($\pure{\True}$ if $\Gamma$ is empty), and $\sem{\Lambda}$ is the prefix of meta-level quantifiers in $\Lambda$, in order: $\sem{(\forall x \of X), \Lambda'} J = \forall x \in X \st \sem{\Lambda'} J$, and similarly for $\exists$ and for $\forall v \in \psupp(\prob)$.
We assume that all the quantified sets are non-empty.
We use two facts of first-order logic:
\begin{description}
    \item[Monotonicity] if $J \implies J'$ for all values of the variables in $\Lambda$, then $\sem{\Lambda} J \implies \sem{\Lambda} J'$;
    \item[Merging] if $J$ does not mention the existentially quantified variables of $\Lambda$, then $\sem{\Lambda} J \land \sem{\Lambda} J' \implies \sem{\Lambda} (J \land J')$.
\end{description}
Merging holds because, since the sets are non-empty, $\sem{\Lambda} J$ is equivalent to $J$ universally quantified over the universal variables of $\Lambda$, and then we can conclude by monotonicity.

We prove that each rule is sound, ie.\ that its premises imply its conclusion. We do not prove the converse (invertibility).
For the $\pure{\cdot}$ variants of the rules, the same proofs work, replacing \bbrule{sure-and-star}, \cref{lemma:app:basic-facts}~(\ref{item:app:sure-dup}) and \cref{lemma:app:sure-eq-subst} by the corresponding standard laws of pure assertions.

Several rules substitute an expression for a variable defined by a sure equality. The next lemma justifies these substitutions. We also remark the the only existentially quantified variables are distributions, so an equality $\asequal{\evar{x}}{\aexpr}$ for $\evar{x}$ an evar must be pure (distributions cannot depend on program variables).

\begin{lemma}\label{lemma:app:sure-eq-subst}
    Let $x$ be a program variable, $\aexpr$ an expression, and $R$ an assertion in the syntax of \cref{fig:assertions-syntax} whose binders do not capture the free variables of $\aexpr$. Then
    \[
        \asequal{x}{\aexpr} * R \lequiv \asequal{x}{\aexpr} * R\subst{x -> \aexpr} .
    \]
\end{lemma}
\begin{proof}
    We prove by induction on $R$ that $\asequal{x}{\aexpr} * R \proves R\subst{x -> \aexpr}$.
    The lemma follows: $\asequal{x}{\aexpr} * R \proves \asequal{x}{\aexpr} * \asequal{x}{\aexpr} * R \proves \asequal{x}{\aexpr} * R\subst{x -> \aexpr}$ by \cref{lemma:app:basic-facts}~(\ref{item:app:sure-dup}), and symmetrically for the converse.
    We only show the first claim; the second one is symmetric.
    \begin{itemize}
        \item $R = \pure{\phi}$: pure assertions do not mention program variables, so $R\subst{x -> \aexpr} = R$, and we conclude by \cref{lemma:app:basic-facts}~(\ref{item:app:weaken}).
        \item $R = \sure{\aexpr'}$: the expression $x = \aexpr \land \aexpr'$ implies $\aexpr'\subst{x -> \aexpr}$, so
        \begin{eqexplain}
            \asequal{x}{\aexpr} * \sure{\aexpr'}
            \whichproves*
            \sure{x = \aexpr \land \aexpr'}
            \bybb{sure-merge}
            \whichproves
            \sure{\aexpr'\subst{x -> \aexpr}}
            \by{\cref{lemma:app:basic-facts}~(\ref{item:app:sure-mono})}
        \end{eqexplain}
        \item $R = \distAs{\aexpr'}{\prob}$: the expression $x = \aexpr$ implies $\aexpr'\subst{x -> \aexpr} = \aexpr'$, so
        \begin{eqexplain}
            \asequal{x}{\aexpr} * \distAs{\aexpr'}{\prob}
            \whichproves*
            \distAs{\aexpr'}{\prob} * \sure{\aexpr'\subst{x -> \aexpr} = \aexpr'}
            \by{\cref{lemma:app:basic-facts}~(\ref{item:app:sure-mono})}
            \whichproves
            \distAs{\aexpr'\subst{x -> \aexpr}}{\prob}
            \bybb{sure-sub}
        \end{eqexplain}
        where we apply \bbrule{sure-sub} with $f$ the identity, so that $\prob \circ \inv{f} = \prob$.
        \item $R = R_1 \land R_2$: $\asequal{x}{\aexpr} * (R_1 \land R_2) \proves (\asequal{x}{\aexpr} * R_1) \land (\asequal{x}{\aexpr} * R_2)$ by monotonicity of $*$, and we conclude by the induction hypothesis.
        \item $R = R_1 * R_2$: $\asequal{x}{\aexpr} * R_1 * R_2 \proves \asequal{x}{\aexpr} * R_1 * \asequal{x}{\aexpr} * R_2$ by \cref{lemma:app:basic-facts}~(\ref{item:app:sure-dup}), and we conclude by the induction hypothesis.
        \item $R = \exists \prob \of \Dist(X) \st R'(\prob)$: $\asequal{x}{\aexpr} * R \proves \exists \prob \of \Dist(X) \st (\asequal{x}{\aexpr} * R'(\prob))$ because $\exists$ commutes with $*$, and we conclude by the induction hypothesis.
        \item $R = \cond{\eta}{v}{K(v)}$:
        \begin{eqexplain}
            \asequal{x}{\aexpr} * \cond{\eta}{v}{K(v)}
            \whichproves*
            \cond{\eta}{v}{(\asequal{x}{\aexpr} * K(v))}
            \bybb{c-frame}
            \whichproves
            \cond{\eta}{v}{K(v)\subst{x -> \aexpr}}
            \bybb{c-cons}
        \end{eqexplain}
        where the premise of \bbrule{c-cons} is the induction hypothesis for $K(v)$, for all $v$. \qedhere
    \end{itemize}
\end{proof}

\begin{lemma}\label{lemma:invertible-sure-p}
    \Cref{rule:invertible-frame-persistent} is sound.
\end{lemma}
\begin{proof}
    Premise and conclusion are the same statement, by associativity of $*$.
    The implementation also splits the conjunctions in $\aexpr$, which is sound by \cref{lemma:rewriting-sure-split-and}.
\end{proof}

\begin{lemma}\label{lemma:invertible-elim-sure-q}
    \Cref{rule:invertible-elim-sure-q} is sound.
\end{lemma}
\begin{proof}
    By monotonicity, it is enough to show that $\Gamma * \sure{\aexpr} * P \proves Q$ implies
    \begin{eqexplain}
        \Gamma * \sure{\aexpr} * P
        \whichproves*
        \sure{\aexpr} * (\Gamma * \sure{\aexpr} * P)
        \by{\cref{lemma:app:basic-facts}~(\ref{item:app:sure-dup})}
        \whichproves
        \sure{\aexpr} * Q
        \by{premise}
    \end{eqexplain}
    The implementation matches the two $\sure{\aexpr}$ up to \cref{rule:rewriting-eq-sym}, which is sound by \cref{lemma:rewriting-eq-sym}.
\end{proof}

\begin{lemma}\label{lemma:invertible-c-cons}
    \Cref{rule:invertible-c-cons} is sound.
\end{lemma}
\begin{proof}
    By monotonicity, it is enough to show that if $\Gamma * K_1(v) \proves K_2(v)$ for all $v \in \psupp(\prob)$, then
    \begin{eqexplain}
        \Gamma * \cond{\prob}{v}{K_1(v)}
        \whichproves*
        \pure{\prob(\psupp(\prob)) = 1} * \Gamma * \cond{\prob}{v}{K_1(v)}
        \by{$\pure{\cdot}$-introduction}
        \whichproves
        \pure{\prob(\psupp(\prob)) = 1} * \cond{\prob}{v}{(\Gamma * K_1(v))}
        \bybb{c-frame}
        \whichproves
        \cond{\prob}{v}{(\pure{v \in \psupp(\prob)} * \Gamma * K_1(v))}
        \bybb{c-pure}
        \whichproves
        \cond{\prob}{v}{K_2(v)}
        \bybb{c-cons}
    \end{eqexplain}
    The premise of \bbrule{c-cons} is $\pure{v \in \psupp(\prob)} * \Gamma * K_1(v) \proves K_2(v)$ for all $v$, which holds by $\pure{\cdot}$-elimination and the premise of the rule.
    The side condition on $\sure{\aexpr = \rho(v)}$ is not needed for soundness.
\end{proof}

\begin{lemma}\label{lemma:invertible-and-q}
    \Cref{rule:invertible-and-q} is sound.
\end{lemma}
\begin{proof}
    Since $\Lambda$ contains no $\exists$, $\sem{\Lambda}$ commutes with $\land$, so the premises give $\sem{\Lambda}(\Gamma * P \proves Q_1 \text{ and } \Gamma * P \proves Q_2)$.
    We conclude by monotonicity and $\land$-introduction.
\end{proof}

\begin{lemma}\label{lemma:invertible-exists-p}
    \Cref{rule:invertible-exist-premise} is sound.
\end{lemma}
\begin{proof}
    The premise is $\sem{\Lambda}(\forall y \in X \st \Gamma * P(y) \proves Q)$.
    By monotonicity, it is enough to show that $\forall y \in X \st \Gamma * P(y) \proves Q$ implies $\Gamma * (\exists x \of X \st P(x)) \proves Q$.
    \begin{eqexplain}
        \Gamma * (\exists x \of X \st P(x))
        \whichisequiv*
        \exists y \of X \st (\Gamma * P(y))
        \by{\cref{lemma:rewriting-lift-exists}}
        \whichproves
        Q
        \by{$\exists$-elimination}
    \end{eqexplain}
    where $\exists$-elimination applies because $y$ is fresh, so $y \notin \FV(Q)$.
\end{proof}

\begin{lemma}\label{lemma:invertible-sure-rewrite}
    \Cref{rule:app:invertible-sure-rewrite} is sound.
\end{lemma}
\begin{proof}
    Since $x$ is not a conditioning variable, \cref{lemma:app:sure-eq-subst} applies to $\Gamma$, $P$, and $Q$.
    By monotonicity, it is enough to show that $\Gamma\subst{x -> \aexpr} * P\subst{x -> \aexpr} \proves Q\subst{x -> \aexpr}$ implies
    \begin{eqexplain}
        \Gamma * \asequal{x}{\aexpr} * P
        \whichisequiv*
        \asequal{x}{\aexpr} * \Gamma\subst{x -> \aexpr} * P\subst{x -> \aexpr}
        \by{\cref{lemma:app:sure-eq-subst}}
        \whichproves
        \asequal{x}{\aexpr} * Q\subst{x -> \aexpr}
        \by{premise}
        \whichisequiv
        \asequal{x}{\aexpr} * Q
        \by{\cref{lemma:app:sure-eq-subst}}
        \whichproves
        Q
        \by{\cref{lemma:app:basic-facts}~(\ref{item:app:weaken})}
    \end{eqexplain}
\end{proof}

\begin{lemma}\label{lemma:invertible-sure-q}
    \Cref{rule:invertible-sure-q} is sound.
\end{lemma}
\begin{proof}
    By the invariant and the hypothesis of the rule, the premise $\Gamma * P \proves \sure{\aexpr}$ does not mention any evar.
    Then, by merging and monotonicity, it is enough to show that $\Gamma * P \proves \sure{\aexpr}$ and $\Gamma * \sure{\aexpr} * P \proves Q$ imply
    \begin{eqexplain}
        \Gamma * P
        \whichproves*
        \sure{\aexpr} \land (\Gamma * P)
        \by{$\land$-introduction, first premise}
        \whichproves
        \sure{\aexpr} * \Gamma * P
        \bybb{sure-and-star}
        \whichproves
        \sure{\aexpr} * \Gamma * \sure{\aexpr} * P
        \by{\cref{lemma:app:basic-facts}~(\ref{item:app:sure-dup})}
        \whichproves
        \sure{\aexpr} * Q
        \by{second premise}
    \end{eqexplain}
    The side condition that $\aexpr$ contains no evars ensures that $\Gamma * \sure{\aexpr} * P$ still contains no evar.
\end{proof}

\begin{lemma}\label{lemma:invertible-sure-q-def-eq}
    \Cref{rule:invertible-sure-q-def-eq} is sound.
\end{lemma}
\begin{proof}
    Here $x$ is a program variable. If it is an evar, replace \cref{lemma:app:sure-eq-subst} with the Leibniz law.
    Since $\Lambda$ contains no $\exists$, merging applies. By monotonicity, it is enough to show that $\Gamma * P \proves \asequal{x}{\aexpr}$ and $\Gamma\subst{x -> \aexpr} * P\subst{x -> \aexpr} \proves Q\subst{x -> \aexpr}$ imply
    \begin{eqexplain}
        \Gamma * P
        \whichproves*
        \asequal{x}{\aexpr} \land (\Gamma * P)
        \by{$\land$-introduction, first premise}
        \whichproves
        \asequal{x}{\aexpr} * \Gamma * P
        \bybb{sure-and-star}
        \whichisequiv
        \asequal{x}{\aexpr} * \Gamma\subst{x -> \aexpr} * P\subst{x -> \aexpr}
        \by{\cref{lemma:app:sure-eq-subst}}
        \whichproves
        \asequal{x}{\aexpr} * Q\subst{x -> \aexpr}
        \by{second premise}
        \whichisequiv
        \asequal{x}{\aexpr} * Q
        \by{\cref{lemma:app:sure-eq-subst}}
    \end{eqexplain}
    The side condition $x \notin \FV(P) \lor \aexpr$ contains no evars ensures that $\Gamma\subst{x -> \aexpr} * P\subst{x -> \aexpr}$ still contains no evar.
\end{proof}

\begin{lemma}\label{lemma:invertible-instantiate-evar}
    \Cref{rule:invertible-instantiate-evar} is sound.
\end{lemma}
\begin{proof}
    Let $\Lambda = \Lambda_1, (\exists x \of X), \Lambda_2$.
    Since $x$ is an evar the equality is the pure $\pure{x = \aexpr}$.
    By the side condition, $\aexpr$ only mentions variables quantified in $\Lambda_1$, so it is a valid witness for $\exists x$, and in particular $x \notin \FV(\aexpr)$.
    Since $x$ does not occur in the premise, the premise is equivalent to $\sem{\Lambda_1, \Lambda_2}(\Gamma\subst{x -> \aexpr} * P\subst{x -> \aexpr} \proves Q\subst{x -> \aexpr})$.
    We prove the conclusion by choosing $\aexpr$ as the witness for $\exists x$.
    It remains to show $\sem{\Lambda_1, \Lambda_2}(\Gamma\subst{x -> \aexpr} * P\subst{x -> \aexpr} \proves \pure{\aexpr = \aexpr} * Q\subst{x -> \aexpr})$, which follows from the premise by monotonicity and $\pure{\cdot}$-introduction.
    The side condition $x \notin \FV(P) \lor \aexpr$ contains no evars ensures that $\Gamma\subst{x -> \aexpr} * P\subst{x -> \aexpr}$ still contains no evar.
\end{proof}

\begin{lemma}\label{lemma:invertible-prune-context}
    \Cref{rule:app:invertible-prune-context} is sound.
\end{lemma}
\begin{proof}
    By the side condition, the judgment $\Gamma * P \proves Q$ does not mention the variables of $\Lambda'$, and the sets they range over are non-empty, so $\sem{\Lambda}(\Gamma * P \proves Q)$ implies $\sem{\Lambda \uplus \Lambda'}(\Gamma * P \proves Q)$.
    We conclude by monotonicity, since $\Gamma * \Gamma' * P \proves \Gamma * P$ by \cref{lemma:app:basic-facts}~(\ref{item:app:weaken}).
\end{proof}

\begin{lemma}\label{lemma:invertible-remove-true}
    \Cref{rule:invertible-remove-true} is sound.
\end{lemma}
\begin{proof}
    By monotonicity, since $\Gamma * \sure{\true} * P \proves \Gamma * P$ by \cref{lemma:app:basic-facts}~(\ref{item:app:weaken}).
\end{proof}

\begin{lemma}\label{lemma:invertible-solve-true}
    \Cref{rule:invertible-solve-true} is sound.
\end{lemma}
\begin{proof}
    $\Gamma * P \proves \pure{\True}$ holds by $\pure{\cdot}$-introduction, and $\sem{\Lambda}$ of a statement that holds for all values of the variables holds, because the quantified sets are non-empty.
    The empty $*$ and $\land$ are $\pure{\True}$.
\end{proof}

\begin{figure}[t]
    \small
    \begin{algorithmic}[1]
        \FUNCTION{\implfun{find_matching_distr}}{$\Lambda, \Gamma, P, \aexpr, \prob$}
            \IF[needs no resource from $P$]{$\aexpr$ is constant under $\Lambda$}\label{line:fmd:const}
                \STATE $\prob_\aexpr \gets \CALL{ConstDistr}{\Lambda, \aexpr}$;\quad $\theta \gets \CALL{Unify}{\prob_\aexpr, \prob}$
                \IFTHEN{$\theta \neq \bot$}{\algorithmicreturn{} $\CALL{CheckDeps}{\Lambda, (\distAs{\aexpr}{\prob_\aexpr}, P, \theta)}$}
            \ENDIF
            \FOR{$\mathcal{R} \in [\{\textsc{Eq}, \textsc{UnifTrans}\},\ \{\textsc{Eq}, \textsc{UnifTrans}, \textsc{PushFwd}\}]$}\label{line:fmd:passes}
                \FOR{each $*$-conjunct $A$ of $P$, with $P = A * F$}\label{line:fmd:conjuncts}
                    \IF{$A = \distAs{\aexpr_1}{\prob_1}$}
                        \STATE $\prob' \gets \CALL{Transfer}{\mathcal{R}, \distAs{\aexpr_1}{\prob_1}, \aexpr}$\label{line:fmd:dist}
                    \ELSIF{$A = \cond{\eta}{v}{K}$}
                        \STATE $\prob' \gets$ first $\CALL{Transfer}{\mathcal{R}_{\mathrm{inj}}, \distAs{v}{\eta}, r} \neq \bot$ for $r \in \CALL{Readings}{K, \aexpr}$\label{line:fmd:cond}
                    \ENDIF
                    \STATE $\theta \gets \CALL{Unify}{\prob', \prob}$\label{line:fmd:unify}
                    \IFTHEN{$\theta \neq \bot$}{\algorithmicreturn{} $\CALL{CheckDeps}{\Lambda, (A, F, \theta)}$}\label{line:fmd:return}
                \ENDFOR
            \ENDFOR
            \RETURN $\bot$
        \ENDFUNCTION
        \item[]
        \FUNCTION[distribution of $\aexpr$ implied by $\distAs{\aexpr_1}{\prob_1}$]{Transfer}{$\mathcal{R}, \distAs{\aexpr_1}{\prob_1}, \aexpr$}
            \IFTHEN{$\textsc{Eq} \in \mathcal{R}$ \AND $\aexpr = \aexpr_1$}{\algorithmicreturn{} $\prob_1$}
            \IFTHEN{$\textsc{UnifTrans} \in \mathcal{R}$ \AND $\prob_1 = \Unif(n)$ \AND $\aexpr = f(\aexpr_1)$, $f$ invertible}{\algorithmicreturn{} $\prob_1$}\label{line:fmd:unif-trans}
            \IFTHEN{$\textsc{PushFwd} \in \mathcal{R}$ \AND $\aexpr = f(\aexpr_1)$}{\algorithmicreturn{} $\bind(\prob_1, f)$}\label{line:fmd:push-fwd}
            \RETURN $\bot$
        \ENDFUNCTION
    \end{algorithmic}
    \Description{Pseudocode of the function find\_matching\_distr.}
    \caption{Pseudocode of \implfun{find_matching_distr}, which looks for the resources in $P$ that pin down the distribution of $\aexpr$ to (an instance of) $\prob$. It returns the matched assertion, the frame, and the unifier for the evars of $\prob$, or $\bot$.}
    \label{fig:app:find-matching-distr}
\end{figure}

\subsection{Syntax-directed step}

We prove that the rules in \cref{fig:syntactic-rules} are sound, with the same conventions as \cref{sec:app:symbolic-solver:invertible-rules}.

\begin{lemma}\label{lemma:solver-c-cons}
    \Cref{rule:solver-c-cons} is sound.
\end{lemma}
\begin{proof}
    The premise is $\sem{\Lambda}(\forall v \in \psupp(\prob) \st \Gamma * \asequal{\aexpr}{v} * P(v) \proves Q(v))$.
    By monotonicity, it is enough to show that it implies
    \begin{eqexplain}
        \Gamma * \cond{\prob}{v}{(\asequal{\aexpr}{v} * P(v))}
        \whichproves*
        \pure{\prob(\psupp(\prob)) = 1} * \Gamma * \cond{\prob}{v}{(\asequal{\aexpr}{v} * P(v))}
        \by{$\pure{\cdot}$-introduction}
        \whichproves
        \pure{\prob(\psupp(\prob)) = 1} * \cond{\prob}{v}{(\Gamma * \asequal{\aexpr}{v} * P(v))}
        \bybb{c-frame}
        \whichproves
        \cond{\prob}{v}{(\pure{v \in \psupp(\prob)} * \Gamma * \asequal{\aexpr}{v} * P(v))}
        \bybb{c-pure}
        \whichproves
        \cond{\prob}{v}{(\asequal{\aexpr}{v} * Q(v))}
        \bybb{c-cons}
    \end{eqexplain}
    The premise of \bbrule{c-cons} holds for all $v$: by $\pure{\cdot}$-elimination we can assume $v \in \psupp(\prob)$, and then
    \begin{eqexplain}
        \Gamma * \asequal{\aexpr}{v} * P(v)
        \whichproves*
        \asequal{\aexpr}{v} * \Gamma * \asequal{\aexpr}{v} * P(v)
        \by{\cref{lemma:app:basic-facts}~(\ref{item:app:sure-dup})}
        \whichproves
        \asequal{\aexpr}{v} * Q(v)
        \by{premise}
    \end{eqexplain}
\end{proof}

\begin{lemma}\label{lemma:solver-exists-q}
    \Cref{rule:solver-exists-q} is sound.
\end{lemma}
\begin{proof}
    The premise is $\sem{\Lambda}(\exists x \in X \st \Gamma * P \proves Q(x))$.
    By monotonicity, it is enough to show that $\Gamma * P \proves Q(x)$ for some $x \in X$ implies $\Gamma * P \proves \exists x \of X \st Q(x)$, which holds by $\exists$-introduction.
\end{proof}

\Cref{rule:solver-exists-q} is, in general, not invertible because it fixes the witness of the existential quantifier to be unique across all models of $P$. However, the rule is invertible when $P : \Precise$.

\begin{lemma}\label{lemma:lift-exists-q-precise}
    Let $P : \Precise$ be \aprecise assertion. Then
    \[
    P \proves (\exists x \of X \st Q(x)) \quad\iff\quad \exists x \of X \st (P \proves Q(x)) .
    \]
\end{lemma}
\begin{proof}
    By unfolding the definition of entailment and $\exists x \of X \st Q(x)$, we obtain:
    \begin{align*}
        &P \proves (\exists x \of X \st Q(x)) &\quad\iff\quad &\forall a \of \Model \st \raValid(a) \implies P(a) \implies \exists x \of X \st Q(x)(a) \\
        &\exists x \of X \st (P \proves Q(x)) &\quad\iff\quad &\exists x \of X \st \forall a \of \Model \st \raValid(a) \implies P(a) \implies Q(x)(a)
    \end{align*}
    Clearly the bottom one implies the top one. For the converse, we distinguish two cases. If $P$ has no valid models, the entailment is vacuously true. Otherwise $\minmod(P)$ is a valid resource, so we can instantiate the top formula at $\minmod(P)$ to obtain $\exists x \of X \st Q(x)(\minmod(P))$. Let $\bar{x}$ be the witness for the existential. We show that $\bar{x}$ is also a witness for the existential of the bottom formula.
    Fix a resource $a \of \Model$ such that $\raValid(a)$ and $P(a)$. Since $P$ is \precise, $a \raGeq \minmod(P)$ and $Q(\bar{x})(\minmod(P))$, so by upwards closure of assertions we obtain $Q(\bar{x})(a)$.
\end{proof}

\begin{lemma}\label{lemma:solver-and-q}
    \Cref{rule:solver-and-q} is sound.
\end{lemma}
\begin{proof}
    This is the same rule as \cref{rule:invertible-and-q}, so it is sound by \cref{lemma:invertible-and-q}.
\end{proof}

\begin{lemma}\label{lemma:solver-simplify-precise}
    \Cref{rule:solver-simplify-precise} is sound.
\end{lemma}
\begin{proof}
    The premise is $\sem{\Lambda}(\forall v \in \psupp(\prob) \st \Gamma * \asequal{\aexpr}{v} * P \proves Q)$.
    By monotonicity, it is enough to show that it implies
    \begin{eqexplain}
        \Gamma * \distAs{\aexpr}{\prob} * P
        \whichproves*
        \Gamma * \cond{\prob}{v}{\asequal{\aexpr}{v}} * P
        \bybb{c-unit-r}
        \whichproves
        \pure{\prob(\psupp(\prob)) = 1} * \cond{\prob}{v}{(\Gamma * P * \asequal{\aexpr}{v})}
        \by{$\pure{\cdot}$-introduction, \bbrule{c-frame}}
        \whichproves
        \cond{\prob}{v}{(\pure{v \in \psupp(\prob)} * \Gamma * P * \asequal{\aexpr}{v})}
        \bybb{c-pure}
        \whichproves
        \cond{\prob}{v}{(Q * \asequal{\aexpr}{v})}
        \bybb{c-cons}
        \whichproves
        Q * \cond{\prob}{v}{\asequal{\aexpr}{v}}
        \by{\cref{rule:c-precise-unframe}}
        \whichproves
        Q * \distAs{\aexpr}{\prob}
        \bybb{c-unit-r}
    \end{eqexplain}
    The premise of \bbrule{c-cons} holds for all $v$: by $\pure{\cdot}$-elimination we can assume $v \in \psupp(\prob)$, and then $\Gamma * P * \asequal{\aexpr}{v} \proves \asequal{\aexpr}{v} * \Gamma * \asequal{\aexpr}{v} * P \proves \asequal{\aexpr}{v} * Q$ by \cref{lemma:app:basic-facts}~(\ref{item:app:sure-dup}) and the premise.
    The side conditions of \cref{rule:c-precise-unframe} hold: $Q : \Precise$ by assumption, and $\asequal{\aexpr}{v} \proves \asequal{\aexpr}{v}$ for all $v$.
\end{proof}
 \section{Implementation and Evaluation}\label{sec:app:experiments}

\subsection{Storm encoding of the OTP}

We tested two way to encode the OTP in Storm.
The first option (``param'' in \cref{fig:otp-scale-out}) defines \p{m} distributed as $\Ber(p)$ where $p$ is an unspecified parameter of the model. The resulting model is a discrete-time Markov chain, and Storm computes probabilities on it as functions of $p$. After computing the probabilities of all the relevant events, an external Python script checks that $\probof{\vec{\p{c}} = b}[\vec{\p{m}} = a] = \probof{\vec{\p{c}} = b}$, for all $a, b \in \Bool^w$.
The second option (``nondet'' in \cref{fig:otp-scale-out}) defines a Markov decision process were \p{m} can be $0$ or $1$ nondeterministically. Then Storm computes the minimum and maximum probability for $\probof{\vec{\p{c}} = b}$, for all $b \in \Bool^w$. An external Python script checks that they are equal for all $b$.

Both requires to compute an exponential number of values to establish independency. For simplicity, we measured Storm times on a single execution because we didn't want to draw a precise comparison, but simply verify that an explicit independence operator is necessary to deal with independency.

The results for Storm can be computed using the separate Storm container. We did not include it in the main artifact to use the standard Storm image from Dockerhub. The Dockerfile for the Storm comparison only install a python3 package, so it is very lightweight on top of the base Storm image and can be rebuilt in less than a minute.

\subsection{Origin and Selection of the Benchmarks}
\label{sec:app:experiments:benchmarks-origin}

We take all examples from \citet[\S~5]{BartheHL20} except the ``Oblivious RAM'' because of lack of time to translate the entailment in an input for our tool.
We take the ``conditional independence'' benchmark from \citet{Li0H23} and not the ``weighted sampling'' algorithm because the tool does not support continuous distributions.
We take all unary benchmarks from \citet{DBLP:journals/pacmpl/BaoDF25} except ``Markov Blankets'' because of the difficulty in expressing the distributions in both the premise and conclusion (the tool does not support functions that outputs distributions, even when the arguments are meta-level variables only).
We take all the examples from \citet{DBLP:conf/csfw/KuraT26}, but we limit to a subset of the conclusions: they prove security for all possible sets of probes, we consider a (representative) subset because the number of possible probes grows exponentially.
We take the polynomial hash benchmarks to evaluate the tool outside the security applications. We do not claim an extensive evaluation on other applications. In fact, \thetool{} can only solve the polynomial hash benchmarks through the SMT encoding and not the SL solver, suggesting a limited applicability to domains other then security without the future changes proposed in \cref{sec:experiments:answers}.

\subsection{Description of the Benchmarks}
\label{sec:app:experiments:benchmarks-description}

Below we describe briefly the origin and meaning of each (group of) benchmarks.
For the rest of the section, we let $\flip \is \Ber(0.5)$.
All variants with suffix \benchmark{-wrong} are variations that does not hold, added to check that the solver does not prove them (incorrectly).

\paragraph*{OTP}

Benchmarks starting with \benchmark{otp}, namely \benchmark{otp}, \benchmark{otp-scale-up} and \benchmark{otp-symbolic}, encode some variant of the One-Time Pad from \cref{sec:key-ideas}.
\benchmark{otp} is the plain OTP in \cref{eq:key-ideas:otp-entailment}, \benchmark{otp-symbolic} is the variant with a symbolic size $n$ in \cref{eq:key-ideas:otp-symbolic}, and \benchmark{otp-scale-up} is again \cref{eq:key-ideas:otp-symbolic} but with $n = 32$.

\paragraph*{Private information retrieval}
Private information retrieval (PIR) is a protocol that allows a user to retrieve a value from a database without revealing the retrieved item. Its security in the context of probabilistic separation logics was discussed in \citet[\S~5.2]{BartheHL20}, where security was encoded in two different ways: as uniformity (\benchmark{pir-unif}) and as independence (\benchmark{pir-indep}).

We define the premise corresponding to execution of the program. $(\p{i0}, \p{i1}, \p{i2})$ are the three bits selecting which entry to retrieve, distributed according to some $\prob_I$, $(\p{q00}, \p{q01}, \p{q02})$ make up the query \p{q0} sent to the first database server, and similarly for \p{q1}. The first server answers \p{a0}, again split as $(\p{a00}, \p{a01}, \p{a02})$. In the code in \citet[Fig.~5]{BartheHL20}, the \code{if} statement for each index becomes a conditioning in the assertion below:
\begin{align*}
    P_{\mathrm{PIR}} \is &\distAs{(\p{i0}, \p{i1}, \p{i2})}{\prob_I} \\
    &* \cond{{\flip}}{v_0}{\sure{\p{q00} = v_0} * \sure{\p{q10} = v_0 \ \xor\ \p{i0}} * \sure{\p{a00} = \Cond{v_0}{\p{d0}}{\false}}} \\
    &* \cond{{\flip}}{v_1}{\sure{\p{q01} = v_1} * \sure{\p{q11} = v_1 \ \xor\ \p{i1}} * \sure{\p{a01} = \Cond{v_1}{\p{d1}}{\false}}} \\
    &* \cond{{\flip}}{v_2}{\sure{\p{q02} = v_2} * \sure{\p{q12} = v_2 \ \xor\ \p{i2}} * \sure{\p{a02} = \Cond{v_2}{\p{d2}}{\false}}}
\end{align*}
We do not include the results \p{r} because they are not relevant for security.

Then, \benchmark{pir-unif} is
\begin{align*}
    P_{\mathrm{PIR}}
    \proves &\bigl( \distAs{\p{q00}}{\flip} * \distAs{\p{q01}}{\flip} * \distAs{\p{q02}}{\flip} \bigr) \\
    &\land \bigl( \distAs{\p{q10}}{\flip} * \distAs{\p{q11}}{\flip} * \distAs{\p{q12}}{\flip} \bigr)
\end{align*}
and \benchmark{pir-indep} is
\begin{equation*}
    P_{\mathrm{PIR}}
    \proves
    \bigl( \distAs{(\p{i0}, \p{i1}, \p{i2})}{\mu_I} * \own{\p{q00}, \p{q01}, \p{q02}} \bigr)
    \land
    \bigl( \distAs{(\p{i0}, \p{i1}, \p{i2})}{\mu_I} * \own{\p{q10}, \p{q11}, \p{q12}} \bigr)
\end{equation*}

\paragraph*{Oblivious transfer}
Oblivious transfer (OT) is a protocol that allows a receiver to get a message from a sender holding two messages \p{m0} and \p{m1} so that the receiver does not learn anything about the other message, and the sender does not learn which message was sent.
Its security in the context of probabilistic separation logics was discussed in \citet[\S~5.3]{BartheHL20}, where security was again encoded as uniformity (\benchmark{ot-unif}) and as independence (\benchmark{ot-indep}).
We consider two variants of the uniformity, the base \benchmark{ot-unif} where messages are integers in $\Int_32$ and the symbolic \benchmark{ot-unif-symbolic} where messages are in $\Int_n$ for a symbolic size $n$.
We also consider 3 variants of \benchmark{ot-indep}: the full one, that the SL solver is not able to prove, a simplified one (\benchmark{ot-indep-inspired}) and the wrong \benchmark{ot-indep-wrong}.

Following the code in \citet[Fig.~6]{BartheHL20}, we use the convention that \p{xd} variables are $\p{x}_d$ and \p{x1d} are $\p{x}_{1-d}$. The \code{if} statements in the code are here represented in the sure assertions as equation between variables. Again we assume the secrets \p{m0}, \p{m1} and \p{c} to follow arbitrary distributions $\mu_0$, $\mu_1$ and $\mu_c$. The premise after execution the program becomes
\begin{align*}
    P_n \is{}&\distAs{\p{m0}}{\mu_0} * \distAs{\p{m1}}{\mu_1} * \distAs{\p{c}}{\mu_c} * \distAs{\p{d}}{\flip} * \distAs{\p{r0}}{\Unif(n)} * \distAs{\p{r1}}{\Unif(n)} \\
    &* \sure{\p{rd} = \Cond{\p{d}}{\p{r1}}{\p{r0}}} * \sure{\p{r1d} = \Cond{\p{d}}{\p{r0}}{\p{r1}}} * \sure{\p{e} = \p{c}\ \xor\ \p{d}} \\
    &* \sure{\p{f0} = (\p{m0} + \Cond{\p{e}}{\p{r1}}{\p{r0}}) \exprmod n} * \sure{\p{f1} = (\p{m1} + \Cond{\p{e}}{\p{r0}}{\p{r1}}) \exprmod n} \\
    &* \sure{\p{mc} = (\p{rd} + \Cond{\p{c}}{\p{f1}}{\p{f0}}) \exprmod n} * \sure{\p{m1c} = \Cond{\p{c}}{\p{m0}}{\p{m1}}} \\
    &* \sure{\p{f1c} = (\Cond{\p{c}}{\p{m1}}{\p{m0}} + \p{r1d}) \exprmod n}
\end{align*}

\benchmark{ot-unif} (with $n = 4$) and \benchmark{ot-unif-symbolic} (with $n$ symbolic) are
\begin{align*}
    P_n \proves \bigl( \distAs{\p{e}}{\flip} * \distAs{\p{r0}}{\Unif(n)} * \distAs{\p{r1}}{\Unif(n)} \bigr) \land \bigl( \distAs{\p{d}}{\flip} * \distAs{\p{rd}}{\Unif(n)} * \distAs{\p{f1c}}{\Unif(n)} \bigr)
\end{align*}

\benchmark{ot-indep} (with $n = 32$) is
\begin{align*}
    P'_{32} \proves
    &\bigl( \distAs{\p{c}}{\mu_c} * (\own{\p{r1}} \land \own{\p{r0}} \land \own{\p{e}}) \bigr) \\
    &\land \bigl( \own{\p{m1c}} * (\own{\p{d}} \land \own{\p{rd}} \land \own{\p{f0}} \land \own{\p{f1}}) \bigr)
\end{align*}

\benchmark{ot-indep-inspired} (with $n = 32$) is
\begin{align*}
    P'_{32} \proves
    &\bigl( \distAs{\p{c}}{\mu_c} * \own{\p{r1}} * \own{\p{r0}} * \own{\p{e}} \bigr) \\
    &\land \cond{{\mu_c}}{{v_c}}{\sure{\p{c} = v_c} * \own{\p{m1c}} * \own{\p{d}} * \own{\p{f0}} * \own{\p{f1}}}
\end{align*}

\benchmark{ot-indep-wrong} (with $n = 32$) is
\begin{align*}
    P_{32} \proves
    &\bigl( \distAs{\p{c}}{\mu_c} * \own{\p{r1}} * \own{\p{r0}} * \own{\p{e}} \bigr) \\
    &\land \cond{{\mu_c}}{{v_c}}{\sure{\p{c} = v_c} * \own{\Cond{\p{c}}{\p{m0}}{\p{m1}}} * \own{\p{d}} * \own{\p{rd}} * \own{\p{f0}} * \own{\p{f1}}}
\end{align*}

\paragraph*{Conditional independence}
Conditional independence is a small benchmark used in \citet[\S~4.2]{Li0H23} that requires conditioning. The goal is to show that two variables \p{x} and \p{y} are independent conditionally on \p{z}. The first variant \benchmark{cond-indep} is the same as \citet[\S~4.2]{Li0H23}, while the conclusion of \benchmark{cond-indep-wrong} is essentially asking for \p{x} and \p{y} to be \emph{unconditionally} independent.

Following the code in \citet[Eq. (\texttt{CondSamples})]{Li0H23}, we obtain the premise (parametric on $\mu_p$ and $\mu_q$)
\begin{align*}
    P \is \;&\distAs{\p{z}}{\flip} * \distAs{\p{x1}}{\mu_p} * \distAs{\p{y1}}{\mu_p} * \distAs{\p{x2}}{\mu_q} * \distAs{\p{y2}}{\mu_q} \\
    &* \sure{\p{x} = \Cond{\p{z}}{\p{x1}}{\p{x2}}} * \sure{\p{y} = \Cond{\p{z}}{\p{y1}}{\p{y2}}}
\end{align*}

For $\mu_p = \Unif(10)$ and $\mu_q = \Unif(20)$, \benchmark{cond-indep} is
\begin{align*}
    P \proves \cond{\flip}{b}{\sure{\p{z} = b} * \own{\p{x}} * \own{\p{y}}}
\end{align*}

For $\mu_p = \Unif(2)$ and $\mu_q = \Unif(3)$, \benchmark{cond-indep-wrong} is
\begin{align*}
    P \proves \exists \mu \st \cond{\flip}{b}{\sure{\p{z} = b} * \distAs{(\p{x}, \p{y})}{\mu}}
\end{align*}

\paragraph*{Polynomial hash}
Polynomial hash function (polyhash) with random coefficient~\citep{DBLP:journals/jcss/CarterW79,DBLP:journals/jcss/WegmanC81} are a common hash function schema.

\benchmark{polyhash-unif-s} (with $p = 3$, and $\p{x} \in \{0, 1\}$ universally quantified) and \benchmark{polyhash-unif} (with $p = 19$ and universally quantified $\p{x} \in \Int_{16}$) are
\begin{align*}
    \distAs{\p{a0}}{\Unif(p)} * \distAs{\p{a1}}{\Unif(p)} * \distAs{\p{a2}}{\Unif(p)} * \sure{\p{hx} = (\p{a0} + \p{a1} \cdot \p{x} + \p{a2} \cdot \p{x} \cdot \p{x}) \exprmod p}
    \;\;\proves\;\; \distAs{\p{hx}}{\Unif(p)}
\end{align*}

\benchmark{polyhash-indep-s} (with $p = 3$, and $\p{x}, \p{y} \in \Int_2$ sampled uniformly) is
\begin{align*}
    &\distAs{\p{a0}\at{1}}{\Unif(3)} * \distAs{\p{a1}\at{1}}{\Unif(3)} * \distAs{\p{a2}\at{1}}{\Unif(3)} * \distAs{\p{x}\at{1}}{\Unif(2)} * \distAs{\p{y}\at{1}}{\Unif(2)} \\
    &* \sure{(\p{hx} = (\p{a0} + \p{a1} \cdot \p{x} + \p{a2} \cdot \p{x} \cdot \p{x}) \exprmod 3)\at{1}} * \sure{(\p{hy} = (\p{a0} + \p{a1} \cdot \p{y} + \p{a2} \cdot \p{y} \cdot \p{y}) \exprmod 3)\at{1}} \\
    &\quad \proves \distAs{\p{hx}\at{1}}{\Unif(3)} * \distAs{\p{hy}\at{1}}{\Unif(3)}
\end{align*}

\paragraph*{Von Neumann}
The two benchmarks starting with \benchmark{von-neumann} encode two variants of the Von Neumann tricks described in \cref{sec:key-ideas:sl+smt}. More precisely, we follow the description in \citet[\S~5.5]{DBLP:journals/pacmpl/BaoDF25} and surround them with a context that is produced by a rejection sampling-style code: the two coins are flipped until the result is different.

Let $P_i \is \exists \mu \st \cond{\mu}{l}{\sure{\p{len} = l \land l \le \p{i}}}$
and
$P_i' \is \exists \mu' \st \cond{\mu'}{l'}{\sure{\p{len} = l' \land l' \le \p{i}} * \distAs{\p{coin1}}{\flip}}$.

\benchmark{von-neumann} is
\begin{align*}
    &\sure{\p{coin1} \neq \p{coin2}} * \bigl( \distAs{\p{coin1}}{\Ber(p)} \land \distAs{\p{coin2}}{\Ber(p)} \bigr) * P_i \proves P_i'
\end{align*}

\benchmark{von-neumann-obiwan} has the same premise but conclusion off by one:
\[
\Exists \mu' \st \cond{\mu'}{l'}{\sure{\p{len} + 1 = l' \land l' \le \p{i} + 1} * \distAs{\p{coin1}}{\flip}} .
\]

\paragraph*{Multiparty sum}
Multiparty sum (mps) is a protocol where multiple parties want to compute the sum of their secrets without revealing them. It was discussed in both \citet[\S~5.4]{BartheHL20} and \citet[\S~5.4]{DBLP:journals/pacmpl/BaoDF25}. The former encodes once again security as both uniformity and independence, however we only consider independence (\benchmark{mps-psl}) for brevity. The latter encodes security as a stronger conditional independence (\benchmark{mps-bluebell}).

Given three arbitrary input distribution $\mu_1, \mu_2, \mu_3$ for the secrets \p{x1}, \p{x2} and \p{x3}, we follow the code in \citet[Fig.~7]{BartheHL20} (that is the same as \citet[Fig.~19]{DBLP:journals/corr/abs-2402-18708}) and obtain the premise
\begin{align*}
    P \is{}&\bigl( \distAs{\p{x1}}{\mu_1} \land \distAs{\p{x2}}{\mu_2} \land \distAs{\p{x3}}{\mu_3} \bigr) \\
    &* \distAs{\p{r11}}{\Unif(n)} * \distAs{\p{r12}}{\Unif(n)} * \sure{\p{r13} = (\p{x1} - \p{r11} - \p{r12}) \exprmod n} \\
    &* \distAs{\p{r21}}{\Unif(n)} * \distAs{\p{r22}}{\Unif(n)} * \sure{\p{r23} = (\p{x2} - \p{r21} - \p{r22}) \exprmod n} \\
    &* \distAs{\p{r31}}{\Unif(n)} * \distAs{\p{r32}}{\Unif(n)} * \sure{\p{r33} = (\p{x3} - \p{r31} - \p{r32}) \exprmod n} \\
    &* \sure{\p{s1} = (\p{r11} + \p{r21} + \p{r31}) \exprmod n} \\
    &* \sure{\p{s2} = (\p{r12} + \p{r22} + \p{r32}) \exprmod n} \\
    &* \sure{\p{s3} = (\p{r13} + \p{r23} + \p{r33}) \exprmod n}
\end{align*}

\benchmark{mps-psl} is~\citep[\S~5.4.2]{BartheHL20}
\begin{align*}
    P \proves&\bigl( \own{\p{x2}} * \own{\p{r22}} * \own{\p{r23}} \bigr) \land \bigl( \own{\p{x3}} * \own{\p{r32}} * \own{\p{r33}} \bigr) \\
    &\quad \land \bigl( \own{\p{x1}} * \own{\p{r11}} * \own{\p{r13}} \bigr) \land \bigl( \own{\p{x3}} * \own{\p{r31}} * \own{\p{r33}} \bigr) \\
    &\quad \land \bigl( \own{\p{x1}} * \own{\p{r11}} * \own{\p{r12}} \bigr) \land \bigl( \own{\p{x2}} * \own{\p{r21}} * \own{\p{r22}} \bigr)
\end{align*}

Let
\begin{align*}
    S \is\;
    &* \distAs{\p{r11}}{\Unif(n)} * \distAs{\p{r12}}{\Unif(n)} \\
    &* \distAs{\p{r21}}{\Unif(n)} * \distAs{\p{r22}}{\Unif(n)} \\
    &* \distAs{\p{r31}}{\Unif(n)} * \distAs{\p{r32}}{\Unif(n)} \\
    &* \sure{\p{s1} = (\p{r11} + \p{r21} + \p{r31}) \exprmod n} \\
    &* \sure{\p{s2} = (\p{r12} + \p{r22} + \p{r32}) \exprmod n} \\
    &* \sure{\p{s3} = (\p{r13} + \p{r23} + \p{r33}) \exprmod n}
\end{align*}

\benchmark{mps-bluebell} asks that, if we condition (if we know) one secret \p{x1} and the sum \p{x2 + x3} of the other two, the two remaining secrets are still independent from anything else that we know.
\begin{align*}
    P \quad \proves \exists \mu_{123} \st \cond{{\mu_{123}}}{{v_{123}}}{\sure{\p{x1} = \pi_1(v_{123})} * \sure{(\p{x2} + \p{x3}) \exprmod n = \pi_2(v_{123})} * \own{\p{x2}, \p{x3}} * S}
\end{align*}
\benchmark{mps-bluebell-g} is the variant where the conditioning is already performed, and \cref{rule:c-cons} has already been applied. This yields the universally quantified $v_{123}$ and the universally quantified distributions $\mu_2, \mu_3$ for \p{x2}, \p{x3} inside the conditioning. Let $P'$ be $P$ without its first line.
\begin{align*}
    &\sure{\p{x1} = \pi_1(v_{123})} * \sure{(\p{x2} + \p{x3}) \exprmod n = \pi_2(v_{123})} * \bigl( \distAs{\p{x2}}{\mu_2} \land \distAs{\p{x3}}{\mu_3} \bigr) * P' \\
    &\quad \proves
    \own{\p{x2}, \p{x3}} * \sure{\p{x1} = \pi_1(v_{123})} * \sure{(\p{x2} + \p{x3}) \exprmod n = \pi_2(v_{123})} * S
\end{align*}

\benchmark{mps-bluebell-wrong} asks that the distributions of \p{x1} and $\p{x2 + x3} \exprmod n$ are independent, which may not be the case, and therefore it is invalid.
\begin{align*}
    P \proves \exists \mu_1 \st \Exists \mu_{23} \st \cond{{\mu_1}}{{v_1}}{\sure{\p{x1} = v_1} * \cond{{\mu_{23}}}{{v_{23}}}{\sure{(\p{x2} + \p{x3}) \exprmod n = v_{23}} * \own{\p{x2}, \p{x3}} * S}}
\end{align*}

\paragraph*{Masking examples}

All the \benchmark{gate} benchmarks except the \benchmark{trichina-gate} come from \citet{DBLP:conf/csfw/KuraT26}. We transcribe the entailments that they prove, instantiated for some choices of the output probes. For \benchmark{isw-gate} and \benchmark{isw-gate-bool}, we take 8 random possible choices of probes. We remark that the solver is able to prove 6 of them for \benchmark{isw-gate}, and only fails on the last two. This confirms that different choice of samples for this gate produce different probabilistic reasoning. For \benchmark{marn-gate} and \benchmark{refresh-gate} we only sample 2 because they are much more symmetric.

The trichina AND gate was introduced in~\citep{DBLP:journals/iacr/Trichina03}. We encode its security as independence in the same way that \citet{DBLP:conf/csfw/KuraT26} do for other masking gates. Since the Trichina gate is only secure against a single probe, the number of combinations is much smaller and we prove the independence for every possible probe.

\benchmark{trichina-gate}, with $\mu$ a universally quantified distribution on pairs of booleans, is
\begin{align*}
    &\distAs{(\p{a}, \p{b})}{\mu} * \distAs{\p{a1}}{\flip} * \distAs{\p{b1}}{\flip} * \sure{\p{a2} = \p{a}\ \xor\ \p{a1}} * \sure{\p{b2} = \p{b}\ \xor\ \p{b1}} \\
    &* \distAs{\p{r}}{\flip} * \sure{\p{c1} = \p{r}} \\
    &* \sure{\p{t1} = \p{r}\ \xor\ (\p{a1} \land \p{b1})} * \sure{\p{t2} = \p{t1}\ \xor\ (\p{a1} \land \p{b2})} * \sure{\p{t3} = \p{t2}\ \xor\ (\p{a2} \land \p{b1})} \\
    &* \sure{\p{c2} = \p{t3}\ \xor\ (\p{a2} \land \p{b2})} \\
    &\quad \proves \sure{\p{a} \land \p{b} = \p{c1}\ \xor\ \p{c2}} \land \LAnd_{\p{y} \in Y} \bigl( \own{\p{a}, \p{b}} * \own{\p{y}} \bigr)
\end{align*}
where $Y = \{\p{a1}, \p{a2}, \p{b1}, \p{b2}, \p{r}, \p{t1}, \p{t2}, \p{t3}, \p{c1}, \p{c2}, \p{a1} \land \p{b1}, \p{a1} \land \p{b2}, \p{a2} \land \p{b1}, \p{a2} \land \p{b2}\}$.


\begin{thebibliography}{40}



\ifx \showCODEN    \undefined \def \showCODEN     #1{\unskip}     \fi
\ifx \showISBNx    \undefined \def \showISBNx     #1{\unskip}     \fi
\ifx \showISBNxiii \undefined \def \showISBNxiii  #1{\unskip}     \fi
\ifx \showISSN     \undefined \def \showISSN      #1{\unskip}     \fi
\ifx \showLCCN     \undefined \def \showLCCN      #1{\unskip}     \fi
\ifx \shownote     \undefined \def \shownote      #1{#1}          \fi
\ifx \showarticletitle \undefined \def \showarticletitle #1{#1}   \fi
\ifx \showURL      \undefined \def \showURL       {\relax}        \fi
\providecommand\bibfield[2]{#2}
\providecommand\bibinfo[2]{#2}
\providecommand\natexlab[1]{#1}
\providecommand\showeprint[2][]{arXiv:#2}
\makeatletter
\@ifundefined{NAT@parse@date}{}{\let\NAT@parse@date@orig\NAT@parse@date}
\@ifundefined{NAT@parse@date}{}{\def\NAT@parse@date#1#2#3#4#5#6@@{\NAT@parse@date@orig#1#2#3#4#5#6@@\def\NAT@tempyear{0000}\def\NAT@tempexlab{{?}}\ifx\NAT@year\NAT@tempyear\ifx\NAT@exlab\NAT@tempexlab\def\NAT@date{[n.\,d.]}\else\edef\NAT@date{[n.\,d.]\NAT@exlab}\fi\fi}}
\makeatother

\bibitem[Aguirre et~al\mbox{.}(2024)]{Eris}
\bibfield{author}{\bibinfo{person}{Alejandro Aguirre},
  \bibinfo{person}{Philipp~G. Haselwarter}, \bibinfo{person}{Markus de
  Medeiros}, \bibinfo{person}{Kwing~Hei Li}, \bibinfo{person}{Simon~Oddershede
  Gregersen}, \bibinfo{person}{Joseph Tassarotti}, {and} \bibinfo{person}{Lars
  Birkedal}.} \bibinfo{year}{2024}\natexlab{}.
\newblock \showarticletitle{Error Credits: Resourceful Reasoning about Error
  Bounds for Higher-Order Probabilistic Programs}.
\newblock \bibinfo{journal}{\emph{Proc. {ACM} Program. Lang.}}
  \bibinfo{volume}{8}, \bibinfo{number}{{ICFP}} (\bibinfo{year}{2024}),
  \bibinfo{pages}{284--316}.
\newblock
\href{https://doi.org/10.1145/3674635}{doi:\nolinkurl{10.1145/3674635}}


\bibitem[Andreoli(1992)]{DBLP:journals/logcom/Andreoli92}
\bibfield{author}{\bibinfo{person}{Jean{-}Marc Andreoli}.}
  \bibinfo{year}{1992}\natexlab{}.
\newblock \showarticletitle{Logic Programming with Focusing Proofs in Linear
  Logic}.
\newblock \bibinfo{journal}{\emph{J. Log. Comput.}} \bibinfo{volume}{2},
  \bibinfo{number}{3} (\bibinfo{year}{1992}), \bibinfo{pages}{297--347}.
\newblock
\href{https://doi.org/10.1093/LOGCOM/2.3.297}{doi:\nolinkurl{10.1093/LOGCOM/2.3.297}}


\bibitem[Ascari and D'Osualdo(2026)]{Ascari_Solver_for_Bluebell_2026}
\bibfield{author}{\bibinfo{person}{Flavio Ascari} {and}
  \bibinfo{person}{Emanuele D'Osualdo}.} \bibinfo{year}{2026}\natexlab{}.
\newblock \bibinfo{booktitle}{\emph{{Solver for Bluebell Bunches}}}.
\newblock
\urldef\tempurl \url{https://github.com/flavio-a/sbb}
\showURL{\tempurl}


\bibitem[Bao et~al\mbox{.}(2021)]{BaoDH021}
\bibfield{author}{\bibinfo{person}{Jialu Bao}, \bibinfo{person}{Simon
  Docherty}, \bibinfo{person}{Justin Hsu}, {and} \bibinfo{person}{Alexandra
  Silva}.} \bibinfo{year}{2021}\natexlab{}.
\newblock \showarticletitle{A Bunched Logic for Conditional Independence}. In
  \bibinfo{booktitle}{\emph{36th Annual {ACM/IEEE} Symposium on Logic in
  Computer Science, {LICS} 2021, Rome, Italy, June 29 - July 2, 2021}}.
  \bibinfo{publisher}{{IEEE}}, \bibinfo{pages}{1--14}.
\newblock
\href{https://doi.org/10.1109/LICS52264.2021.9470712}{doi:\nolinkurl{10.1109/LICS52264.2021.9470712}}


\bibitem[Bao et~al\mbox{.}(2024)]{DBLP:journals/corr/abs-2402-18708}
\bibfield{author}{\bibinfo{person}{Jialu Bao}, \bibinfo{person}{Emanuele
  D'Osualdo}, {and} \bibinfo{person}{Azadeh Farzan}.}
  \bibinfo{year}{2024}\natexlab{}.
\newblock \showarticletitle{Bluebell: An Alliance of Relational Lifting and
  Independence For Probabilistic Reasoning}.
\newblock \bibinfo{journal}{\emph{CoRR}}  \bibinfo{volume}{abs/2402.18708}
  (\bibinfo{year}{2024}).
\newblock
\showeprint[arXiv]{2402.18708}
\href{https://doi.org/10.48550/ARXIV.2402.18708}{doi:\nolinkurl{10.48550/ARXIV.2402.18708}}


\bibitem[Bao et~al\mbox{.}(2025)]{DBLP:journals/pacmpl/BaoDF25}
\bibfield{author}{\bibinfo{person}{Jialu Bao}, \bibinfo{person}{Emanuele
  D'Osualdo}, {and} \bibinfo{person}{Azadeh Farzan}.}
  \bibinfo{year}{2025}\natexlab{}.
\newblock \showarticletitle{Bluebell: An Alliance of Relational Lifting and
  Independence for Probabilistic Reasoning}.
\newblock \bibinfo{journal}{\emph{Proc. {ACM} Program. Lang.}}
  \bibinfo{volume}{9}, \bibinfo{number}{{POPL}} (\bibinfo{year}{2025}),
  \bibinfo{pages}{1719--1749}.
\newblock
\href{https://doi.org/10.1145/3704894}{doi:\nolinkurl{10.1145/3704894}}


\bibitem[Barthe et~al\mbox{.}(2018)]{Ellora}
\bibfield{author}{\bibinfo{person}{Gilles Barthe}, \bibinfo{person}{Thomas
  Espitau}, \bibinfo{person}{Marco Gaboardi}, \bibinfo{person}{Benjamin
  Gr{\'{e}}goire}, \bibinfo{person}{Justin Hsu}, {and}
  \bibinfo{person}{Pierre{-}Yves Strub}.} \bibinfo{year}{2018}\natexlab{}.
\newblock \showarticletitle{An Assertion-Based Program Logic for Probabilistic
  Programs}. In \bibinfo{booktitle}{\emph{Programming Languages and Systems -
  27th European Symposium on Programming, {ESOP} 2018, Held as Part of the
  European Joint Conferences on Theory and Practice of Software, {ETAPS} 2018,
  Thessaloniki, Greece, April 14-20, 2018, Proceedings}}
  \emph{(\bibinfo{series}{Lecture Notes in Computer Science},
  Vol.~\bibinfo{volume}{10801})}, \bibfield{editor}{\bibinfo{person}{Amal
  Ahmed}} (Ed.). \bibinfo{publisher}{Springer}, \bibinfo{pages}{117--144}.
\newblock
\href{https://doi.org/10.1007/978-3-319-89884-1\_5}{doi:\nolinkurl{10.1007/978-3-319-89884-1\_5}}


\bibitem[Barthe et~al\mbox{.}(2020)]{BartheHL20}
\bibfield{author}{\bibinfo{person}{Gilles Barthe}, \bibinfo{person}{Justin
  Hsu}, {and} \bibinfo{person}{Kevin Liao}.} \bibinfo{year}{2020}\natexlab{}.
\newblock \showarticletitle{A probabilistic separation logic}.
\newblock \bibinfo{journal}{\emph{Proc. {ACM} Program. Lang.}}
  \bibinfo{volume}{4}, \bibinfo{number}{{POPL}} (\bibinfo{year}{2020}),
  \bibinfo{pages}{55:1--55:30}.
\newblock
\href{https://doi.org/10.1145/3371123}{doi:\nolinkurl{10.1145/3371123}}


\bibitem[Berdine et~al\mbox{.}(2005)]{DBLP:conf/aplas/BerdineCO05}
\bibfield{author}{\bibinfo{person}{Josh Berdine}, \bibinfo{person}{Cristiano
  Calcagno}, {and} \bibinfo{person}{Peter~W. O'Hearn}.}
  \bibinfo{year}{2005}\natexlab{}.
\newblock \showarticletitle{Symbolic Execution with Separation Logic}. In
  \bibinfo{booktitle}{\emph{Programming Languages and Systems, Third Asian
  Symposium, {APLAS} 2005, Tsukuba, Japan, November 2-5, 2005, Proceedings}}
  \emph{(\bibinfo{series}{Lecture Notes in Computer Science},
  Vol.~\bibinfo{volume}{3780})}, \bibfield{editor}{\bibinfo{person}{Kwangkeun
  Yi}} (Ed.). \bibinfo{publisher}{Springer}, \bibinfo{pages}{52--68}.
\newblock
\href{https://doi.org/10.1007/11575467\_5}{doi:\nolinkurl{10.1007/11575467\_5}}


\bibitem[Berdine et~al\mbox{.}(2006)]{DBLP:conf/fmco/BerdineCO06}
\bibfield{author}{\bibinfo{person}{Josh Berdine}, \bibinfo{person}{Cristiano
  Calcagno}, {and} \bibinfo{person}{Peter~W. O'Hearn}.}
  \bibinfo{year}{2006}\natexlab{}.
\newblock \showarticletitle{Smallfoot: Modular Automatic Assertion Checking
  with Separation Logic}. In \bibinfo{booktitle}{\emph{Formal Methods for
  Components and Objects - 4th International Symposium, {FMCO} 2005, Amsterdam,
  The Netherlands, November 2005, Revised Lectures}}
  \emph{(\bibinfo{series}{Lecture Notes in Computer Science},
  Vol.~\bibinfo{volume}{4111})}, \bibfield{editor}{\bibinfo{person}{Frank~S.
  de~Boer}, \bibinfo{person}{Marcello~M. Bonsangue}, \bibinfo{person}{Susanne
  Graf}, {and} \bibinfo{person}{Willem-Paul de~Roever}} (Eds.).
  \bibinfo{publisher}{Springer}, \bibinfo{pages}{115--137}.
\newblock
\href{https://doi.org/10.1007/11804192_6}{doi:\nolinkurl{10.1007/11804192_6}}


\bibitem[Calcagno et~al\mbox{.}(2009)]{DBLP:conf/popl/CalcagnoDOY09}
\bibfield{author}{\bibinfo{person}{Cristiano Calcagno}, \bibinfo{person}{Dino
  Distefano}, \bibinfo{person}{Peter~W. O'Hearn}, {and}
  \bibinfo{person}{Hongseok Yang}.} \bibinfo{year}{2009}\natexlab{}.
\newblock \showarticletitle{Compositional shape analysis by means of
  bi-abduction}. In \bibinfo{booktitle}{\emph{Proceedings of the 36th {ACM}
  {SIGPLAN-SIGACT} Symposium on Principles of Programming Languages, {POPL}
  2009, Savannah, GA, USA, January 21-23, 2009}},
  \bibfield{editor}{\bibinfo{person}{Zhong Shao} {and}
  \bibinfo{person}{Benjamin~C. Pierce}} (Eds.). \bibinfo{publisher}{{ACM}},
  \bibinfo{pages}{289--300}.
\newblock
\href{https://doi.org/10.1145/1480881.1480917}{doi:\nolinkurl{10.1145/1480881.1480917}}


\bibitem[Carter and Wegman(1979)]{DBLP:journals/jcss/CarterW79}
\bibfield{author}{\bibinfo{person}{Larry Carter} {and} \bibinfo{person}{Mark~N.
  Wegman}.} \bibinfo{year}{1979}\natexlab{}.
\newblock \showarticletitle{Universal Classes of Hash Functions}.
\newblock \bibinfo{journal}{\emph{J. Comput. Syst. Sci.}} \bibinfo{volume}{18},
  \bibinfo{number}{2} (\bibinfo{year}{1979}), \bibinfo{pages}{143--154}.
\newblock
\href{https://doi.org/10.1016/0022-0000(79)90044-8}{doi:\nolinkurl{10.1016/0022-0000(79)90044-8}}


\bibitem[{Dal Lago} et~al\mbox{.}(2024)]{DBLP:conf/csfw/LagoDK24}
\bibfield{author}{\bibinfo{person}{Ugo {Dal Lago}}, \bibinfo{person}{Davide
  Davoli}, {and} \bibinfo{person}{Bruce~M. Kapron}.}
  \bibinfo{year}{2024}\natexlab{}.
\newblock \showarticletitle{On Separation Logic, Computational Independence,
  and Pseudorandomness}. In \bibinfo{booktitle}{\emph{37th {IEEE} Computer
  Security Foundations Symposium, {CSF} 2024, Enschede, Netherlands, July 8-12,
  2024}}. \bibinfo{publisher}{{IEEE}}, \bibinfo{pages}{80--95}.
\newblock
\href{https://doi.org/10.1109/CSF61375.2024.00040}{doi:\nolinkurl{10.1109/CSF61375.2024.00040}}


\bibitem[de~Moura and Bj{\o}rner(2008)]{DBLP:conf/tacas/MouraB08}
\bibfield{author}{\bibinfo{person}{Leonardo~Mendon{\c{c}}a de Moura} {and}
  \bibinfo{person}{Nikolaj~S. Bj{\o}rner}.} \bibinfo{year}{2008}\natexlab{}.
\newblock \showarticletitle{{Z3:} An Efficient {SMT} Solver}. In
  \bibinfo{booktitle}{\emph{Tools and Algorithms for the Construction and
  Analysis of Systems, 14th International Conference, {TACAS} 2008, Held as
  Part of the Joint European Conferences on Theory and Practice of Software,
  {ETAPS} 2008, Budapest, Hungary, March 29-April 6, 2008. Proceedings}}
  \emph{(\bibinfo{series}{Lecture Notes in Computer Science},
  Vol.~\bibinfo{volume}{4963})}, \bibfield{editor}{\bibinfo{person}{C.~R.
  Ramakrishnan} {and} \bibinfo{person}{Jakob Rehof}} (Eds.).
  \bibinfo{publisher}{Springer}, \bibinfo{pages}{337--340}.
\newblock
\href{https://doi.org/10.1007/978-3-540-78800-3\_24}{doi:\nolinkurl{10.1007/978-3-540-78800-3\_24}}


\bibitem[Galatos et~al\mbox{.}(2026)]{galatos_et_al:LIPIcs.LICS.2026.46}
\bibfield{author}{\bibinfo{person}{Nikolaos Galatos}, \bibinfo{person}{Peter
  Jipsen}, \bibinfo{person}{S{\o}ren~Brinck Knudstorp}, {and}
  \bibinfo{person}{Revantha Ramanayake}.} \bibinfo{year}{2026}\natexlab{}.
\newblock \showarticletitle{{The Logic of Bunched Implications Is
  Undecidable}}. In \bibinfo{booktitle}{\emph{41st Annual Symposium on Logic in
  Computer Science (LICS 2026)}} \emph{(\bibinfo{series}{Leibniz International
  Proceedings in Informatics (LIPIcs)}, Vol.~\bibinfo{volume}{380})},
  \bibfield{editor}{\bibinfo{person}{Claudia Faggian} {and}
  \bibinfo{person}{Joost-Pieter Katoen}} (Eds.). \bibinfo{publisher}{Schloss
  Dagstuhl -- Leibniz-Zentrum f{\"u}r Informatik}, \bibinfo{address}{Dagstuhl,
  Germany}, \bibinfo{pages}{46:1--46:23}.
\newblock
\showISBNx{978-3-95977-434-5}
\showISSN{1868-8969}
\href{https://doi.org/10.4230/LIPIcs.LICS.2026.46}{doi:\nolinkurl{10.4230/LIPIcs.LICS.2026.46}}


\bibitem[Haselwarter et~al\mbox{.}(2024)]{Tachis}
\bibfield{author}{\bibinfo{person}{Philipp~G. Haselwarter},
  \bibinfo{person}{Kwing~Hei Li}, \bibinfo{person}{Markus de Medeiros},
  \bibinfo{person}{Simon~Oddershede Gregersen}, \bibinfo{person}{Alejandro
  Aguirre}, \bibinfo{person}{Joseph Tassarotti}, {and} \bibinfo{person}{Lars
  Birkedal}.} \bibinfo{year}{2024}\natexlab{}.
\newblock \showarticletitle{Tachis: Higher-Order Separation Logic with Credits
  for Expected Costs}.
\newblock \bibinfo{journal}{\emph{Proc. {ACM} Program. Lang.}}
  \bibinfo{volume}{8}, \bibinfo{number}{{OOPSLA2}} (\bibinfo{year}{2024}),
  \bibinfo{pages}{1189--1218}.
\newblock
\href{https://doi.org/10.1145/3689753}{doi:\nolinkurl{10.1145/3689753}}


\bibitem[Hensel et~al\mbox{.}(2022)]{HJKQV22}
\bibfield{author}{\bibinfo{person}{Christian Hensel},
  \bibinfo{person}{Sebastian Junges}, \bibinfo{person}{Joost{-}Pieter Katoen},
  \bibinfo{person}{Tim Quatmann}, {and} \bibinfo{person}{Matthias Volk}.}
  \bibinfo{year}{2022}\natexlab{}.
\newblock \showarticletitle{The probabilistic model checker {S}torm}.
\newblock \bibinfo{journal}{\emph{Int. J. Softw. Tools Technol. Transf.}}
  \bibinfo{volume}{24}, \bibinfo{number}{4} (\bibinfo{year}{2022}),
  \bibinfo{pages}{589--610}.
\newblock
\href{https://doi.org/10.1007/s10009-021-00633-z}{doi:\nolinkurl{10.1007/s10009-021-00633-z}}


\bibitem[Holtzen et~al\mbox{.}(2020)]{DBLP:journals/pacmpl/HoltzenBM20}
\bibfield{author}{\bibinfo{person}{Steven Holtzen}, \bibinfo{person}{Guy~Van
  den Broeck}, {and} \bibinfo{person}{Todd~D. Millstein}.}
  \bibinfo{year}{2020}\natexlab{}.
\newblock \showarticletitle{Scaling exact inference for discrete probabilistic
  programs}.
\newblock \bibinfo{journal}{\emph{Proc. {ACM} Program. Lang.}}
  \bibinfo{volume}{4}, \bibinfo{number}{{OOPSLA}} (\bibinfo{year}{2020}),
  \bibinfo{pages}{140:1--140:31}.
\newblock
\href{https://doi.org/10.1145/3428208}{doi:\nolinkurl{10.1145/3428208}}


\bibitem[Ishai et~al\mbox{.}(2003)]{DBLP:conf/crypto/IshaiSW03}
\bibfield{author}{\bibinfo{person}{Yuval Ishai}, \bibinfo{person}{Amit Sahai},
  {and} \bibinfo{person}{David~A. Wagner}.} \bibinfo{year}{2003}\natexlab{}.
\newblock \showarticletitle{Private Circuits: Securing Hardware against Probing
  Attacks}. In \bibinfo{booktitle}{\emph{Advances in Cryptology - {CRYPTO}
  2003, 23rd Annual International Cryptology Conference, Santa Barbara,
  California, USA, August 17-21, 2003, Proceedings}}
  \emph{(\bibinfo{series}{Lecture Notes in Computer Science},
  Vol.~\bibinfo{volume}{2729})}, \bibfield{editor}{\bibinfo{person}{Dan Boneh}}
  (Ed.). \bibinfo{publisher}{Springer}, \bibinfo{pages}{463--481}.
\newblock
\href{https://doi.org/10.1007/978-3-540-45146-4\_27}{doi:\nolinkurl{10.1007/978-3-540-45146-4\_27}}


\bibitem[Kaminski et~al\mbox{.}(2018)]{KaminskiKMO18}
\bibfield{author}{\bibinfo{person}{Benjamin~Lucien Kaminski},
  \bibinfo{person}{Joost{-}Pieter Katoen}, \bibinfo{person}{Christoph Matheja},
  {and} \bibinfo{person}{Federico Olmedo}.} \bibinfo{year}{2018}\natexlab{}.
\newblock \showarticletitle{Weakest Precondition Reasoning for Expected
  Runtimes of Randomized Algorithms}.
\newblock \bibinfo{journal}{\emph{J. {ACM}}} \bibinfo{volume}{65},
  \bibinfo{number}{5} (\bibinfo{year}{2018}), \bibinfo{pages}{30:1--30:68}.
\newblock
\href{https://doi.org/10.1145/3208102}{doi:\nolinkurl{10.1145/3208102}}


\bibitem[Kozen(1985)]{Kozen85}
\bibfield{author}{\bibinfo{person}{Dexter Kozen}.}
  \bibinfo{year}{1985}\natexlab{}.
\newblock \showarticletitle{A Probabilistic {PDL}}.
\newblock \bibinfo{journal}{\emph{J. Comput. Syst. Sci.}} \bibinfo{volume}{30},
  \bibinfo{number}{2} (\bibinfo{year}{1985}), \bibinfo{pages}{162--178}.
\newblock
\href{https://doi.org/10.1016/0022-0000(85)90012-1}{doi:\nolinkurl{10.1016/0022-0000(85)90012-1}}


\bibitem[Krebbers et~al\mbox{.}(2018)]{DBLP:journals/pacmpl/KrebbersJ0TKTCD18}
\bibfield{author}{\bibinfo{person}{Robbert Krebbers},
  \bibinfo{person}{Jacques{-}Henri Jourdan}, \bibinfo{person}{Ralf Jung},
  \bibinfo{person}{Joseph Tassarotti}, \bibinfo{person}{Jan{-}Oliver Kaiser},
  \bibinfo{person}{Amin Timany}, \bibinfo{person}{Arthur Chargu{\'{e}}raud},
  {and} \bibinfo{person}{Derek Dreyer}.} \bibinfo{year}{2018}\natexlab{}.
\newblock \showarticletitle{MoSeL: a general, extensible modal framework for
  interactive proofs in separation logic}.
\newblock \bibinfo{journal}{\emph{Proc. {ACM} Program. Lang.}}
  \bibinfo{volume}{2}, \bibinfo{number}{{ICFP}} (\bibinfo{year}{2018}),
  \bibinfo{pages}{77:1--77:30}.
\newblock
\href{https://doi.org/10.1145/3236772}{doi:\nolinkurl{10.1145/3236772}}


\bibitem[Kura and Takashima(2026)]{DBLP:conf/csfw/KuraT26}
\bibfield{author}{\bibinfo{person}{Satoshi Kura} {and}
  \bibinfo{person}{Katsuyuki Takashima}.} \bibinfo{year}{2026}\natexlab{}.
\newblock \showarticletitle{Formal Verification of Probing Security via
  Conditional Independence}. In \bibinfo{booktitle}{\emph{39th {IEEE} Computer
  Security Foundations Symposium, {CSF} 2026, Lisboa, Portugal, July 26-29,
  2026}}. \bibinfo{publisher}{{IEEE}}, \bibinfo{pages}{497--512}.
\newblock
\href{https://doi.org/10.1109/CSF68417.2026.00033}{doi:\nolinkurl{10.1109/CSF68417.2026.00033}}


\bibitem[Li et~al\mbox{.}(2023)]{Li0H23}
\bibfield{author}{\bibinfo{person}{John~M. Li}, \bibinfo{person}{Amal Ahmed},
  {and} \bibinfo{person}{Steven Holtzen}.} \bibinfo{year}{2023}\natexlab{}.
\newblock \showarticletitle{Lilac: {A} Modal Separation Logic for Conditional
  Probability}.
\newblock \bibinfo{journal}{\emph{Proc. {ACM} Program. Lang.}}
  \bibinfo{volume}{7}, \bibinfo{number}{{PLDI}} (\bibinfo{year}{2023}),
  \bibinfo{pages}{148--171}.
\newblock
\href{https://doi.org/10.1145/3591226}{doi:\nolinkurl{10.1145/3591226}}


\bibitem[Lohse et~al\mbox{.}(2026)]{DBLP:journals/corr/abs-2605-13765}
\bibfield{author}{\bibinfo{person}{Janine Lohse}, \bibinfo{person}{Tim Rohde},
  \bibinfo{person}{Jimmy Xin}, \bibinfo{person}{Niklas M{\"{u}}ck},
  \bibinfo{person}{Iona Kuhn}, \bibinfo{person}{Derek Dreyer},
  \bibinfo{person}{Deepak Garg}, {and} \bibinfo{person}{Emanuele D'Osualdo}.}
  \bibinfo{year}{2026}\natexlab{}.
\newblock \showarticletitle{First Steps Towards Probabilistic Iris: Harmonizing
  Independence, Conditioning, and Dynamic Heap Allocation}.
\newblock \bibinfo{journal}{\emph{CoRR}}  \bibinfo{volume}{abs/2605.13765}
  (\bibinfo{year}{2026}).
\newblock
\showeprint[arXiv]{2605.13765}
\href{https://doi.org/10.48550/ARXIV.2605.13765}{doi:\nolinkurl{10.48550/ARXIV.2605.13765}}


\bibitem[Matsushita et~al\mbox{.}(2026)]{DBLP:journals/pacmpl/MatsushitaHWD26}
\bibfield{author}{\bibinfo{person}{Yusuke Matsushita}, \bibinfo{person}{Kengo
  Hirata}, \bibinfo{person}{Ryo Wakizaka}, {and} \bibinfo{person}{Emanuele
  D'Osualdo}.} \bibinfo{year}{2026}\natexlab{}.
\newblock \showarticletitle{RapunSL: Untangling Quantum Computing with
  Separation, Linear Combination and Mixing}.
\newblock \bibinfo{journal}{\emph{Proc. {ACM} Program. Lang.}}
  \bibinfo{volume}{10}, \bibinfo{number}{{POPL}} (\bibinfo{year}{2026}),
  \bibinfo{pages}{144--173}.
\newblock
\href{https://doi.org/10.1145/3776648}{doi:\nolinkurl{10.1145/3776648}}


\bibitem[McIver and Morgan(2005)]{McIverM05}
\bibfield{author}{\bibinfo{person}{Annabelle McIver} {and}
  \bibinfo{person}{Carroll Morgan}.} \bibinfo{year}{2005}\natexlab{}.
\newblock \bibinfo{booktitle}{\emph{Abstraction, Refinement and Proof for
  Probabilistic Systems}}.
\newblock \bibinfo{publisher}{Springer}, \bibinfo{address}{New York, NY}.
\newblock
\showISBNx{978-0-387-40115-7}
\href{https://doi.org/10.1007/b138392}{doi:\nolinkurl{10.1007/b138392}}


\bibitem[Morgan et~al\mbox{.}(1996)]{MorganMS96}
\bibfield{author}{\bibinfo{person}{Carroll Morgan}, \bibinfo{person}{Annabelle
  McIver}, {and} \bibinfo{person}{Karen Seidel}.}
  \bibinfo{year}{1996}\natexlab{}.
\newblock \showarticletitle{Probabilistic Predicate Transformers}.
\newblock \bibinfo{journal}{\emph{{ACM} Trans. Program. Lang. Syst.}}
  \bibinfo{volume}{18}, \bibinfo{number}{3} (\bibinfo{year}{1996}),
  \bibinfo{pages}{325--353}.
\newblock
\href{https://doi.org/10.1145/229542.229547}{doi:\nolinkurl{10.1145/229542.229547}}


\bibitem[Mulder et~al\mbox{.}(2022)]{DBLP:conf/pldi/MulderKG22}
\bibfield{author}{\bibinfo{person}{Ike Mulder}, \bibinfo{person}{Robbert
  Krebbers}, {and} \bibinfo{person}{Herman Geuvers}.}
  \bibinfo{year}{2022}\natexlab{}.
\newblock \showarticletitle{Diaframe: automated verification of fine-grained
  concurrent programs in Iris}. In \bibinfo{booktitle}{\emph{{PLDI} '22: 43rd
  {ACM} {SIGPLAN} International Conference on Programming Language Design and
  Implementation, San Diego, CA, USA, June 13 - 17, 2022}},
  \bibfield{editor}{\bibinfo{person}{Ranjit Jhala} {and} \bibinfo{person}{Isil
  Dillig}} (Eds.). \bibinfo{publisher}{{ACM}}, \bibinfo{pages}{809--824}.
\newblock
\href{https://doi.org/10.1145/3519939.3523432}{doi:\nolinkurl{10.1145/3519939.3523432}}


\bibitem[Ngo et~al\mbox{.}(2018)]{NgoCH18}
\bibfield{author}{\bibinfo{person}{Van~Chan Ngo}, \bibinfo{person}{Quentin
  Carbonneaux}, {and} \bibinfo{person}{Jan Hoffmann}.}
  \bibinfo{year}{2018}\natexlab{}.
\newblock \showarticletitle{Bounded expectations: resource analysis for
  probabilistic programs}. In \bibinfo{booktitle}{\emph{Proceedings of the 39th
  {ACM} {SIGPLAN} Conference on Programming Language Design and Implementation,
  {PLDI} 2018, Philadelphia, PA, USA, June 18-22, 2018}},
  \bibfield{editor}{\bibinfo{person}{Jeffrey~S. Foster} {and}
  \bibinfo{person}{Dan Grossman}} (Eds.). \bibinfo{publisher}{{ACM}},
  \bibinfo{pages}{496--512}.
\newblock
\href{https://doi.org/10.1145/3192366.3192394}{doi:\nolinkurl{10.1145/3192366.3192394}}


\bibitem[O'Hearn et~al\mbox{.}(2009)]{DBLP:journals/toplas/OHearnYR09}
\bibfield{author}{\bibinfo{person}{Peter~W. O'Hearn}, \bibinfo{person}{Hongseok
  Yang}, {and} \bibinfo{person}{John~C. Reynolds}.}
  \bibinfo{year}{2009}\natexlab{}.
\newblock \showarticletitle{Separation and information hiding}.
\newblock \bibinfo{journal}{\emph{{ACM} Trans. Program. Lang. Syst.}}
  \bibinfo{volume}{31}, \bibinfo{number}{3} (\bibinfo{year}{2009}),
  \bibinfo{pages}{11:1--11:50}.
\newblock
\href{https://doi.org/10.1145/1498926.1498929}{doi:\nolinkurl{10.1145/1498926.1498929}}


\bibitem[Piedeleu et~al\mbox{.}(2025)]{DBLP:conf/esop/PiedeleuTSZ25}
\bibfield{author}{\bibinfo{person}{Robin Piedeleu}, \bibinfo{person}{Mateo
  Torres{-}Ruiz}, \bibinfo{person}{Alexandra Silva}, {and}
  \bibinfo{person}{Fabio Zanasi}.} \bibinfo{year}{2025}\natexlab{}.
\newblock \showarticletitle{A Complete Axiomatisation of Equivalence for
  Discrete Probabilistic Programming}. In \bibinfo{booktitle}{\emph{Programming
  Languages and Systems - 34th European Symposium on Programming, {ESOP} 2025,
  Held as Part of the International Joint Conferences on Theory and Practice of
  Software, {ETAPS} 2025, Hamilton, ON, Canada, May 3-8, 2025, Proceedings,
  Part {II}}} \emph{(\bibinfo{series}{Lecture Notes in Computer Science},
  Vol.~\bibinfo{volume}{15695})}, \bibfield{editor}{\bibinfo{person}{Viktor
  Vafeiadis}} (Ed.). \bibinfo{publisher}{Springer}, \bibinfo{pages}{202--229}.
\newblock
\href{https://doi.org/10.1007/978-3-031-91121-7\_9}{doi:\nolinkurl{10.1007/978-3-031-91121-7\_9}}


\bibitem[Sammler(2023)]{DBLP:phd/dnb/Sammler23}
\bibfield{author}{\bibinfo{person}{Michael Sammler}.}
  \bibinfo{year}{2023}\natexlab{}.
\newblock \emph{\bibinfo{title}{Automated and foundational verification of
  low-level programs}}.
\newblock \bibinfo{thesistype}{Ph.\,D. Dissertation}. \bibinfo{school}{Saarland
  University, Saarbr{\"{u}}cken, Germany}.
\newblock
\urldef\tempurl \url{https://publikationen.sulb.uni-saarland.de/handle/20.500.11880/37089}
\showURL{\tempurl}


\bibitem[Sammler et~al\mbox{.}(2021)]{DBLP:conf/pldi/SammlerLKMD021}
\bibfield{author}{\bibinfo{person}{Michael Sammler}, \bibinfo{person}{Rodolphe
  Lepigre}, \bibinfo{person}{Robbert Krebbers}, \bibinfo{person}{Kayvan
  Memarian}, \bibinfo{person}{Derek Dreyer}, {and} \bibinfo{person}{Deepak
  Garg}.} \bibinfo{year}{2021}\natexlab{}.
\newblock \showarticletitle{RefinedC: automating the foundational verification
  of {C} code with refined ownership types}. In
  \bibinfo{booktitle}{\emph{{PLDI} '21: 42nd {ACM} {SIGPLAN} International
  Conference on Programming Language Design and Implementation, Virtual Event,
  Canada, June 20-25, 2021}}, \bibfield{editor}{\bibinfo{person}{Stephen~N.
  Freund} {and} \bibinfo{person}{Eran Yahav}} (Eds.).
  \bibinfo{publisher}{{ACM}}, \bibinfo{pages}{158--174}.
\newblock
\href{https://doi.org/10.1145/3453483.3454036}{doi:\nolinkurl{10.1145/3453483.3454036}}


\bibitem[Schr{\"{o}}er et~al\mbox{.}(2023)]{caesar}
\bibfield{author}{\bibinfo{person}{Philipp Schr{\"{o}}er},
  \bibinfo{person}{Kevin Batz}, \bibinfo{person}{Benjamin~Lucien Kaminski},
  \bibinfo{person}{Joost{-}Pieter Katoen}, {and} \bibinfo{person}{Christoph
  Matheja}.} \bibinfo{year}{2023}\natexlab{}.
\newblock \showarticletitle{A Deductive Verification Infrastructure for
  Probabilistic Programs}.
\newblock \bibinfo{journal}{\emph{Proc. {ACM} Program. Lang.}}
  \bibinfo{volume}{7}, \bibinfo{number}{{OOPSLA2}} (\bibinfo{year}{2023}),
  \bibinfo{pages}{2052--2082}.
\newblock
\href{https://doi.org/10.1145/3622870}{doi:\nolinkurl{10.1145/3622870}}


\bibitem[Trichina(2003)]{DBLP:journals/iacr/Trichina03}
\bibfield{author}{\bibinfo{person}{Elena Trichina}.}
  \bibinfo{year}{2003}\natexlab{}.
\newblock \showarticletitle{Combinational Logic Design for {AES} SubByte
  Transformation on Masked Data}.
\newblock \bibinfo{journal}{\emph{{IACR} Cryptol. ePrint Arch.}}
  \bibinfo{volume}{2003} (\bibinfo{year}{2003}), \bibinfo{pages}{236}.
\newblock
\urldef\tempurl \url{http://eprint.iacr.org/2003/236}
\showURL{\tempurl}


\bibitem[von Neumann(1951)]{VonNeumann51}
\bibfield{author}{\bibinfo{person}{John von Neumann}.}
  \bibinfo{year}{1951}\natexlab{}.
\newblock \showarticletitle{Various techniques used in connection with random
  digits}.
\newblock \bibinfo{journal}{\emph{The Monte Carlo Method}}
  \bibinfo{volume}{12} (\bibinfo{year}{1951}).
\newblock


\bibitem[Wegman and Carter(1981)]{DBLP:journals/jcss/WegmanC81}
\bibfield{author}{\bibinfo{person}{Mark~N. Wegman} {and} \bibinfo{person}{Larry
  Carter}.} \bibinfo{year}{1981}\natexlab{}.
\newblock \showarticletitle{New Hash Functions and Their Use in Authentication
  and Set Equality}.
\newblock \bibinfo{journal}{\emph{J. Comput. Syst. Sci.}} \bibinfo{volume}{22},
  \bibinfo{number}{3} (\bibinfo{year}{1981}), \bibinfo{pages}{265--279}.
\newblock
\href{https://doi.org/10.1016/0022-0000(81)90033-7}{doi:\nolinkurl{10.1016/0022-0000(81)90033-7}}


\bibitem[Yan et~al\mbox{.}(2024)]{DBLP:conf/fm/YanMOPS24}
\bibfield{author}{\bibinfo{person}{Pengbo Yan}, \bibinfo{person}{Toby Murray},
  \bibinfo{person}{Olga Ohrimenko}, \bibinfo{person}{Van{-}Thuan Pham}, {and}
  \bibinfo{person}{Robert Sison}.} \bibinfo{year}{2024}\natexlab{}.
\newblock \showarticletitle{Combining Classical and Probabilistic Independence
  Reasoning to Verify the Security of Oblivious Algorithms}. In
  \bibinfo{booktitle}{\emph{Formal Methods - 26th International Symposium, {FM}
  2024, Milan, Italy, September 9-13, 2024, Proceedings, Part {I}}}
  \emph{(\bibinfo{series}{Lecture Notes in Computer Science},
  Vol.~\bibinfo{volume}{14933})},
  \bibfield{editor}{\bibinfo{person}{Andr{\'{e}} Platzer},
  \bibinfo{person}{Kristin~Yvonne Rozier}, \bibinfo{person}{Matteo Pradella},
  {and} \bibinfo{person}{Matteo Rossi}} (Eds.). \bibinfo{publisher}{Springer},
  \bibinfo{pages}{188--205}.
\newblock
\href{https://doi.org/10.1007/978-3-031-71162-6\_10}{doi:\nolinkurl{10.1007/978-3-031-71162-6\_10}}


\bibitem[Zilberstein et~al\mbox{.}(2026)]{DBLP:journals/pacmpl/ZilbersteinST26}
\bibfield{author}{\bibinfo{person}{Noam Zilberstein},
  \bibinfo{person}{Alexandra Silva}, {and} \bibinfo{person}{Joseph
  Tassarotti}.} \bibinfo{year}{2026}\natexlab{}.
\newblock \showarticletitle{Probabilistic Concurrent Reasoning in Outcome
  Logic: Independence, Conditioning, and Invariants}.
\newblock \bibinfo{journal}{\emph{Proc. {ACM} Program. Lang.}}
  \bibinfo{volume}{10}, \bibinfo{number}{{POPL}} (\bibinfo{year}{2026}),
  \bibinfo{pages}{235--264}.
\newblock
\href{https://doi.org/10.1145/3776651}{doi:\nolinkurl{10.1145/3776651}}


\end{thebibliography}
\end{document}